\pdfoutput=1
\documentclass[11pt]{article}
\usepackage[T1]{fontenc}
\usepackage[utf8]{inputenc}
\usepackage{lmodern}
\usepackage{microtype}
\usepackage[margin=1in]{geometry}
\usepackage{amsmath,amssymb}
\usepackage{graphicx}
\usepackage{float}
\usepackage{booktabs}
\usepackage{multirow}
\usepackage{flafter}

\usepackage[dvipsnames]{xcolor}
\usepackage[numbers,sort&compress]{natbib}
\usepackage{authblk}
\usepackage[font=small,labelfont=bf]{caption}
\usepackage[hidelinks]{hyperref}
\usepackage{xurl}

\title{From Disorder to Crystal: Goal-Conditioned Reinforcement Learning for Inverse Design of Binary Colloidal Structures}
\author[1]{Harry Papargyriou}
\author[2]{Ryan Soucek}
\author[2]{Beth Hsiao-Yen Wei}
\author[2,3,4]{Jeetain Mittal}
\author[1,*]{Ali Mesbah}
\affil[1]{Department of Chemical and Biomolecular Engineering, University of California, Berkeley, California 94720, USA}
\affil[2]{Artie McFerrin Department of Chemical Engineering, Texas A\&M University, College Station, Texas 77843, USA}
\affil[3]{Department of Chemistry, Texas A\&M University, College Station, Texas 77843, USA}
\affil[4]{Interdisciplinary Graduate Program in Genetics and Genomics, Texas A\&M University, College Station, Texas 77843, USA}
\affil[*]{Corresponding author. E-mail: \href{mailto:mesbah@berkeley.edu}{mesbah@berkeley.edu}}
\date{}

\begin{document}
\maketitle

\begin{abstract}
Colloidal self-assembly offers a scalable route to materials whose properties emerge from their structure. Yet, designing pair potentials that reliably assemble a target crystal remains challenging. The mapping from interaction parameters to assembled structure is highly nonlinear, and the outcome depends on both thermodynamic stability and kinetic accessibility. Here, we introduce a goal-conditioned reinforcement learning (GCRL) framework in which an agent designs modified Lennard-Jones pair potentials, inspired by DNA-functionalized particle interactions. The agent receives a sparse, binary reward based only on whether the target structure assembles. It uses hindsight experience replay to also learn from runs that yield a non-target crystal, by relabeling them as successful examples of the crystal they did produce. We validate the framework on seven binary colloidal crystals spanning two and three dimensions: square single stripe, binary triangular kagome, square, open honeycomb, simple cubic, cubic diamond, and body-centered cubic. GCRL converges in all independent training runs for every target structure, and the designed potentials realize the structures in larger validation simulations for number densities from 1/4 to 4 times the training density. Without a physics-based initial guess, GCRL converges for cubic diamond and square single stripe, whereas relative-entropy minimization reaches neither target and the neuroevolution of augmenting topologies method converges for neither. For most targets, the designed like-particle range matches the like-neighbor distance of the lattice, as in earlier relative-entropy designs. By discovering simple, experimentally motivated pair potentials for diverse binary crystals, GCRL brings inverse design a step closer to the laboratory synthesis of colloidal superlattices.
\end{abstract}

\clearpage
\section{Introduction}

Self-assembly (SA), where passive components — such as molecules, proteins or colloids — act as building blocks and spontaneously organize into ordered structures, offers a scalable ``bottom-up'' route to fabricate materials whose properties are encoded in their emergent microstructure. By leveraging programmable interparticle interactions (e.g., tunable attractions and selective binding\cite{young_assembly_2012, semwal_tunable_2022,kraft_surface_2012}), SA holds promise as a versatile fabrication paradigm across a wide range of materials contexts. These include nanophotonics/nanoelectronics\cite{Sun2017,ruiz_arce_metallic_2023}, sensing\cite{Barnaby2015, Lee2007}, multifunctional metamaterials\cite{Redl2003} and catalysis\cite{Kang2013a, Kang2013b}, where assembled structures enable functions that are difficult to achieve via traditional top-down fabrication\cite{S21, S22, S23,S23-1,S23-2, S24}.

A central appeal of colloidal SA is that effective interparticle interactions can be treated as design degrees of freedom, enabling the design of interaction rules that can thermodynamically stabilize a plethora of target crystal structures. This flexibility poses an engineering challenge since a wide range of optimized interaction forms cannot be directly mapped onto known particle surface chemistry. This hinders experimental realizability and can limit transfer from simulation to laboratory settings. Spline potentials\cite{S9, spline_pots1} and isotropic potentials with multiple independently tunable length-scale features\cite{DIamond_NVT_Rechtsman_2007} are representative examples. Beyond these equilibrium considerations, SA outcomes depend heavily on kinetic pathway accessibility. Strong attractions or fast cooling can produce kinetic trapping,  promoting the formation of competing metastable structures rather than the thermodynamically favorable one\cite{hagan_mechanisms_2011}. Crystallization can proceed in one step\cite{CNTSPRINGER1979281} or through metastable intermediates\cite{ostwald1897studien,rein_ten_wolde_homogeneous_1999}, and in either case the system can become kinetically arrested when bonds form faster than particles can rearrange\cite{48-kim_probing_2009,119-wu_kinetics_2013}.

From an optimization perspective, the overarching problem of systematically mapping target crystal structures to pair potentials is highly nonlinear. Small perturbations in the interaction and physical parameters of the system can produce qualitatively different SA outcomes, while the parameters that form a given crystal can occupy narrow regions of the design space\cite{romano_patterning_2012,allen_simulating_2006,rice_modeling_2014}. In addition, because crystallization constitutes a rare barrier-crossing event\cite{Debenedetti}, successful assembly pathways must be simulated over extensive timescales through computationally expensive many-body simulations in order to adequately sample nucleation, growth, and potential kinetic trapping phenomena. Consequently, identifying interaction potentials that produce a desired structure remains a challenging problem. To this end, inverse design (ID) addresses the problem of discovering pair potentials and interaction rules that yield desired crystal structures\cite{paradiso_swarm_2016,jain_inverse_2013,hannon_optimizing_2014,sherman_inverse_2020}.

A foundational statistical–mechanical framework for ID is relative-entropy minimization, which measures how different a sampled configurational ensemble is from a desired target ensemble\cite{shell2008}. Relative-entropy minimization has been widely used to design isotropic pair potentials, including for Frank--Kasper phases and multicomponent crystals\cite{s11,lindquist_inverse_2018,Structures_entropy_Pineros}. For simple interactions of the kind considered here, it has also provided essential insights into the assembly of complex binary crystals, showing that like-particle repulsion should act over a longer range than unlike-particle attraction\cite{s17}. In practice, the relative-entropy minimization objective is related to differences between the sampled and target pair correlations, providing a physically interpretable similarity metric that guides adjustments of the interaction parameters\cite{s11,s17}. As a result, relative-entropy minimization can drive the system toward reproducing a desired radial distribution profile\cite{S3, Structures_entropy_Pineros}. However, matching the target structure favors potentials under which the target is stable, but it does not ensure that the target assembles from a disordered state; for open lattices such as cubic diamond, assembly also depends on the initial parameter guess and the assembly protocol\cite{s17}. In addition, the potential depends steeply on the particle-size parameters, which can destabilize their updates unless these parameters are transformed\cite{s17}. ID has also been addressed via digital alchemy\cite{digalchemy}, which is a thermodynamic-inspired design approach. In digital alchemy, optimal interaction and physical parameters are determined through estimating free-energy response functions, which are the gradients of the Helmholtz free energy with respect to particle shape-defining and interaction parameters. The method relies solely on equilibrium thermodynamics and may become ill-suited when metastable states trigger false convergence away from the target structure.

Beyond thermodynamic and response function-based approaches, inverse materials design has also been pursued using evolutionary optimization and differentiable simulation frameworks. Evolutionary algorithms (EA) — including neuroevolution methods such as NEAT \cite{stanley_NEAT} and covariance-matrix adaptation methods (CMA-ES)\cite{CMA-ESDBLP} — provide search techniques that span a wide range of applications from SA\cite{s14,oleary_novelty_2023,coli_inverse_2022} to the design of zeolites\cite{s13}. EA typically rely on rank-based selection, which uses the order of candidates rather than how much their performance differs. NEAT pairs this selection with stochastic mutations of network weights and topology, resulting in weakly informative parameter updates and requiring many generations to converge to high-performing designs. Meanwhile, although advanced variants like CMA-ES attempt to approximate the Hessian matrix of the loss surface using directional covariance updates, they can still shrink the search too early when successful events are rare. Differentiable MD simulations\cite{s16,schoenholz_jax_2021,goodrich_designing_2021} have enabled gradient-based optimization for ID by automatically differentiating objective or reward signals with respect to the design parameters. Differentiable MD typically computes gradients using reverse-mode automatic differentiation and adjoint sensitivity methods, which has enabled machine-learned interatomic potentials for polymer-folding, coarse-grained liquids, and quantum retinal isomerization dynamics\cite{s15}. However, extending this to crystallization is difficult. Crystallization is a rare event, the dependence on physical and interaction parameters is highly nonlinear, and the phase diagrams themselves are punctuated by sharp and discontinuous structural transitions\cite{dshemuchadse_moving_2021, romano_phase_2010}. Gradients computed across these boundaries can explode, giving no useful signal for updating the design parameters.

In this work, we present a goal-conditioned reinforcement learning (GCRL) framework for the ID of colloidal SA systems. GCRL is a model-free optimization approach that alleviates the need for formulating the ID problem in terms of predefined collective variables such as pair correlation functions or thermodynamic response functions; it needs only a classifier that recognizes whether the target has formed. By characterizing successful crystallization as a terminal goal -- whether the target structure assembles from a disordered state -- rather than as the optimization of a smooth surrogate descriptor, GCRL is well suited to design spaces in which informative gradients are difficult to obtain. Moreover, every simulation, including failed ones, is kept in a replay buffer and reused in later policy updates. Furthermore, we constrain pairwise interactions to experimentally motivated forms by restricting pair potentials to modified Lennard-Jones (LJ) interactions\cite{ashbaugh_natively_2008}, a form similar to that used to map DNA-shell interactions of nanoparticles\cite{mao_regulating_2023} and the same form used to design binary crystals with relative-entropy minimization\cite{s17}. Such single-well potentials provide coarse-grained representations of the interactions observed in DNA-functionalized colloids\cite{Rogers2011,cui_comprehensive_2022} and critical Casimir forces\cite{Nguyen2013, schmidt_tunable_2022}. Tuning such isotropic interactions through DNA-shell design has enabled the experimental realization of CsCl-type body-centered cubic and NaCl-type simple cubic lattices and a weakly ordered cubic diamond phase of DNA-functionalized nanoparticles\cite{mao_regulating_2023}. While these interactions originate from distinct microscopic mechanisms and are not strictly pairwise additive, they are frequently mapped onto effective LJ pair potentials. This stands in contrast to highly engineered multi-well or Fourier-based potentials\cite{Zhou2021, Torquato2009} that are largely limited to \textit{in silico} studies. We validate GCRL across seven binary colloidal target structures spanning 2D and 3D motifs of varying symmetry and coordination. Additionally, we benchmark GCRL against relative-entropy minimization and NEAT on two target structures, starting without a physics-based initial guess, and quantify the effect of hindsight experience replay through an ablation. GCRL converges for both targets in about 40 epochs. At the same simulation cost per epoch, NEAT does not converge for either target within 100 epochs, and relative-entropy minimization does not recover either target. For most targets, the designed like-particle range matches the like-neighbor distance of the target lattice, consistent with earlier relative-entropy designs\cite{s17}.

\section{Results and discussion}
\label{sec:Results}
\begin{figure*}
    \centering
    \includegraphics[width=\textwidth,height=0.5\textheight,keepaspectratio]{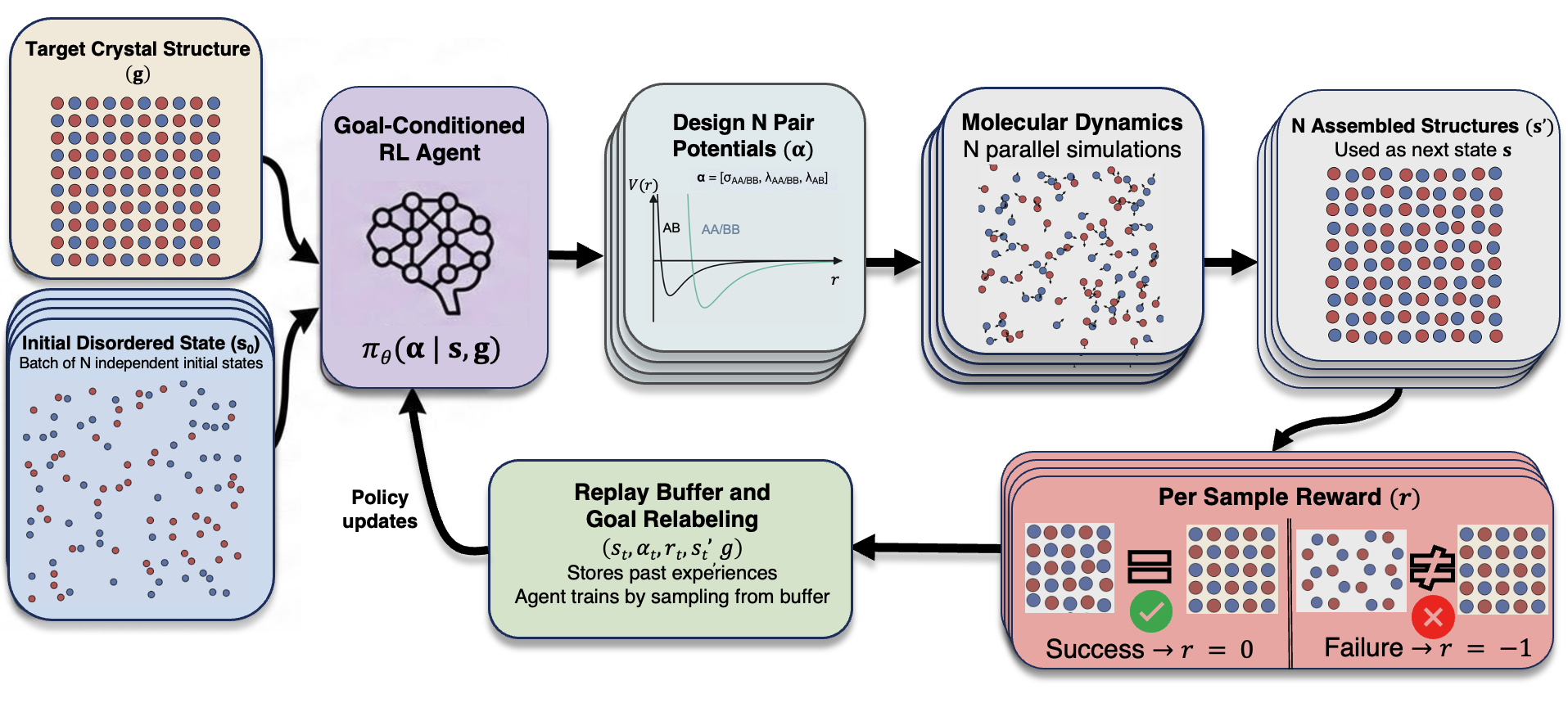}
  \caption{Closed-loop inverse design framework used for design of interaction parameters that produce target crystal structures through SA. The procedure starts from a target crystal structure $\mathbf{g}$ and a disordered particle configuration $\mathbf{s_0}$. The goal-conditioned reinforcement learning policy — parameterized by a neural network with parameters $\theta$ —  receives the current structural state and the target crystal structure $(\mathbf{s},\mathbf{g})$ and proposes an action $\mathbf{a}$, consisting of parameters for modified Lennard--Jones (LJ) pair potentials\cite{WCA} between like- and unlike-particle species. These LJ pair potentials are evaluated through Langevin dynamics simulations. Each simulation begins from the same randomized particle arrangement and is evolved under a temperature-annealing schedule, starting at high temperature and gradually cooling toward a near-zero-temperature state. The final configuration $s'$ is then analyzed to determine whether the desired crystal motif has formed. The result of this analysis is converted into a reward signal $r$ and returned to the agent for policy update. Several interaction parameter sets are evaluated simultaneously at each training step, allowing different regions of parameter space to be explored in parallel while sharing a common policy. To reduce the effect of sparse rewards, hindsight experience replay\cite{andrychowicz2017hindsight} is used to relabel stored transitions $(s_t,a_t,r,s_t')$. The current target structure ($g$) is replaced with the structure actually self-assembled during simulation, and the reward $r$ is recomputed against this achieved goal. These relabeled transitions are stored alongside the originals, so that even simulations that fail to reach the intended target contribute useful learning signal.}
    \label{fig:Framework}
\end{figure*}
\begin{figure*}
    \centering
    \includegraphics[width=\textwidth,height=0.5\textheight,keepaspectratio]{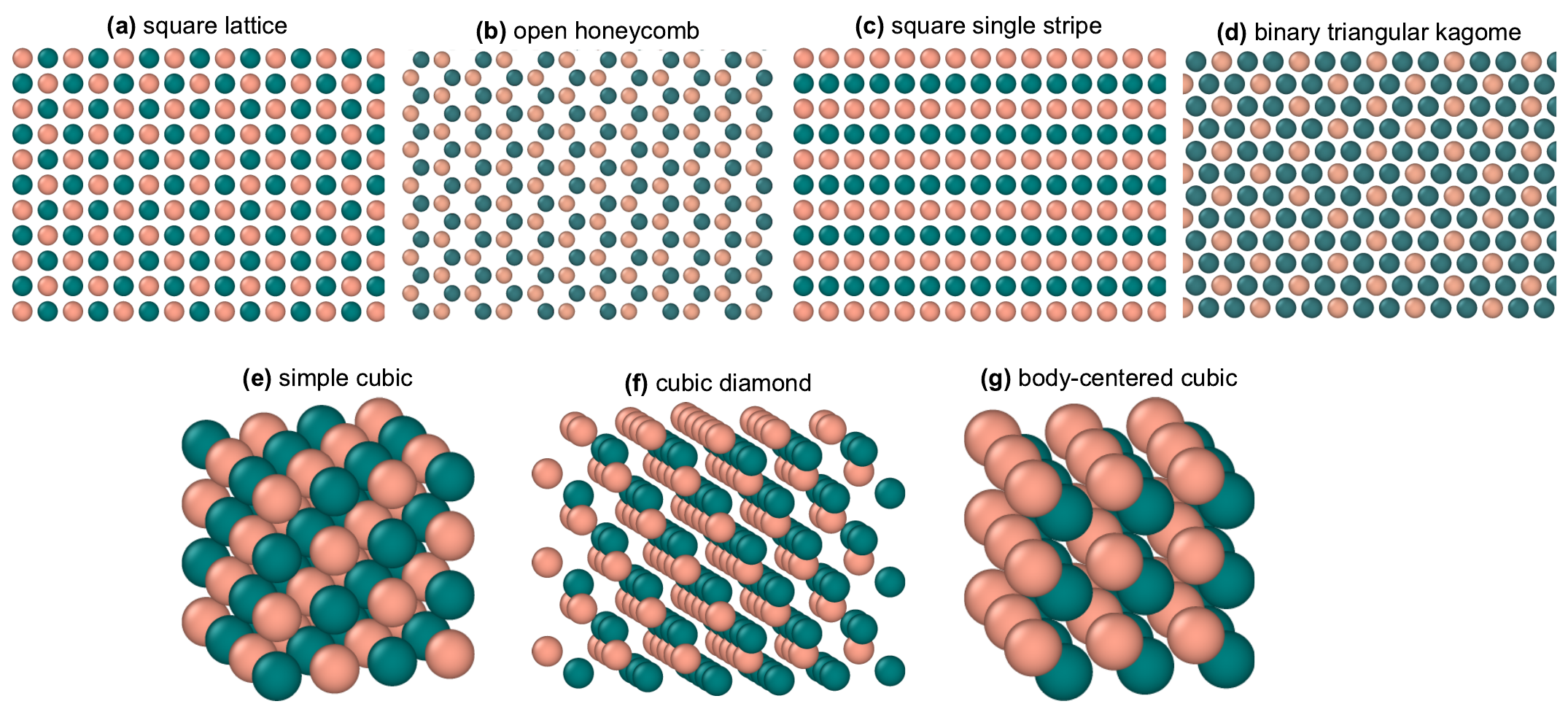}
    \caption{
    Overview of the seven two- and three-dimensional binary colloidal SA systems.
    }
    \label{fig:structures}
\end{figure*}

In order to navigate the nonlinear and discontinuous interaction parameter landscape inherent to SA, the proposed ID framework operates as an iterative, closed-loop optimization cycle, as illustrated in Figure~\ref{fig:Framework}. Starting from a target crystal structure and an initially disordered particle configuration, the framework iteratively proposes interaction parameters that define modified LJ pair potentials\cite{WCA}. These proposed interactions are evaluated through Langevin dynamics simulations, and the resulting configurations are structurally analyzed to determine whether the target crystal structure has formed. The outcome of this analysis is then fed back to guide the design in the next iteration. Through repeated interactions with the MD simulation environment, the framework progressively designs a set of modified LJ pair potential parameters that realize the target crystal structure.

Within this framework, the ID task is formulated as an episodic GCRL problem in which each episode is a single step: one choice of parameters followed by one simulation. The policy $\pi_\theta$  is represented by a neural network, parameterized by weights and biases $\theta$, that maps each structural state-target pair $(\mathbf{s},\mathbf{g})$ to actions $\mathbf{a}$. Here, $\mathbf{s}$ denotes the structural state of the current particle configuration as a vector of per-class classification fractions, $\mathbf{g}$ denotes the desired target motif in the same descriptor space, and $\mathbf{a}$ denotes the LJ interaction parameters. The chosen design variables are the effective interaction lengths of like particles, $\sigma_{ii}\in(0.4,2.5)$, with the unlike-particle range fixed at $\sigma_{ij}=1$ — establishing the characteristic length scale of interactions — and the well depths, $\lambda_{ii}, \lambda_{ij}\in(0,3.0)$, for like and unlike pairs (see Section~\ref{subsec:MD protocol}). This parameter space is shared across all target structures considered in this work. Each action is evaluated by propagating the system dynamics under the corresponding pair potentials, following a temperature-annealing protocol  (see Section~\ref{subsec:MD protocol}). That protocol evolves the system from a high-temperature disordered state that overcomes glassy states and promotes exploration of configuration space toward a near-zero-temperature regime to design kinetically accessible, low-temperature structures. Following each simulation, the terminal configuration is structurally analyzed to quantify the fraction of particles self-assembled into the desired crystal structure (see Section~\ref{subsec:Structural Classification}), yielding the next structural state $\mathbf{s}'$. This inferred structural state is then used to generate a binary reward signal, $r$, indicating whether the desired structure has been realized (success or failure). The framework utilizes a batch of $B$ parallel trajectories, each conditioned on the same target structure $\mathbf{g}$. To promote exploration of the interaction parameter space, stochasticity is introduced by initializing  each optimization trajectory from a distinct amorphous structural state $\mathbf{s}_0 \in (0,0.1)^d$, where $\mathbf{s}_0$ is a structural descriptor — near-zero for all trajectories, reflecting a disordered starting configuration — and is distinct from the actual particle coordinates used in the MD simulation. To isolate the effect of the proposed interaction parameters, all MD simulations are initialized from the same randomized particle arrangement. All $B$ optimization trajectories share a single policy $\pi_\theta$ and their transitions are pooled into a common replay buffer, so each parallel run contributes offline to  policy updates while collectively covering a broader region of the interaction parameter space.

A critical challenge in the ID for colloidal SA is that early in training most simulations fail, so the binary reward carries little information. To address this, the proposed framework leverages Hindsight Experience Replay (HER)\cite{andrychowicz2017hindsight}, which enables learning also from runs in which a non-target crystal forms. For example, suppose GCRL targets a structure $\mathbf{g}$ but the system instead realizes a different structure. When the terminal configuration is either amorphous or not classifiable as any of the 7 target crystals, the episode is stored with $r = -1$ and is not relabeled, since no identifiable achieved goal $\mathbf{g}'$ exists. When a recognizable but non-target crystal forms, however, HER stores a second copy of each transition $(\mathbf{s}, \mathbf{a}, r', \mathbf{s}', \mathbf{g}')$, in which the goal $\mathbf{g'}$ is the structure that was actually realized, and the new reward $r'$ is calculated with respect to this substituted goal. These experiences, both original and relabeled, are stored in the same replay buffer and sampled to update the policy.

\begin{figure*}
    \centering
    \includegraphics[width=\textwidth,height=0.5\textheight,keepaspectratio]{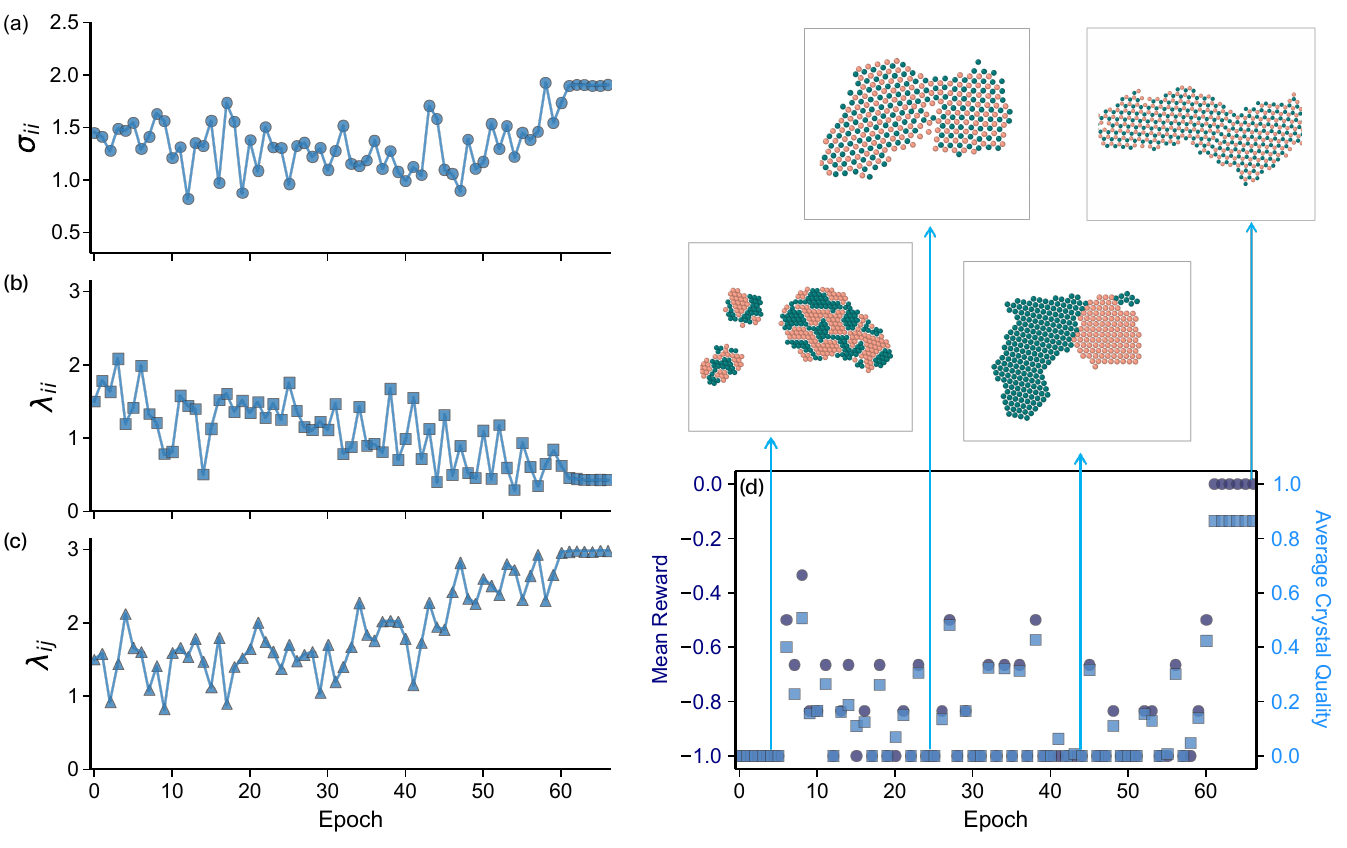}
    \caption{GCRL training dynamics for the ID of the OHC crystal structure:
   (a)--(c) Evolution of mean values of the interaction parameters $[\sigma_{ii}, \lambda_{ii}, \lambda_{ij}]^{\top}$ over the training epochs of GCRL for OHC. The agent initiates from the parameter-space center $[\sigma^{0}_{ii} = 1.45, \lambda^{0}_{ii}=1.5,      \lambda^{0}_{ij}=1.5]^\top$ and converges to optimal parameters that realize the target structure $[\sigma^{\star}_{ii} = 1.90$, $\lambda^{\star}_{ii}=0.45$, $\lambda^{\star}_{ij}=2.97]^{\top}$.
   (d) Evolution of the mean reward (left axis) and average crystal quality (right axis) during training. The reward function quantifies crystallization performance, with values approaching $0$ indicating parameter sets that successfully realize the OHC structure. Crystal quality is defined as the fraction of particles adopting the desired OHC local environment. Snapshots of structures realized at different training epochs are shown.
   }
    \label{fig:OHC_MD_evolution}
\end{figure*}

Seven binary colloidal structures were targeted, spanning two-dimensional (2D) and three-dimensional (3D) crystal motifs with distinct lattice symmetries and coordination environments, as shown in Figure~\ref{fig:structures}. The 2D targets include: (a) square lattice (SL), (b) open honeycomb (OHC), (c) square single stripe (SSS), and (d) binary triangular kagome (BTr). The 3D targets include: (e) simple cubic (SC), (f) cubic diamond (CD), and (g) body-centered cubic (BCC). SL, OHC, and BCC are well-established target structures for colloidal SA\cite{Structures_1_PhysRevX.4.031049,
      Structures_2Pinero,
      Structures_3_C0SM01205J,
      Structures_4_Pinero,
      Structures_5Jain,
      s17}. Using the same modified LJ potential, Wei et al. designed SL, OHC, BCC, and CD with relative-entropy minimization\cite{s17}, and Mao et al. realized CsCl-type BCC, NaCl-type SC, and weakly ordered CD lattices of DNA-functionalized nanoparticles\cite{mao_regulating_2023}. In contrast, SSS and BTr have previously been realized using soft-core, purely repulsive potentials\cite{Structures_entropy_Pineros}, but we are unaware of any prior reports of attractive pair potentials with bonding minima $(V < 0)$. Attractive wells let the crystal assemble on cooling from a dilute fluid, as in experiments with DNA-functionalized particles, rather than on compression. SSS has the same square lattice as SL but a different arrangement of the two species, with like particles forming rows instead of alternating. Moreover, BTr extends our investigation beyond equimolar mixtures, as its crystal motif requires a 2:1 stoichiometric ratio. We further included SC and CD as 3D counterparts to the SL and OHC, respectively. SC extends square coordination to three dimensions, whereas CD represents an open crystal motif with low-coordination tetrahedral bonding network, with relevance to photonic band-gap materials\cite{PhysRevLett6531_Soukoulis,He2020Colloidal}.

\begin{figure*}
    \centering
    \includegraphics[width=\textwidth,height=0.5\textheight,keepaspectratio]{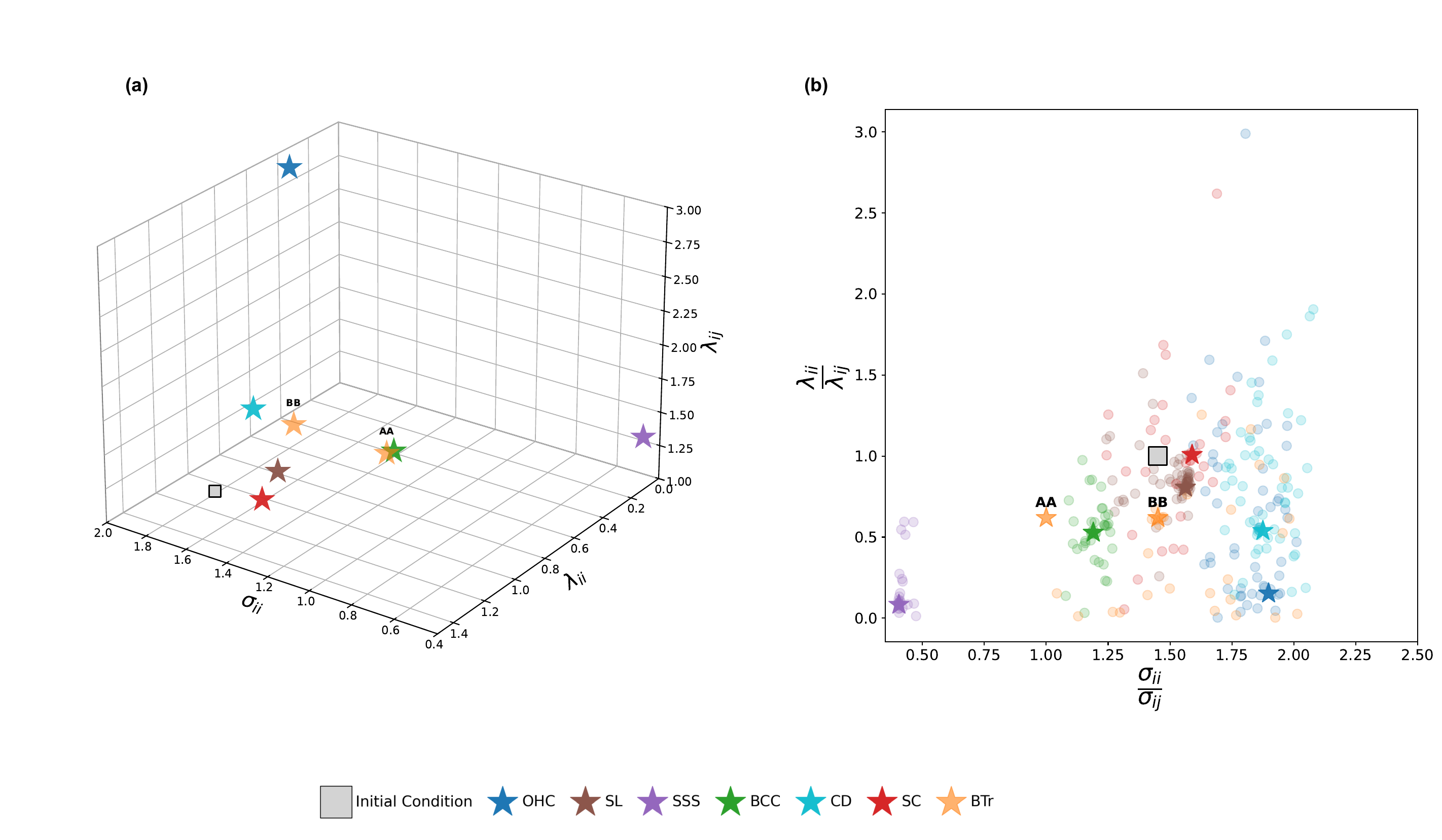}
    \caption{Design map of converged interaction parameters. The target structures used for design are: OHC (Blue), SL (Brown), SSS (Purple), BCC (Green), CD (Cyan), SC (Red), BTr (Orange). (a) Absolute values of the converged interaction parameters $[\sigma_{ii}, \lambda_{ii}, \lambda_{ij}]^{\top}$ for all target structures are shown as stars. (b) Ratio of like- to unlike-particle interactions magnitude $(\lambda_{ii}/\lambda_{ij})$ is plotted against the ratio of the effective interaction lengths  $(\sigma_{ii}/\sigma_{ij})$. Apart from the converged values of interaction parameters shown as stars, the successful crystallization events sampled during the first training run of each structure are shown as semi-transparent circles; events from the remaining runs are omitted for clarity.
    Two orange stars correspond to the BTr structure and arise from a modified parameterization, in which optimization is performed over $[\sigma_{BB}, \lambda_{AA} = \lambda_{BB}, \lambda_{AB}]^{\top}$ with $\sigma_{AA}$=$\sigma_{AB}=1.0$. In every other structure inverse design is carried out over $[\sigma_{AA}=\sigma_{BB}, \lambda_{AA} = \lambda_{BB}, \lambda_{AB}]^{\top}$ with $\sigma_{AB}=1.0$.}
    \label{fig:convergence_map}
\end{figure*}

Demonstrating the effectiveness of GCRL at designing interaction parameters that realize a sparse bonding network, we investigate OHC, as it is an open, low-coordination target. Figure~\ref{fig:OHC_MD_evolution}(a)--(c) visualize the dynamic evolution of the mean action values proposed by the GCRL agent averaged across the $B=6$ optimization trajectories during training. These trajectories illustrate how the algorithm transitions from exploration of the parameter space to exploitation of an optimal solution after detecting high-performance regions. This shift is characterized by the fluctuations of the design parameters becoming progressively more localized throughout training whereby exploration width narrows as successful crystallization events accumulate, consistent with the adaptive noise scheduling strategy (see Section~\ref{subsec:noise_scheduler}). This trend occurs because the uncertainty associated with the actions sampled at the subsequent epoch depends on the percentage of successful events sampled in the previous epoch. Hence, the GCRL agent narrows exploration when the outcomes of the previous epochs are promising, while still allowing broader exploration of the parameter space if the next epoch's samples do not yield the target crystal structure. This exploration-to-exploitation transition is further reflected in Figure~\ref{fig:OHC_MD_evolution}(d), which tracks mean reward and average crystal quality –– defined as the fraction of particles classified as belonging to the target crystal structure (see Section ~\ref{subsec:Structural Classification}) –– across the $B$ trajectories per epoch. None of the six simulations forms OHC in the first six epochs, and non-target motifs form instead (representative snapshots are shown in the same panel). From epoch 7 on, one to four of the six simulations form OHC in many epochs, but all six succeed consistently only after about 60 epochs, when the average crystal quality also rises. Training terminates once all $B$ trajectories yield the target structure (mean reward $r = 0$) for five consecutive epochs, as seen at the end of Figure~\ref{fig:OHC_MD_evolution}(d).

We now discuss the ID of other target crystal structures. Figure \ref{fig:convergence_map}(a) depicts the common interaction 
parameters initialization at the center of the parameter space applied across all target motifs, providing a neutral and non-informative
initial condition. Training was repeated five times for each structure. Optimization trajectories for all target structures are provided in Figures~\ref{fig:SI_OHC_run1}--\ref{fig:SI_SSS_run5}. From this initialization, GCRL consistently 
converges within 66 training epochs across all seven target structures (Table~\ref{tab:training_epochs}). These converged values of interaction parameters are summarized in Table~\ref{tab:COnverged_MAPP_Values_DONE} and are also explicitly mapped in Figure \ref{fig:convergence_map}(a). Figure \ref{fig:convergence_map}(b) plots the ratio of like- to unlike-particle attractive interaction strengths against the ratio of the effective interaction lengths, with the successful realization events sampled during the first training run of each structure shown as semi-transparent circles (events from the remaining runs are omitted for clarity). This mapping reveals that the realization of the SSS structure requires the like-particle LJ pair potentials to exhibit shorter interaction lengths than the unlike-particle ones ($\sigma_{ii}/ \sigma_{ij}<1$). Conversely, for  OHC and SL, BTr, CD, SC and BCC, the like-particle LJ pair potentials must act over a longer distance compared to the unlike-particle ones ($\sigma_{ii}/ \sigma_{ij}>1$), as found with relative-entropy minimization for SL, OHC, BCC, and CD\cite{s17}. These values follow from the lattice geometry. If unlike neighbors sit at the minimum of their potential, $2^{1/6}\sigma_{ij}\approx1.12$, the like-neighbor distance in the target lattice is 1.12 times $\sqrt{2}$ for SL and SC, $\sqrt{3}$ for OHC, and $\sqrt{8/3}$ for CD, that is, 1.59, 1.94, and 1.83. The converged values of $\sigma_{ii}$, 1.56 (SL), 1.59 (SC), 1.90 (OHC), and 1.88 (CD) (Table~\ref{tab:COnverged_MAPP_Values_DONE}), place like neighbors close to these distances, at the edge of their repulsive core. In BCC, like neighbors are only $2/\sqrt{3}$ times farther apart than unlike neighbors, and the converged $\sigma_{ii}=1.19$ places them near the minimum of their own potential, which would require $\sigma_{ii}=2/\sqrt{3}\approx1.15$. This is why SL and SC, and likewise OHC and CD, occupy similar ranges of $\sigma_{ii}/\sigma_{ij}$ in Fig.~\ref{fig:convergence_map}(b). For OHC and SSS, unlike-particle interactions dominate over the like-particle ones ($\lambda^{\star}_{ii} \ll\lambda^{\star}_{ij}$, where $\lambda^{\star}$ denotes the converged value of $\lambda$). For SC, SL, BTr, BCC and CD like- and unlike-particle attractive interaction strengths become nearly identical ($\lambda^{\star}_{ii}\approx\lambda^{\star}_{ij}$) or unlike-particle interactions are moderately stronger ($\lambda^{\star}_{ii}<\lambda^{\star}_{ij}$). This indicates that the attractive interaction strength associated with the converged unlike-particle LJ pair potentials is about equal to or greater than that of the like-particle LJ pair potentials. Overall, the converged parameter values span a wide subset of the parameter space.

While the converged values nearly satisfy $\lambda_{ii}^{\star} \leq \lambda_{ij}^{\star}$, the broader set of successful sampled events — shown as semi-transparent data points in Figure~\ref{fig:convergence_map}(b) — reveals that unlike-particle attraction dominance is not a necessary condition for the ID of pair potentials that realize all target crystal structures. Specifically, for six out of the seven structures (OHC, SL, BTr, CD, SC, BCC), crystallization occurs even when the like-particle attraction strength exceeds that of unlike-particles, provided that the $\sigma_{ii}/\sigma_{ij}$ ratio falls within a specific range. Notably, for SC and OHC, we observe the formation of the target crystal structure even when the like-particle attraction strength is more than 2.5 times larger than the unlike-particle one. In such cases, like particles attract each other more strongly than unlike particles, which might be expected to favor demixing and phase separation. However, the target crystal structure is still realized in these regimes under the applied cooling protocol. The usual argument that stronger like attraction favors demixing assumes that like and unlike pairs act over the same range, which is not the case here ($\sigma_{ii}/\sigma_{ij}>1$), so the outcome also depends on the lattice geometry. Whether the binary crystal is the equilibrium phase in this regime or is selected by the cooling protocol requires free-energy calculations.

To verify that the designed potential parameters consistently yield the target crystal motifs, we performed MD simulations using the designed pair potentials; ten validation simulations were conducted per system.
\begin{figure*}
    \centering
    \includegraphics[width=0.92\textwidth]{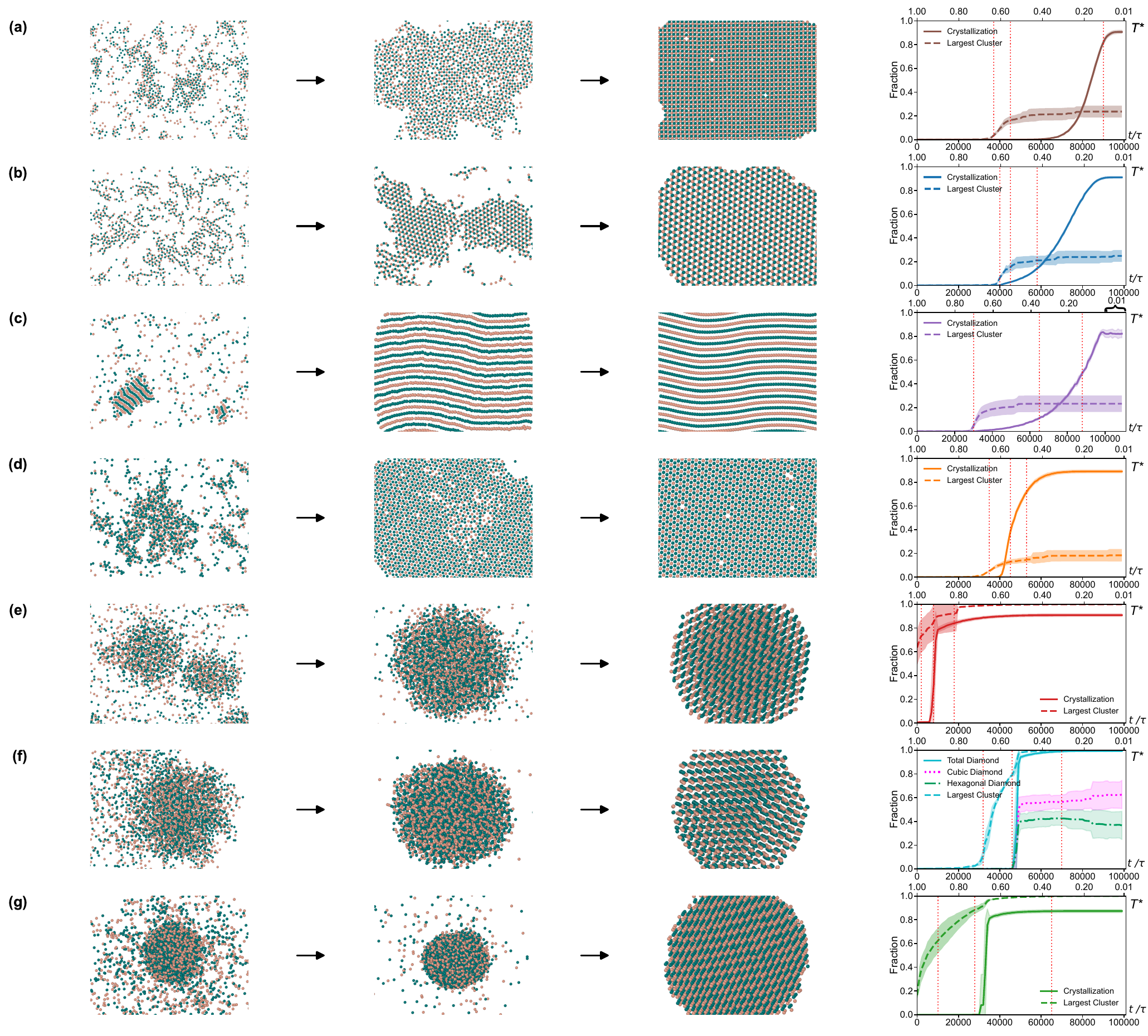}
    \caption{
Clustering and crystallization dynamics for seven target crystal
structures: (a) square lattice, (b) open honeycomb, (c) square
single stripe, (d) binary triangular kagome, (e) simple cubic, (f) diamond,
and (g) body-centered cubic. All systems are equimolar, except BTr which has a 2:1 composition ratio; particle counts and
number densities for each validation system are given in
 Table~\ref{tab:Number_densities_across_training_and_validation}. Each simulation is initialized at $T^* = 1$ ($T^* = k_BT/\varepsilon$, where $k_B$ is the Boltzmann constant, $T$ is the absolute temperature, and $\varepsilon$ is the LJ well depth) to ensure sufficient thermal energy for overcoming kinetic
barriers, then cooled to $T^* = 0.01$ over the course of the run.
Training runs evolve for $10^4\tau$; validation runs for $10^5\tau$
($\tau = \sqrt{m\sigma^2/\varepsilon}$, where $m$ is the particle
mass and $\sigma$ $=\sigma_{AB}$ is the unit of length). Representative snapshots at selected checkpoints illustrate the
progression of the SA process. For panel (f), packing polymorphism
between cubic and hexagonal diamond is observed under isotropic
interactions; contributions of both polymorphs are quantified
separately. Right panels show the corresponding mean largest-cluster and
crystallization fractions across ten validation runs; shaded regions
indicate standard deviation.}
    \label{fig:validation_runs}
\end{figure*}
In particular, we applied the same cooling protocol for a simulation time that is 10 times greater than the one applied in the training runs (see Section~\ref{subsec:MD protocol}) while increasing the number of particles in the system (see Table~\ref{tab:Number_densities_across_training_and_validation}). We recorded a snapshot of the system's configuration every 1000~$\tau$ so that the clustering and crystallization could be evaluated for each system. Figure~\ref{fig:validation_runs} shows the evolution of the validation MD simulations governing the SA events. Each row visualizes the progression from disordered initial state through intermediate stages to the final assembled crystal structure. On the right side of the figure, both largest-cluster and crystallization (see Section~\ref{subsec:Structural Classification}) dynamics are plotted against time for each of the desired system, where shaded region represents the standard deviation. 
In 2D systems, the largest-cluster fraction is lower because these systems tend to form multiple clusters, whereas 3D systems tend to agglomerate into a single cluster.The designed potentials also realize the target structures across the density sweep, except SSS at 1/8 of the training density, where the classified fraction (0.578) falls just below the success threshold of 0.6 (Figure~\ref{fig:SI_density_sweep}). Variations in the crystallization fractions are consistent with differing degrees of clustering, with dilute systems forming more clusters.

The narrow standard deviation across the validation runs for all seven target systems confirms that the SA outcome is reproducible since ten separate stochastic trajectories — conducted for each system — consistently yield the same structure. Both the Polyhedral Template Matching (PTM)\cite{PTM_Larsen_2016} and Common Neighbor Analysis (CNA)\cite{CNA_Stukowski_2012} fail to identify particles at cluster boundaries due to reduced coordination, and although OVITO's Identify Diamond Structure tool\cite{IDS_MARAS201613} detects first- and second-neighbor shells of CD and Hexagonal Diamond (HD) ordered particles, boundary particles remain a source of error even when the bulk is perfectly ordered. This effect is reduced in larger systems, where the surface-to-bulk ratio is smaller. To account
for this, we classify an ideal target cluster first and use the resulting fraction to normalize the raw crystallization fractions across all validation runs. The normalized fractions range from 0.8 to 1.0, with the residual deviation attributed to differences between the realized boundary geometry and the ideal prototype used as the reference. Moreover, thermal fluctuations introduce a further complication since Brownian motion causes transient lattice disruptions and therefore transient misclassification in CNA. This is particularly evident in SSS, which follows a non-sigmoidal crystallization profile and ultimately settles into a noisy plateau at low temperatures. PTM is less sensitive to these thermal displacements and is therefore preferred for the 3D systems.

Diamond assembly presents an additional challenge, as the resulting structures exhibit coexistence between cubic and hexagonal polymorphs, as also found for the relative-entropy design of CD under the same cooling protocol\cite{s17}. The total fraction exceeds 0.95, with the cubic polytype showing a slight predominance over the hexagonal one ($\approx$ 0.6 and $\approx$ 0.4, respectively). This polymorphism arises because both types of diamond have very similar free energies\cite{CD-HD-1,romano_patterning_2012}, and further analysis of higher-order neighbor shells is needed to reveal significant differences in their radial distribution functions. This explains why even highly engineered isotropic\cite{DIamond_NVT_Rechtsman_2007} and anisotropic\cite{CD-HD-1,romano_patterning_2012} potentials struggle to realize distinct diamond polymorphs, and even when successful, it is usually through the use of seeding techniques\cite{CD-HD-3-Patra}. Hence, the inability to distinguish the polymorphs does not arise from GCRL, but rather reflects the inherent limitation of isotropic potentials to isolate structures whose geometric differences arise primarily from higher-neighbor shell information.

Beyond this inherent limitation of isotropic pair potentials, the assembly trajectories shown in Figure~\ref{fig:validation_runs} reveal qualitatively distinct signatures under the applied cooling protocol. Each structure pathway is consistent among duplicate runs, demonstrating the reproducibility of the interaction potentials. Furthermore, the assembly pathway snapshots demonstrate that the system consistently overcomes energy barriers to form target structures with minimal defects. For future analysis, we aim to further investigate the pathway assemblies of each structure to better understand shape evolution during the growth stage, to compare the effects of interaction parameters on pathways, and  to determine whether the process follows classical or non-classical nucleation mechanisms.

We next benchmark GCRL against relative-entropy minimization (Srel), and NEAT on the CD and SSS target structures.
\begin{figure*}
    \centering
    \includegraphics[width=\textwidth,height=0.5\textheight,keepaspectratio]{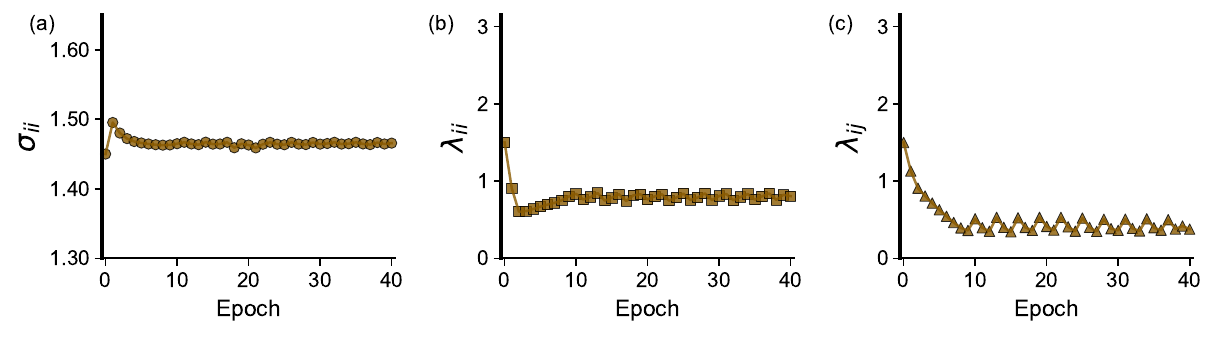}
    \caption{Relative-entropy minimization training dynamics for the ID of the CD crystal structure with learning rates $\boldsymbol{\eta} = [10, 0.20, 0.20]^{\top}$. (a)--(c) Evolution of the interaction parameters $[\sigma_{ii}, \lambda_{ii}, \lambda_{ij}]^{\top}$ over the training epochs for CD. Training starts from the parameter-space center $[\sigma^{0}_{ii} = 1.45, \lambda^{0}_{ii}=1.5, \lambda^{0}_{ij}=1.5]^{\top}$, and each epoch corresponds to one MD simulation followed by one parameter update. The $\sigma_{ii}$ axis in (a) is magnified. Learning-rate sweeps for CD and SSS are shown in Figures~\ref{fig:SI_Srel_CD_sweep} and \ref{fig:SI_Srel_SSS_sweep}.}
    \label{fig:Srel_CD}
\end{figure*}
The two targets pose different design problems. CD is an open, low-coordination 3D structure with a tetrahedral bonding network. SSS is a 2D lattice with the same geometry as SL but a different arrangement of the two species, for which, to our knowledge, no attractive pair potential has been reported. Srel aims to minimize the relative entropy between the system sampled under the current pair potential and the target crystal. This drives the sampled pair correlation functions towards the target structure ones \cite{shell2008,RELENTLESS} (see SI). Started from a physics-based initial guess, Srel designed CD potentials with the same modified LJ form that formed diamond crystallites with mixed cubic and hexagonal stacking under the same cooling protocol\cite{s17}. Here, to compare the methods under the same conditions, Srel starts from the same point as GCRL, at the center of the parameter space. Each Srel iteration uses one simulation, whereas each GCRL epoch uses six, so 40 Srel iterations cost about as much as seven GCRL epochs. Figure~\ref{fig:convergence_map} indicates that $\sigma_{ii}$ is the primary design variable, so we mainly track how $\sigma_{ii}$ evolves. Figure~\ref{fig:Srel_CD} shows the training for $\boldsymbol{\eta} = [10, 0.20, 0.20]^{\top}$. After the first update, $\sigma_{ii}$ settles on a plateau at $\approx 1.47$. The parameters $\lambda_{ii}$ and $\lambda_{ij}$ also settle, at $\approx 0.8$ and $\approx 0.4$, respectively. The classifier does not identify CD in the final configuration. About 39\% of the particles are classified as simple cubic and about 9\% as close-packed (FCC or HCP). Figure~\ref{fig:SI_Srel_CD_sweep} shows that higher values of $\eta_{\sigma}$ make $\sigma_{ii}$ oscillate between the bounds of the design space. Lower values leave $\sigma_{ii}$ almost unchanged from its initial value within 40 epochs, and the final configurations are classified as simple cubic rather than CD. Figure~\ref{fig:SI_Srel_SSS_sweep} shows a similar picture for SSS. With $\eta_{\sigma} = 0.083$, the parameters converge to $\sigma_{ii} \approx 0.87$. For $\eta_{\sigma} \geq 0.25$, $\sigma_{ii}$ oscillates between the bounds of the design space without converging. The classifier does not detect SSS in the final configuration of any of these runs. Within the scanned range, no value of $\eta_{\sigma}$ produced SSS. Srel therefore either settles in a region of parameter space where non-target structures form or oscillates between the bounds of the design space. It did not recover the target structure for either CD or SSS from this starting point.

NEAT\cite{stanley_NEAT} was compared to GCRL as consistently as possible.
\begin{figure*}
    \centering
    \includegraphics[width=\textwidth,height=0.5\textheight,keepaspectratio]{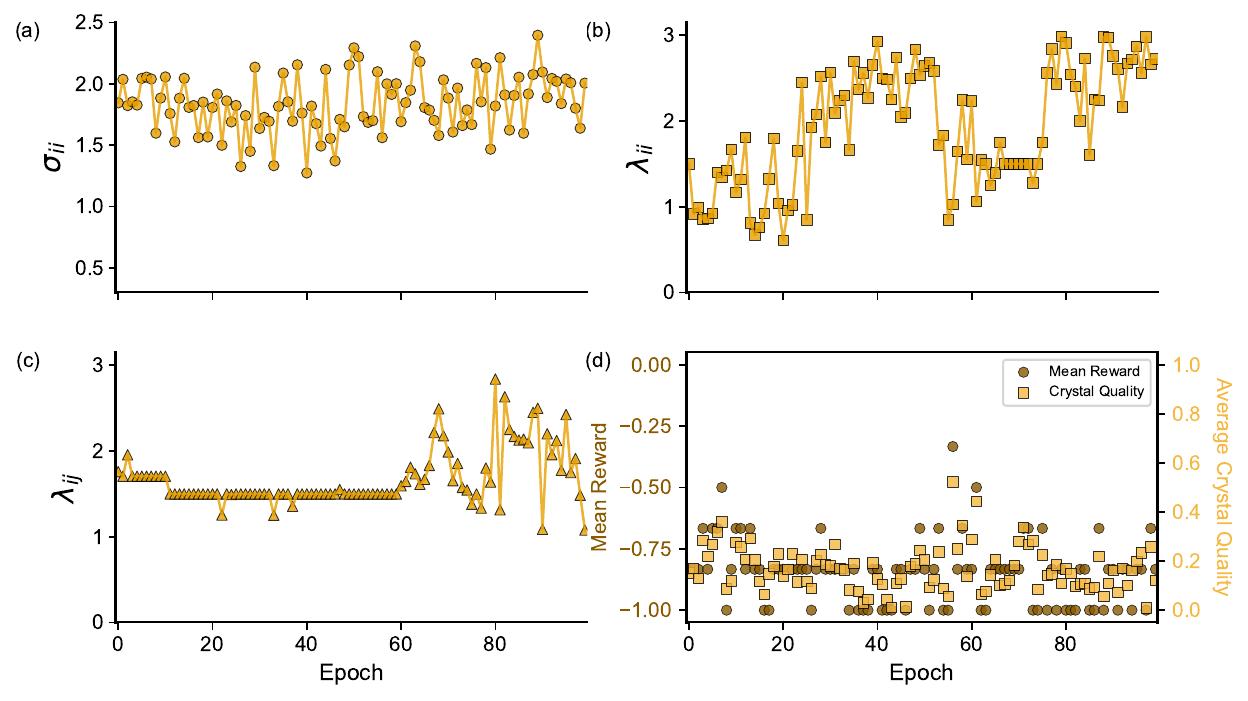}
    \caption{ NEAT training dynamics for the ID of the CD crystal structure. (a)--(c) Evolution of population-averaged values of the interaction parameters $[\sigma_{ii}, \lambda_{ii}, \lambda_{ij}]^{\top}$ over the training epochs of NEAT for CD. Each epoch corresponds to one NEAT generation of six genomes. (d) Evolution of the mean reward (left axis) and average crystal quality (right axis) during training. The reward is $0$ when a parameter set realizes the CD structure and $-1$ otherwise. Crystal quality is defined as the fraction of particles adopting the desired CD local environment.}
    \label{fig:NEAT_CD}
\end{figure*}
It uses the same design space, initial particle configuration and binary reward. The reward is $r = 0$ if the normalized target fraction reaches or exceeds $\epsilon = 0.6$ and $r = -1$ otherwise. The population has six genomes, equal to the $B = 6$ trajectories of GCRL, and one training epoch corresponds to one NEAT generation. As for GCRL, we performed five NEAT training runs for each of the two target structures. Novelty search was used for the first five epochs, after which the search was driven by the objective alone. During training, NEAT samples interaction parameters that realize CD in all five runs, starting within the first five epochs. However, none of the runs reaches the convergence criterion used for GCRL within 100 epochs, as shown in Figure~\ref{fig:NEAT_CD} and Figures~\ref{fig:SI_NEAT_CD_run2}--\ref{fig:SI_NEAT_CD_run5}. This criterion requires all six samples to be successful for five consecutive epochs. We attribute this to weak credit assignment. With a binary reward, all successful genomes tie at $r = 0$ and all failures tie at $r = -1$, so rank-based selection cannot tell a near miss from a distant failure. Because NEAT keeps mutating its population, this criterion is harder for NEAT to meet than for GCRL, whose exploration noise shrinks once successes appear. By the time of first success, the two methods are comparable on CD; for example, GCRL run 1 first forms CD at epoch 5 (Figure~\ref{fig:SI_CD_run1}). The picture is very different for SSS. NEAT does not sample SSS in any of the five runs, as shown in Figures~\ref{fig:SI_NEAT_SSS_run1}--\ref{fig:SI_NEAT_SSS_run5}, and the highest crystal quality reached is 0.54, below the success threshold. NEAT and GCRL both evaluate six simulations per epoch, so their training epochs carry the same simulation cost. As summarized in Table~\ref{tab:training_epochs}, GCRL converges in $39.2 \pm 9.1$ epochs for CD and $37.2 \pm 9.7$ epochs for SSS, whereas NEAT does not converge for either structure within 100 epochs (Figures~\ref{fig:SI_NEAT_CD_run2}--\ref{fig:SI_NEAT_SSS_run5}). NEAT therefore finds parameters that form CD but does not consolidate them into a converged design, and it does not find SSS at all.

We next test the contribution of HER with an ablation on SSS and CD. For each structure, we performed five additional GCRL runs without HER and compared them with the five training runs with HER reported above. The runs without HER are shown in Figures~\ref{fig:SI_SSS_no_HER_run1}--\ref{fig:SI_CD_no_HER_run5}, and the number of training epochs each run needed is summarized in Table~\ref{tab:training_epochs}. For SSS, GCRL converges in $37.2 \pm 9.7$ epochs with HER and in $55.2 \pm 15.8$ epochs without it. For CD, the two cases are close, with $39.2 \pm 9.1$ epochs with HER and $41.6 \pm 9.8$ epochs without it. With five replicates per case, we treat the SSS difference as a trend. GCRL also converges in all ten runs without HER. These results indicate that HER is not required for convergence but can accelerate training, in particular when the target lies further from the initial conditions.

\section{Computational Methods}
\subsection{Inverse Design Problem}

We consider the inverse design (ID) of a binary colloidal system consisting of $N$ particles, whose non-equilibrium assembly under a prescribed thermal protocol yields a desired crystal structure. Let $\mathbf{g} \in \mathcal{G} \subset \mathbb{R}^{K+1}$ denote a target drawn from a finite set of $K$ admissible lattices (with the additional dimension denoting the amorphous state), $\mathbf{s}\in \mathcal{S} \subset \mathbb{R}^K $ the structural state of the system and $\mathbf{a} \in \mathcal{A} \subset \mathbb{R}^{d_a}$ denote a vector of interaction parameters specifying the pair potentials between species with $d_a$ the number of optimized variables. For a fixed distribution of initial conditions and annealing schedule, an MD trajectory generated under $\mathbf{a}$ produces a final configuration $\mathbf{X}_f(\mathbf{a})$ from which a structural descriptor vector is extracted through a local structural analysis map:
  \[\Phi: \mathbb{R}^{N \times d} \to\mathcal{S}, \quad d \in \{2, 3\}\]
 such that $\mathbf{s} = \Phi(\mathbf{X}_f(\mathbf{a}))$.
Let
\[\Psi: \mathcal{S} \rightarrow \mathcal{G} \]
denote the structural classification map assigning descriptor vectors to crystal classes.
The ID problem is then formulated as the search for interaction parameters that maximize the probability that the assembled configuration is classified as the desired structure:
\begin{equation}
\mathbf{a} \in \arg\max_{\mathbf{a} \in \mathcal{A}}
\mathbb{P}\!\left(
\Psi(\mathbf{s}) = \mathbf{g}
\right).
\end{equation}

\subsection{Goal-Conditioned Reinforcement Learning Framework}

\subsubsection{Policy and Value Function Parameterization}

Our approach addresses the sample-efficiency challenges of sparse-reward ID through a hybrid algorithm that combines maximum-entropy policy optimization with hindsight relabeling and performance-adaptive exploration. The framework extends Soft Actor-Critic\cite{haarnoja2018softactorcriticoffpolicymaximum} with stabilization techniques from TD3\cite{fujimoto2018addressingfunctionapproximationerror} and multi-goal learning capabilities from HER\cite{andrychowicz2017hindsight}, while introducing a mechanism for externalized exploration control.

The policy is represented by a neural network $\mu_\theta: \mathcal{S} \times \mathcal{G} \to \mathbb{R}^{d_a}$ that outputs a deterministic mean action conditioned on the current state and desired goal. Unlike standard SAC, which learns both mean and variance parameters, we externalize the exploration variance, sampling actions from:
\begin{equation}
   \tilde{\mathbf{a}}_t \sim \mathcal{N}(\boldsymbol{\mu}_\theta(\mathbf{s}_t, \mathbf{g}), \sigma_t^2 \boldsymbol{I}),
\end{equation}
where $\sigma_t$ is scheduled based on training performance rather than learned (Section~\ref{subsec:noise_scheduler}). This architectural choice decouples the policy's exploitation behavior (encoded in $\boldsymbol{\mu}_\theta$) from its exploration strategy (controlled by $\sigma_t$), enabling explicit manipulation of the exploration-exploitation trade-off through curriculum-like variance annealing.

Actions are mapped to bounded parameter ranges via the hyperbolic tangent:
\begin{equation}
    \mathbf{a} = \frac{\tanh(\tilde{\mathbf{a}}) + 1}{2} \cdot (\mathbf{a}_{\max} - \mathbf{a}_{\min}) + \mathbf{a}_{\min},
\end{equation}
where $(a_{\min}, a_{\max})$ define the physical boundaries of the predefined interaction parameter space.

Value estimation employs twin critics $Q_{\phi_1}(\mathbf{s}, \mathbf{a}, \mathbf{g})$ and $Q_{\phi_2}(\mathbf{s}, \mathbf{a}, \mathbf{g})$ following TD3's clipped double Q-learning paradigm. Each critic approximates the expected return when taking action $a$ in state $\mathbf{s}$ while pursuing goal $\mathbf{g}$. The dual architecture mitigates overestimation bias during policy improvement by optimizing against the more conservative estimate $(\min(Q_{\phi_1}, Q_{\phi_2}))$. 

\subsubsection{Maximum-Entropy Objective with Entropy Scheduling}

The policy is trained to maximize a temperature-weighted entropy-regularized objective, adapting SAC's maximum-entropy framework to the episodic setting:
\begin{equation}
\begin{gathered}
\mathcal{L}_{\text{actor}}
=
\mathbb{E}_{\substack{\mathbf{s},\mathbf{g} \sim \mathcal{D} \\
\mathbf{\tilde{a}} \sim \pi_\theta(\cdot|\mathbf{s}, \mathbf{g})}}
\left[
\alpha_t \log \pi_\theta(\mathbf{a}|\mathbf{s}, \mathbf{g})
-
\min_{i= \{1,2\} } Q_{\phi_i}(\mathbf{s}, \mathbf{a}, \mathbf{g})
\right],
\end{gathered}
\end{equation}
where $\alpha_t$ is a scheduled temperature parameter (Section \ref{sec:temperature_scheduler}) and gradients flow through the reparameterization trick. The entropy term $\alpha_t \log \pi_\theta(\mathbf{a}|\mathbf{s}, \mathbf{g})$ incorporates the Jacobian correction for the tanh transformation:
\begin{equation}
\log \pi_\theta(\mathbf{a}\mid \mathbf{s},\mathbf{g}) =
\sum_{j=1}^{d_a}
\Big[
\log \mathcal{N}\big(\tilde{\mathbf{a}}_j;\mu_\theta^{(j)}(\mathbf{s},\mathbf{g}),\sigma_t^2\big)
-\log\big(1-\tanh^2(\tilde{\mathbf{a}}_j)+\epsilon \big)
\Big],
\end{equation}
where $\epsilon = 10^{-6}$ ensures numerical stability. This formulation encourages the policy to maintain distributional diversity early in training ($\alpha_t$ large), gradually transitioning to exploitation as the temperature decays. Because $\sigma_t$ is set by the schedule rather than learned, the entropy term acts on the policy only through the tanh correction, and it is switched off after $T_{\text{decay}}=5$ epochs (Section~\ref{sec:temperature_scheduler}).

Critic networks are trained via supervised learning over the training signals.
Since each assembly trajectory terminates in a single step, the desired objective simplifies to the immediate reward without bootstrapping:
\begin{equation}
\mathcal{L}_{\text{critic}}
=
\mathbb{E}_{(\mathbf{s},\mathbf{a},r,\mathbf{s}',\mathbf{g})\sim\mathcal{D}}
\Big[\Big( Q_{\phi_1}(\mathbf{s},\mathbf{a},\mathbf{g})-r(\mathbf{s'},\mathbf{g})\Big)^2
+
\Big( Q_{\phi_2}(\mathbf{s},\mathbf{a},\mathbf{g})-r(\mathbf{s'},\mathbf{g})\Big)^2
\Big].
\end{equation}
The mapping of state to reward signal for the policy is a piecewise function that eliminates the need for smooth surrogate objectives:
\begin{equation}
    r(\mathbf{s}', \mathbf{g}) =
    \begin{cases}
        0 & \text{if } s'_g \geq \epsilon \\
        -1 & \text{otherwise},
    \end{cases}
\end{equation}
where $s'_g$ is the normalized fraction of the desired structure in the final state, and $\epsilon=0.6$ is a success threshold. We set $\epsilon = 0.6$ so that more than half of the realized structure adopts the target local environment. This formulation treats assembly as a satisfiability problem in which configurations either meet the structural criterion ($r = 0$) or fail ($r = -1$), with no intermediate credit assignment. It reflects the physical objective of structure realization, and avoids introducing bias through hand-crafted similarity metrics.

\subsubsection{Hindsight Experience Replay for Multi-Goal Learning}

Sparse binary rewards provide minimal learning signal when the agent consistently fails to achieve the intended goal. To address this, we implement a dual-storage hindsight strategy inspired by HER\cite{andrychowicz2017hindsight}. Each transition generated during exploration is stored twice in the replay buffer $\mathcal{D}$:
\[
\textbf{Original goal:}\quad
(\mathbf{s}, \mathbf{a}, r, \mathbf{s}', \mathbf{g}), \qquad
\textbf{Achieved goal:}\quad
(\mathbf{s}, \mathbf{a}, r', \mathbf{s}', \mathbf{g}').
\]
This relabeling scheme densifies the reward distribution by treating unintended structures as valid outcomes. Thus, even when the agent fails to produce the desired lattice, it learns that the chosen interaction parameters do successfully self-assemble some alternative structure. This mechanism is a data augmentation strategy, used for cold-start exploration by replacing a binary success signal with more achievable outcomes, each contributing to learning. From a physical perspective, this allows alternative assembled structures to be treated as informative outcomes, rather than failures, reflecting the presence of competing phases in the SA landscape.

\subsubsection{Performance-Based Noise Scheduling}
\label{subsec:noise_scheduler}

This scheduling strategy is inspired by exploration-exploitation trade-offs studies in the multi-armed bandit literature\cite{robbins1952some}. The exploration standard deviation $\sigma_t$ adapts dynamically based on the empirical success rate during policy rollouts, implementing a performance-driven curriculum. Let $B$ denote the number of sampled transitions (MD rollouts) per training epoch. In all experiments, we fix $B=6$. Let $p_t$ denote the fraction of transitions in the current batch that successfully assemble the desired structure. Defining
$\Delta \mathbf{a} = \mathbf{a}_{\max} - \mathbf{a}_{\min}$ and $\Delta \sigma = \sigma_{\text{hi}}-\sigma_{\text{lo}}$, the noise schedule follows:
\begin{equation}
\boldsymbol{\sigma}_{t+1} =
\begin{cases}
\sigma_{\text{hi}} \Delta \mathbf{a}
& t < e_{\text{explore}}
\\[4pt]
\Big[
\Delta \sigma
(1-p_t)^B
+
\sigma_{\text{lo}}
\Big]
\Delta \mathbf{a}
& \text{otherwise},
\end{cases}
\end{equation}
where $\sigma_{\text{hi}} = 0.40$ and  $\sigma_{\text{lo}} = 0.005$ are the largest and smallest noise levels, as fractions of the parameter range,  $e_{\text{explore}}$ is the number of epochs determined to initial exploration. With the exponent $B$, the noise drops sharply as soon as any simulation in the batch succeeds: one success out of six reduces it to about one third of its maximum, and two successes to about one tenth. This schedule is loosely analogous to thermodynamic annealing protocols in MD simulations, in which fluctuations are reduced as the system approaches the desired structure.

\subsubsection{Temperature Scheduling}
\label{sec:temperature_scheduler}

The entropy coefficient $\alpha_t$ decays linearly to shift the policy from exploration to exploitation:
\begin{equation}
    \alpha_t =
    \begin{cases}
        1.0 - \frac{t}{T_{\text{decay}}} & \text{if } t < T_{\text{decay}} \\
        0.0 & \text{otherwise},
    \end{cases}
\end{equation}
where $T_{\text{decay}}$ is a tunable hyper parameter which in our case was set equal to 5. This schedule complements the noise scheduler by reducing the entropic pressure on the policy as training progresses, allowing $\mu_\theta$ to converge to deterministic, high-performing actions. The entropy term promotes exploration of the interaction landscape, analogous to initializing the system at high temperatures to avoid kinetically arrested states.

\subsubsection{Network Architecture}
  \label{subsec:network_architecture}

  The actor $\mu_\theta$ and twin critics $Q_{\phi_1}, Q_{\phi_2}$ are each
  implemented as fully connected networks with two hidden layers of width 32,
  preceded by a bottleneck layer of width 20, and Tanh activations throughout.

  Both actor and critics are optimized with Adam\cite{kingma2015adam}. The actor uses a learning rate
  of $3 \times 10^{-3}$ and the critics $3 \times 10^{-4}$. Per training epoch,
  10 critic gradient steps are taken before a single actor update. This asymmetric update schedule lets the critics learn
  the Q-landscape before the policy is adjusted.

\subsection{Molecular Dynamics Protocol}
\label{subsec:MD protocol}
We employ a modified Lennard--Jones formalism\cite{ashbaugh_natively_2008} to describe the particle interactions in the mixture. The pair potential, the reduction to like- and unlike-particle parameters, the Langevin dynamics settings, and the cooling protocol follow Wei et al.\cite{s17}. In essence, we aim to investigate and tune the role of attraction:
\begin{equation}
u_{ij}(r) =
\begin{cases}
u^{\mathrm{LJ}}_{ij}(r) + (1 - \lambda_{ij}) \, \varepsilon_{ij} & r \le 2^{1/6}\sigma_{ij} \\
\lambda_{ij} \, u^{\mathrm{LJ}}_{ij}(r) & r > 2^{1/6}\sigma_{ij},
\end{cases}
\label{eq:modified_LJ}
\end{equation}
where $u^{\mathrm{LJ}}_{ij}(r)$ is the standard Lennard--Jones potential\cite{J_E_Lennard-Jones_1931}:
\begin{equation}
u^{\mathrm{LJ}}_{ij}(r) = 4\varepsilon_{ij}
\left[
\left(\frac{\sigma_{ij}}{r}\right)^{12}
-
\left(\frac{\sigma_{ij}}{r}\right)^{6}
\right].
\end{equation}
In this expression, $r$ denotes the center-to-center distance between two particles, and $\sigma_{ij}$ is the distance at which the standard Lennard--Jones potential crosses zero (often interpreted as the effective particle diameter). The parameter $\lambda_{ij}$ sets the depth of the attractive well, $\lambda_{ij}\varepsilon_{ij}$. For $\lambda_{ij} = 0$, the interaction reduces to the Weeks--Chandler--Andersen (WCA)\cite{WCA} potential while for  $\lambda_{ij} = 1.0$, the interaction represents the typical Lennard-Jones potential. In this study, however, we focus on the regime of enthalpically driven interactions ($\lambda_{ij} > 0$). We consider a binary system with interaction parameters satisfying $\varepsilon_{AA} = \varepsilon_{AB} = \varepsilon_{BB} = \varepsilon$, where $\varepsilon$ sets the characteristic interaction energy scale. Additionally, we constrain like-particle interactions as $\sigma_{AA} = \sigma_{BB} = \sigma_{ii}$ and $\lambda_{AA} = \lambda_{BB} = \lambda_{ii}$. With $\sigma_{AB}=1$ fixed as the unit of length, the design parameters are $\mathbf{a} = [\sigma_{AA}, \lambda_{AA}, \lambda_{AB}]^{\top} \in \mathbb{R}^3$; for BTr, $\sigma_{BB}$ is varied instead, with $\sigma_{AA}=\sigma_{AB}=1$.

To define the thermodynamic conditions under which SA is studied, we perform out-of-equilibrium MD simulations using HOOMD-blue (version 5.2.0)\cite{ANDERSON2020109363}. The simulations are carried out at constant number of particles and fixed simulation box dimensions, while the temperature is varied according to an annealing schedule. The reduced temperature is defined as $T^* = k_B T/\varepsilon$.
The particle dynamics are governed by Langevin equations of motion. The simulation timestep is $\Delta t = 0.001\,\tau$, and the particle friction coefficient is set to $\gamma = 0.1\,m/\tau$, where $m$ is the particle mass (taken to be identical for all species) and $\tau = \sqrt{m \sigma^2/\varepsilon}$ is the characteristic Lennard--Jones time unit. Here, $\sigma$ $=\sigma_{AB}$ is the unit of length.

At the beginning of each simulation, the system is initialized at $T^*=1$ to provide sufficient thermal energy for overcoming kinetic barriers and glass states. Temperature is then gradually quenched to $T^*=0.01$ over the course of the simulation in order to promote low-energy states. This protocol drives the evolution of the system under controlled cooling in out-of-equilibrium simulations. During training runs, the system evolves under the cooling protocol for $10^4 \tau$, while validation runs simulate a time period of $10^5 \tau$.  At low temperatures, thermal fluctuations are strongly suppressed, and the system dynamics are dominated by interparticle interactions, allowing us to focus on the role of the interaction potential in directing structure formation.

To improve computational efficiency of training, all interaction parameter sets are evaluated in parallel at each training epoch. The initial configurations for the MD simulations were constructed as follows: each primitive lattice vector characterizing a desired structure was extracted and used to generate the corresponding crystal lattice. The simulation box was then expanded isotropically to $3.0$ times its initial volume, and the configuration was prepared by thermalizing the system to $T^* = 1$, and simulating it using Weeks--Chandler--Andersen (WCA) potentials with $\sigma_{ii} = \sigma_{ij} = 2.2$ for $3 \times 10^{4}\tau$. Lastly, the generated configurations were relaxed with the FIRE energy minimization method\cite{FIREPhysRevLett.97.170201}.

Training runs are performed under dilute conditions, with system sizes of $576$ (2D) and $1000$ (3D) particles. Validation runs are first performed at the training density with the system size increased to $15000$--$16000$ particles, repeated ten times per system. To assess the robustness of the designed pair potentials, we further validate them over a density sweep spanning $1/8$ to $4$ times the training density at fixed particle number. All systems are equimolar, apart from the BTr system, which has a $2{:}1$ composition ratio. Table~\ref{tab:Number_densities_across_training_and_validation} summarizes the number density values and particle counts used in MD simulations during both training and validation runs for each desired crystal structure.
 \begin{table}[h]
\centering
\small
  \caption{Number densities and particle counts for training and validation runs for different target systems}
  \label{tab:Number_densities_across_training_and_validation} 
  \begin{tabular*}{0.6\textwidth}{@{\extracolsep{\fill}}lcc}
  \hline
  \textbf{System} & \textbf{Number Density} & \textbf{$N_\text{particles}$} \\
  \hline

  \multicolumn{3}{c}{Validation, training density}\\
  BTr & 0.128 & 15129 \\
  OHC, SSS, SL & 0.128 & 15000 \\
  BCC, CD, SC & 0.082 & 16000 \\
  \hline

  \multicolumn{3}{c}{Validation, density sweep$^{a}$} \\
  BTr & 0.016--0.512 & 15129 \\
  OHC, SSS, SL & 0.016--0.512 & 15000 \\
  BCC, CD, SC & 0.0103--0.328 & 16000 \\
  \hline

  \multicolumn{3}{c}{Training} \\
  2D   & 0.128 & 576  \\
  3D   & 0.082 & 1000 \\
  \hline

  \end{tabular*}\par
    \noindent\parbox{0.6\textwidth}{\footnotesize $^{a}$~Five densities at $1/8$, $1/4$, $1/2$, $2$ and $4$ times the training density}
  \end{table}

\subsection{Structure Classification}
\label{subsec:Structural Classification}
To quantify SA outcomes, we employ structural classification methods to identify particles belonging to the desired phases. For three-dimensional systems, we use OVITO (version 3.11.3) polyhedral template matching (PTM) method\cite{PTM_Larsen_2016} and the identify diamond structure (IDS) method\cite{IDS_MARAS201613}. For two-dimensional systems, we use the common neighbor analysis (CNA) method\cite{CNA_Stukowski_2012}. These approaches allow us to compute the fraction of particles that assemble into the desired structure.  Furthermore, we isolate spatial groupings of these identified phases using OVITO's cluster analysis modifier\cite{OVITO_Stukowski_2010}, which utilizes a connected components algorithm to partition the neighbor graph into discrete, isolated clusters based on a user-defined connectivity criterion.

\section{Conclusions}

In this work, we demonstrate that a GCRL framework can be used for the targeted ID of binary colloidal crystal lattices using relatively simple isotropic pair potentials. Rather than relying on similarity metrics and smooth thermodynamic response functions\cite{shell2008,digalchemy}, GCRL evaluates ID success directly through the structural classification of realized configurations generated by MD simulations. This capability is especially relevant for SA problems where mapping between pair potentials and structural performance is highly non-linear and successful crystallization pathways are confined to narrow regions of the pair-potential design space.

An important feature of the GCRL approach is its generalizability. Because GCRL relies only on the extraction of suitable structural descriptors, it can be extended to other crystal motifs without any fundamental reformulation, provided that a classifier can recognize the new target, including its arrangement of species. Within this setting, the incorporation of HER\cite{andrychowicz2017hindsight} adds learning signal from runs that form a non-target crystal by relabeling achieved configurations as alternative goals. This enables useful augmentation of the simulation data. In the benchmark against relative-entropy minimization and NEAT on CD and SSS, with all methods started without a physics-based initial guess, GCRL converges for both structures in about 40 epochs, while NEAT does not converge for either structure within 100 epochs at the same simulation cost per epoch, and relative-entropy minimization does not recover either target. Relative-entropy minimization either settles on parameters that form non-target structures or oscillates between the bounds of the design space. The stochastic policy with adaptive noise scheduling may help GCRL avoid this behavior. NEAT samples CD but does not converge to a design, and it never samples SSS. The replay buffer, which reuses all past simulations, may contribute to this difference. The HER ablation on SSS and CD shows that HER is not required for convergence but can accelerate training.

The 2D OHC and 3D CD analogs follow different assembly pathways despite similar converged parameters (see Table~\ref{tab:COnverged_MAPP_Values_DONE}), suggesting that assembly trajectories are shaped not only by the pair potentials, but are also influenced by the dimensionality of the system and the coordination number of the target crystal structure. Whether the observed kinetic signatures reflect distinct nucleation mechanisms or are artifacts of the cooling protocol requires further controlled study. The temporal separation between clustering and crystallization could arise from a structural relaxation lag, since low temperatures may promote rapid nuclei formation while also limiting the ability to rearrange and diffuse before the system freezes into the ordered phase.

More broadly, these results reveal several findings into the ID of colloidal SA systems. First, for six out of the seven studied target crystal structures (SL, OHC, BTr, SC, BCC, CD), the target crystal structure is realized even when like-particle attraction strength exceeds that of unlike-particle interactions — a regime where demixing would be expected if like and unlike pairs acted over the same range. Furthermore, OHC and SC each possess a successful crystallization case where like-particle attraction strength exceeds that of unlike-particle interactions by more than a factor of 2.5. Whether the binary crystal is thermodynamically stable in this regime or kinetically selected under the cooling protocol requires dedicated phase-diagram calculations. Second, analysis of the converged interaction parameters across all desired structures reveals that $\sigma_{ii}$ values fall in narrow ranges that, for most targets, are set by the like-neighbor distance of the target lattice, whereas no clear pattern emerges for the $\lambda$ parameters. This indicates that the ratio $\sigma_{ii}/\sigma_{ij}$ is a primary design parameter for pair potentials, consistent with relative-entropy designs\cite{s17}, while $\lambda$ spans a regime of values capable of yielding the target structure. Because the cooling ramp spans two decades in temperature, the overall attraction strength mainly sets the temperature at which the crystal forms, which may explain the broad range of successful $\lambda$ values. Consequently, the ID problem exhibits a many-to-one mapping between interaction parameters and assembled structures, highlighting an inherent degeneracy in the solution space.

The proposed ID framework employs single-well isotropic pair potentials, which capture radial correlations but do not explicitly encode angular dependence. While single-well isotropic potentials keep the interaction form physically simple, they limit the range of structural features that can be realized, particularly for structures that differ primarily in orientational correlations. In this context, anisotropic building blocks, such as patchy particles\cite{PP1C4SM00587B,PP2doi,PP3doi}, provide an experimentally relevant route to encoding directional interactions, although they fall outside the scope of the present study. As demonstrated here, isotropic single-well potentials also struggle to distinguish between polymorphs that differ only in stacking sequence, such as CD (A--B--C-A--B-C) and HD (A--B--A--B). In addition, reinforcement learning inherently relies on iterative interaction with the environment (MD simulations) and is therefore sample-intensive when navigating the interaction parameter space. Finally, the bounds of the parameter space must be specified in advance, which requires some prior knowledge of the interaction range relevant to the target system. The reward also depends on the structural classifier: a classifier that checks only local geometry can accept structures that differ from the target in the arrangement of species or in lattice spacing, so the classifier must be chosen with care for each target.

Despite the successful realization of these structures, several mechanistic questions remain open. Chief among them is whether the observed crystallization pathways reflect intrinsic thermodynamic behavior or are kinetic artifacts of the annealing protocol. Although lower temperatures reduce the barrier to clustering, they simultaneously suppress particle diffusivity and limit structural relaxation. The thermodynamic boundaries between demixing and binary crystal formation also warrant closer examination, mapping the phase space over which target structures remain stable, and determining how cooling protocol influences the final realized structure. Furthermore, future emphasis will be placed on employing physical models of experimentally realizable systems — such as DNA-functionalized colloids — aiming to translate these inverse design principles into configurations that enable direct laboratory implementation.

\section*{Author contributions}
\textbf{H.P.:} Conceptualization, Methodology, Software, Formal analysis, Investigation, Visualization, Writing – original draft, Writing – review \& editing. 
\textbf{R.S.:} Conceptualization, Methodology, Software, Formal analysis, Investigation, Visualization, Writing – original draft, Writing – review \& editing. 
\textbf{B.H.W.:} Conceptualization, Writing – review \& editing. 
\textbf{J.M.:} Conceptualization, Writing – review \& editing, Supervision, Project administration, Funding acquisition 
\textbf{A.M.:} Conceptualization, Writing – review \& editing, Supervision, Project administration, Funding acquisition.

\section*{Conflicts of interest}
There are no conflicts to declare.

\section*{Data availability}
The data supporting the findings of this study are available from the corresponding author upon reasonable request. \\ The codes can be found in the GitHub repository: \url{https://github.com/Mesbah-Lab-UCB/GCRL-for-InvDes-of-Colloidal-Crystals}

\section*{Acknowledgements}
This research was supported by the U.S. Army Research Office under Grant No. W911NF2410245. Harry Papargyriou acknowledges support from the Onassis Foundation.

\bibliographystyle{unsrtnat}
\bibliography{references}

\clearpage
\appendix
\section*{Supplementary Information}
\setcounter{figure}{0}
\setcounter{table}{0}
\setcounter{equation}{0}
\renewcommand{\thefigure}{S\arabic{figure}}
\renewcommand{\thetable}{S\arabic{table}}
\renewcommand{\theequation}{S\arabic{equation}}
\renewcommand{\theHfigure}{S\arabic{figure}}
\renewcommand{\theHtable}{S\arabic{table}}
\renewcommand{\theHequation}{S\arabic{equation}}
\begin{table}[H]
\centering
\caption{%
  Converged interaction parameters for each target structure.
}

\label{tab:COnverged_MAPP_Values_DONE}

\setlength{\tabcolsep}{6pt}
\begin{tabular}{llcccccc}
\toprule
Structure 
  & $\sigma_{AA}$
  & $\sigma_{BB}$
  & $\sigma_{AB}$
  & $\lambda_{AA}$
  & $\lambda_{AB}$
  & $\lambda_{AA}/\lambda_{AB}$ \\
\midrule
\multirow{1}{*}{OHC}
      & 1.898 & 1.898 & 1.000 & 0.454 & 2.968 & 0.153 \\

\multirow{1}{*}{SL}
  & 1.562 & 1.562 & 1.000 & 0.976 & 1.210 & 0.806 \\

\multirow{1}{*}{SSS}
       & 0.405 & 0.405 & 1.000 & 0.116 & 1.395 & 0.083 \\

\multirow{1}{*}{BCC}
       & 1.190 & 1.190 & 1.000 & 0.710 & 1.346 & 0.527 \\

\multirow{1}{*}{CD}
       & 1.875 & 1.875 & 1.000 & 0.734 & 1.363 & 0.539 \\

\multirow{1}{*}{SC}
       & 1.589 & 1.589 & 1.000 & 1.042 & 1.034 & 1.008 \\

\multirow{1}{*}{BTr}
        & 1.000 & 1.451 & 1.000 & 1.011 & 1.635 & 0.619 \\
\bottomrule
\end{tabular}

\medskip
\caption{%
  Training epochs needed by each run for every target structure, with and without HER, with the mean and sample standard deviation (Std) across runs.
}

\label{tab:training_epochs}

\setlength{\tabcolsep}{6pt}
\begin{tabular}{llccccccc}
\toprule
Structure & HER & Run 1 & Run 2 & Run 3 & Run 4 & Run 5 & Mean & Std \\
\midrule
BCC & Yes & 32 & 26 & 45 & 15 & 13 & 26.2 & 13.1 \\
BTr & Yes & 12 & 13 & 14 & 13 & 16 & 13.6 & 1.5 \\
CD  & Yes & 47 & 48 & 33 & 27 & 41 & 39.2 & 9.1 \\
CD  & No  & 47 & 43 & 52 & 40 & 26 & 41.6 & 9.8 \\
OHC & Yes & 66 & 36 & 40 & 33 & 63 & 47.6 & 15.7 \\
SC  & Yes & 14 & 12 & 12 & 13 & 11 & 12.4 & 1.1 \\
SL  & Yes & 26 & 14 & 15 & 12 & 13 & 16.0 & 5.7 \\
SSS & Yes & 42 & 39 & 35 & 48 & 22 & 37.2 & 9.7 \\
SSS & No  & 61 & 80 & 40 & 46 & 49 & 55.2 & 15.8 \\
\bottomrule
\end{tabular}

\end{table}

\clearpage
  \begin{figure}[p]
      \centering
      \includegraphics[width=\textwidth, height=0.42\textheight, keepaspectratio]{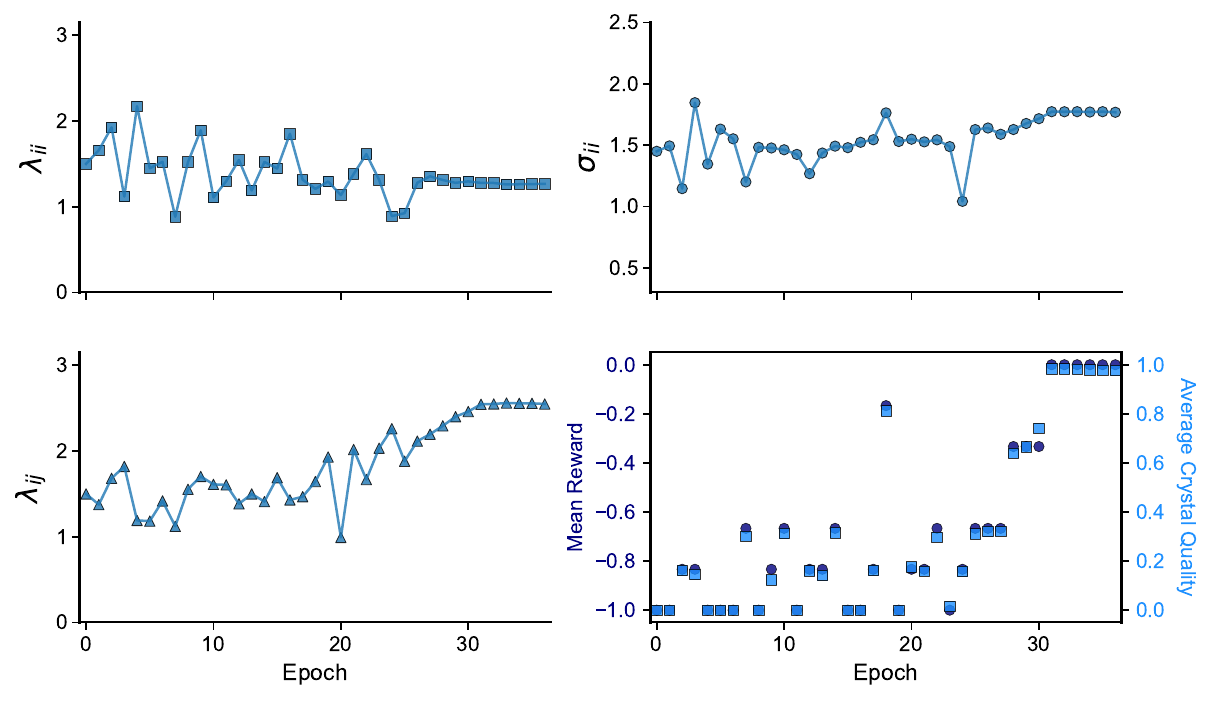}
      \caption{GCRL training dynamics for OHC (run 2 of 5). The first three panels show the evolution
      of mean interaction parameters $[\sigma_{ii}, \lambda_{ii},
      \lambda_{ij}]^{\top}$ over training epochs. The bottom-right panel shows the mean reward
      (left axis) and average crystal quality (right axis) per epoch.}
      \label{fig:SI_OHC_run1}
  \end{figure}%
  \clearpage
  \begin{figure}[p]
      \centering
      \includegraphics[width=\textwidth, height=0.42\textheight, keepaspectratio]{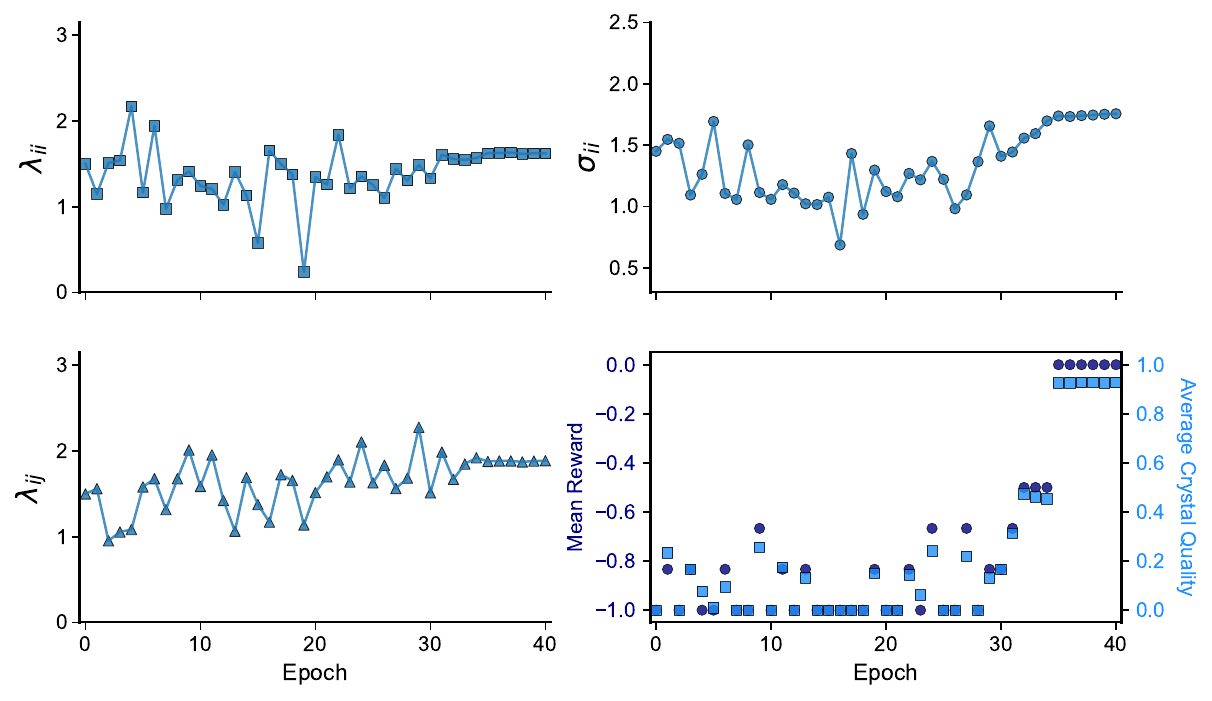}
      \caption{GCRL training dynamics for OHC (run 3 of 5). The first three panels show the evolution
      of mean interaction parameters $[\sigma_{ii}, \lambda_{ii},
      \lambda_{ij}]^{\top}$ over training epochs. The bottom-right panel shows the mean reward
      (left axis) and average crystal quality (right axis) per epoch.}
      \label{fig:SI_OHC_run2}
  \end{figure}%
  \clearpage
  \begin{figure}[p]
      \centering
      \includegraphics[width=\textwidth, height=0.42\textheight, keepaspectratio]{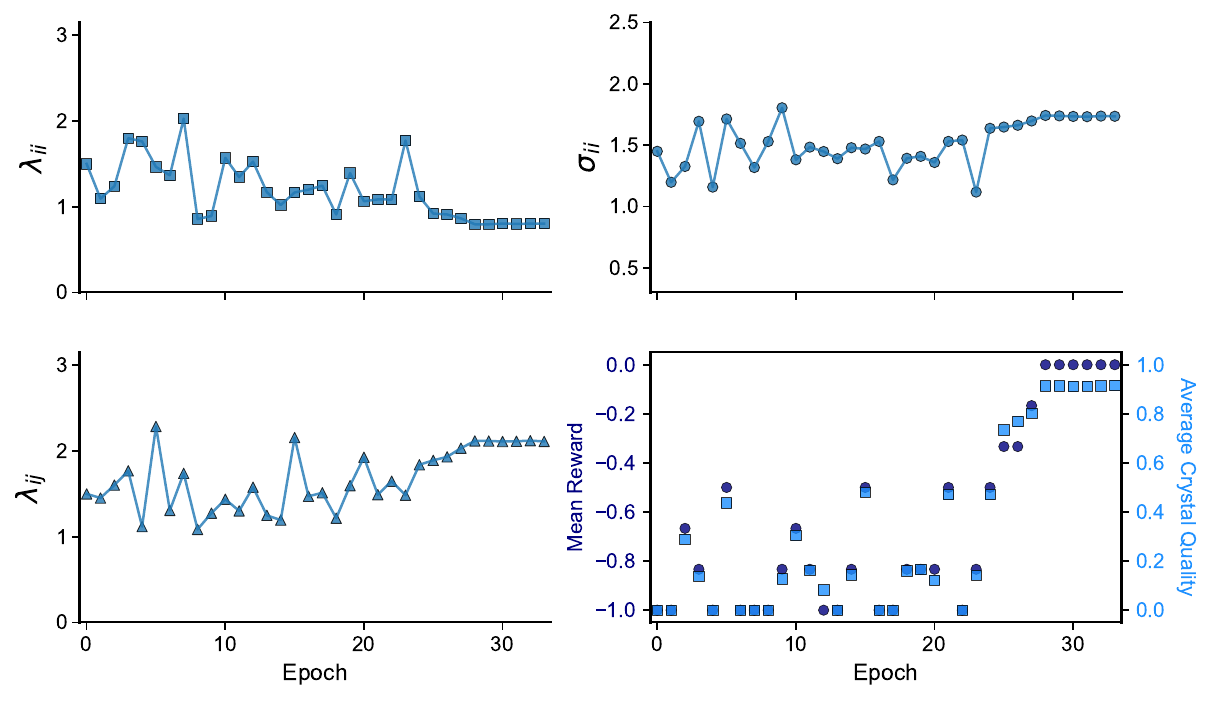}
      \caption{GCRL training dynamics for OHC (run 4 of 5). The first three panels show the evolution
      of mean interaction parameters $[\sigma_{ii}, \lambda_{ii},
      \lambda_{ij}]^{\top}$ over training epochs. The bottom-right panel shows the mean reward
      (left axis) and average crystal quality (right axis) per epoch.}
      \label{fig:SI_OHC_run3}
  \end{figure}%
  \clearpage
  \begin{figure}[p]
      \centering
      \includegraphics[width=\textwidth, height=0.42\textheight, keepaspectratio]{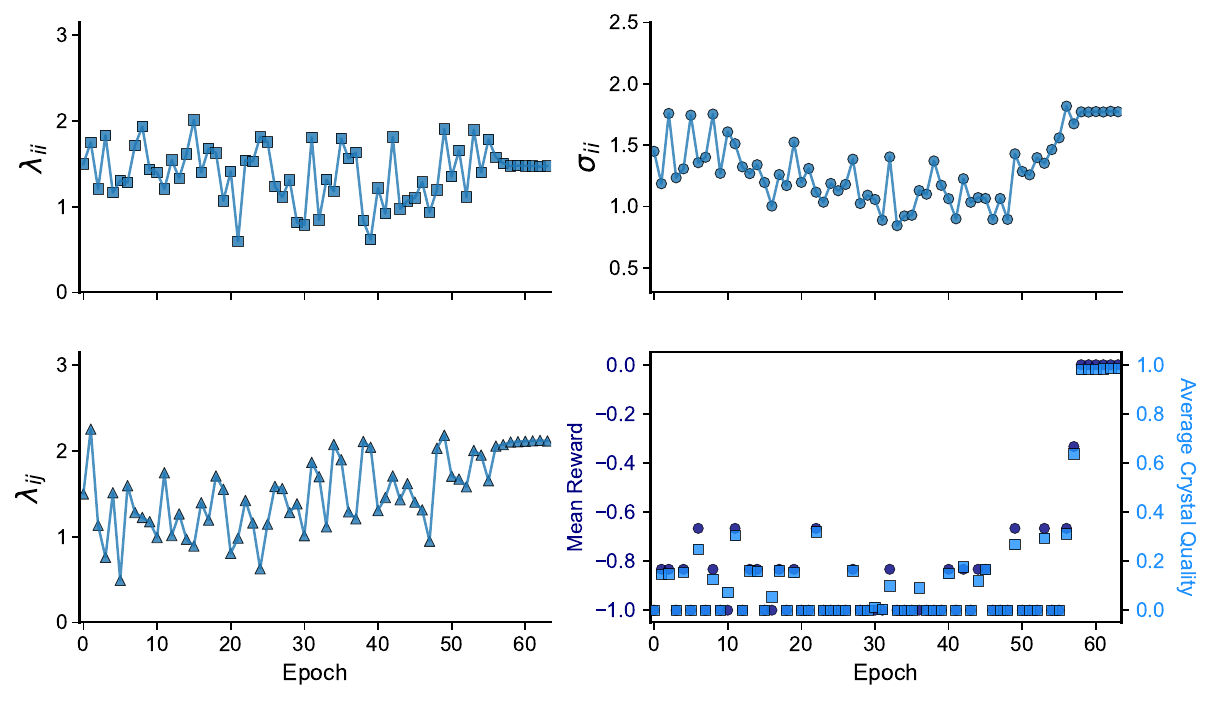}
      \caption{GCRL training dynamics for OHC (run 5 of 5). The first three panels show the evolution
      of mean interaction parameters $[\sigma_{ii}, \lambda_{ii},
      \lambda_{ij}]^{\top}$ over training epochs. The bottom-right panel shows the mean reward
      (left axis) and average crystal quality (right axis) per epoch.}
      \label{fig:SI_OHC_run4}
  \end{figure}%
  \clearpage

  \begin{figure}[p]
      \centering
      \includegraphics[width=\textwidth, height=0.42\textheight, keepaspectratio]{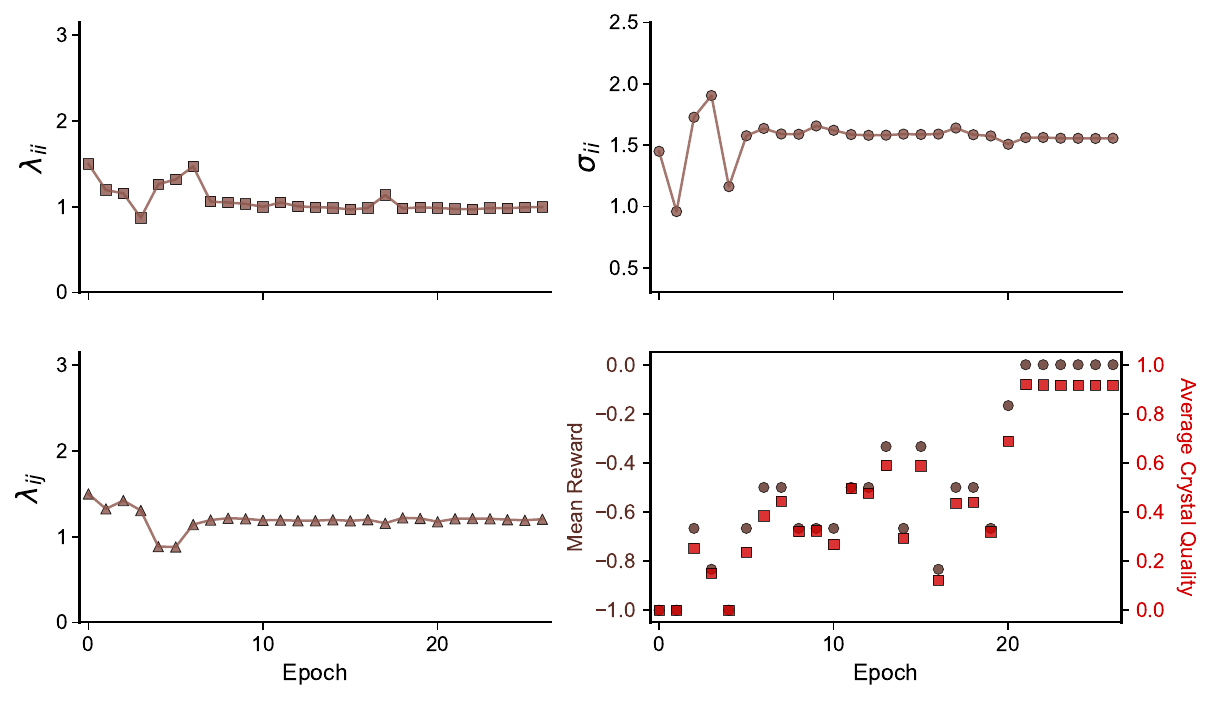}
      \caption{GCRL training dynamics for SL (run 1 of 5). The first three panels show the evolution
      of mean interaction parameters $[\sigma_{ii}, \lambda_{ii},
      \lambda_{ij}]^{\top}$ over training epochs. The bottom-right panel shows the mean reward
      (left axis) and average crystal quality (right axis) per epoch.}
      \label{fig:SI_SL_run1}
  \end{figure}%
  \clearpage
  \begin{figure}[p]
      \centering
      \includegraphics[width=\textwidth, height=0.42\textheight, keepaspectratio]{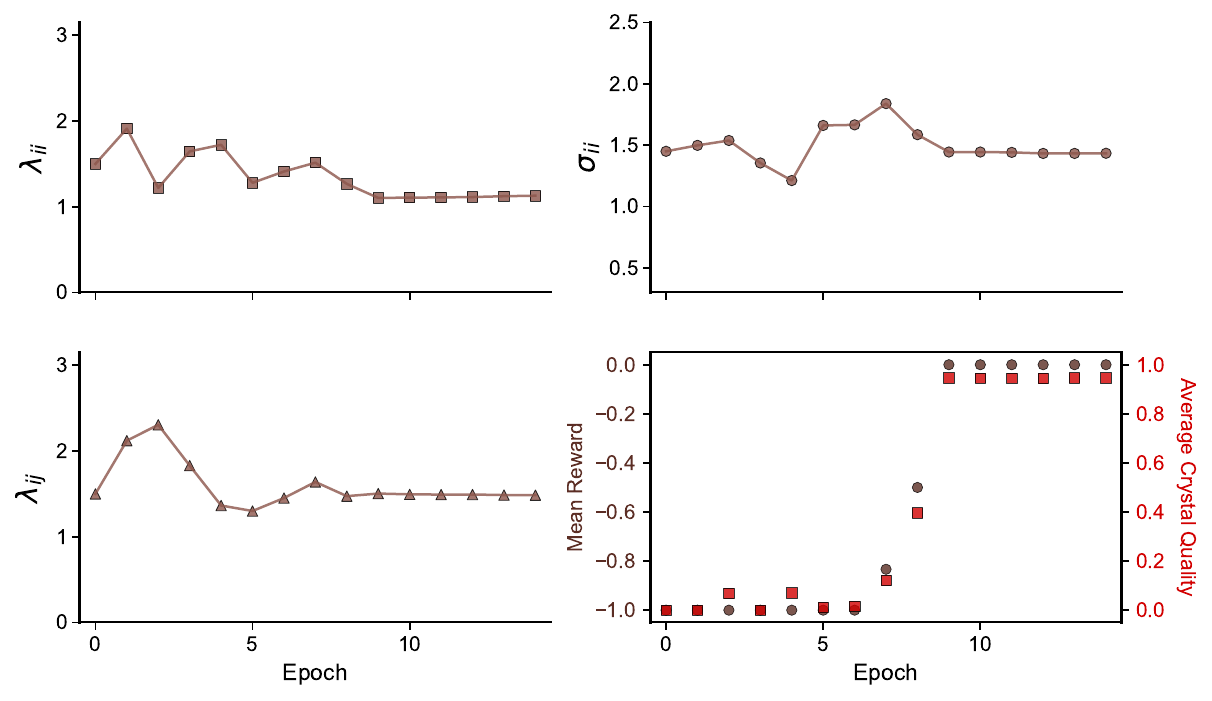}
      \caption{GCRL training dynamics for SL (run 2 of 5). The first three panels show the evolution
      of mean interaction parameters $[\sigma_{ii}, \lambda_{ii},
      \lambda_{ij}]^{\top}$ over training epochs. The bottom-right panel shows the mean reward
      (left axis) and average crystal quality (right axis) per epoch.}
      \label{fig:SI_SL_run2}
  \end{figure}%
  \clearpage
  \begin{figure}[p]
      \centering
      \includegraphics[width=\textwidth, height=0.42\textheight, keepaspectratio]{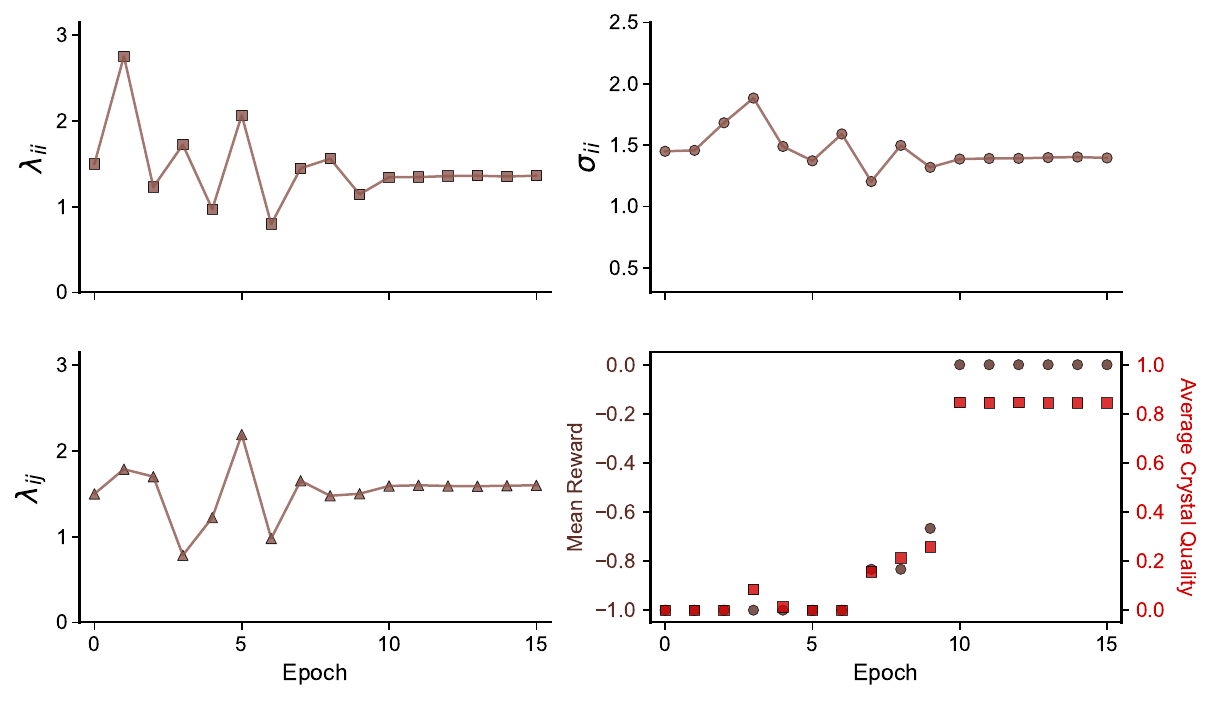}
      \caption{GCRL training dynamics for SL (run 3 of 5). The first three panels show the evolution
      of mean interaction parameters $[\sigma_{ii}, \lambda_{ii},
      \lambda_{ij}]^{\top}$ over training epochs. The bottom-right panel shows the mean reward
      (left axis) and average crystal quality (right axis) per epoch.}
      \label{fig:SI_SL_run3}
  \end{figure}%
  \clearpage
  \begin{figure}[p]
      \centering
      \includegraphics[width=\textwidth, height=0.42\textheight, keepaspectratio]{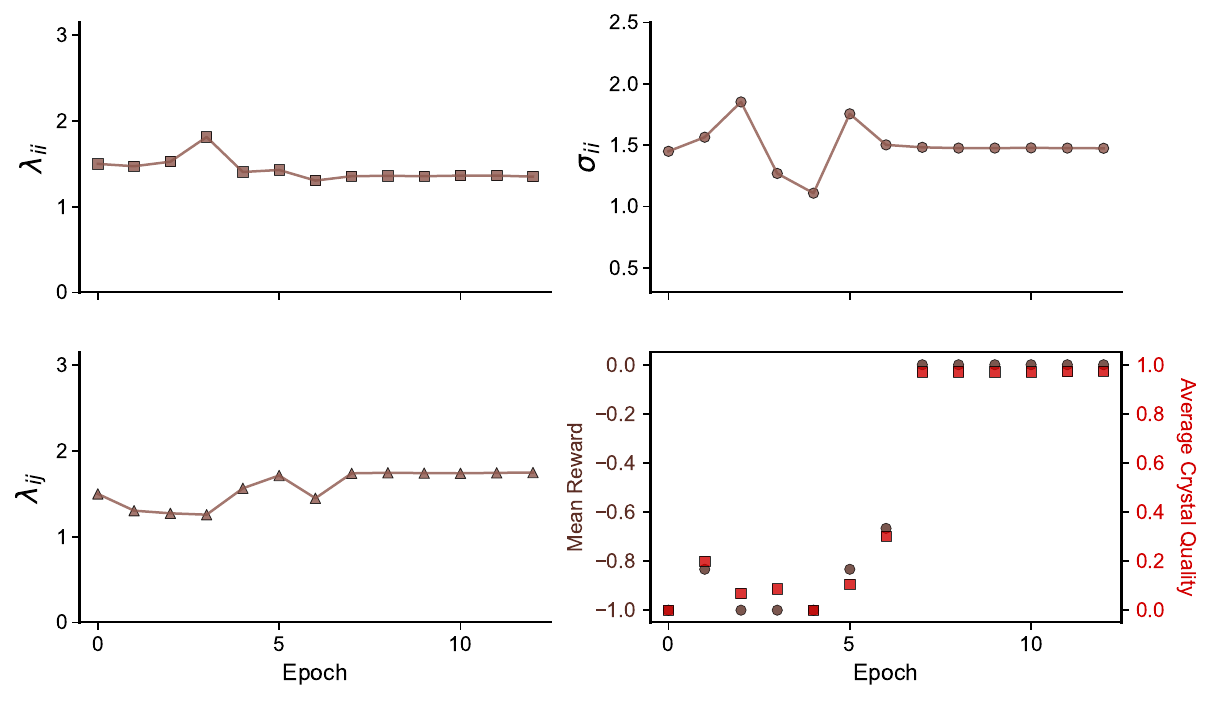}
      \caption{GCRL training dynamics for SL (run 4 of 5). The first three panels show the evolution
      of mean interaction parameters $[\sigma_{ii}, \lambda_{ii},
      \lambda_{ij}]^{\top}$ over training epochs. The bottom-right panel shows the mean reward
      (left axis) and average crystal quality (right axis) per epoch.}
      \label{fig:SI_SL_run4}
  \end{figure}%
  \clearpage
  \begin{figure}[p]
      \centering
      \includegraphics[width=\textwidth, height=0.42\textheight, keepaspectratio]{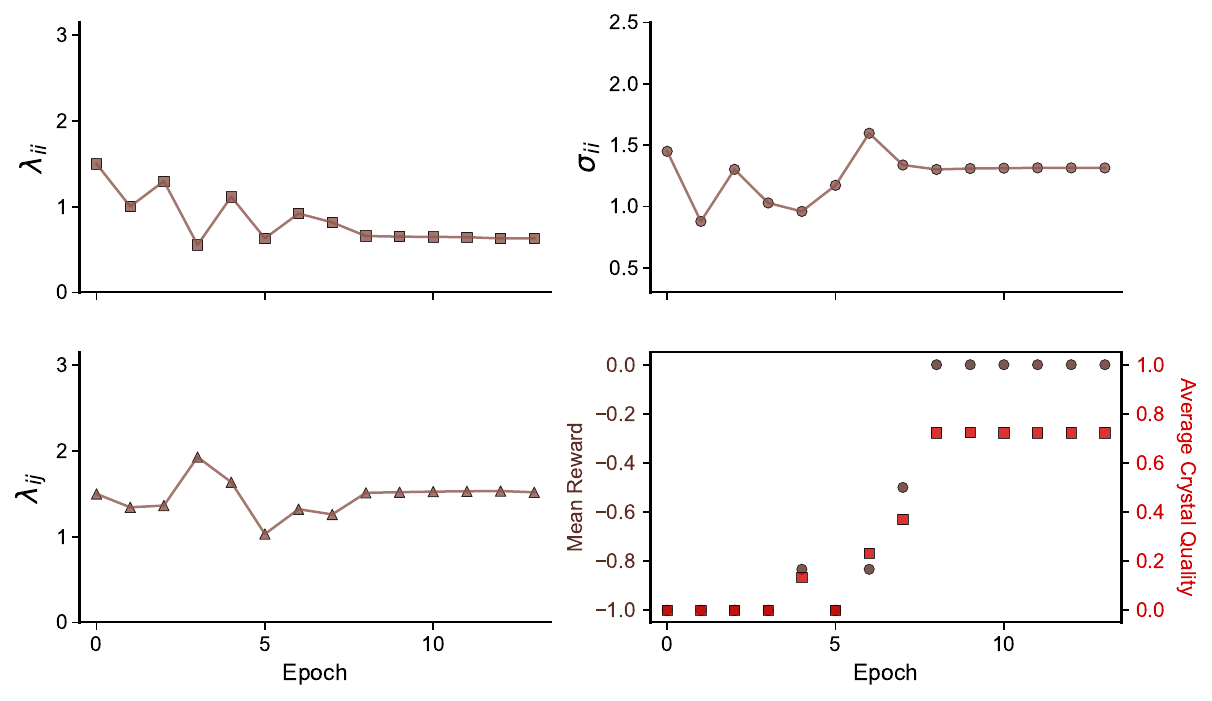}
      \caption{GCRL training dynamics for SL (run 5 of 5). The first three panels show the evolution
      of mean interaction parameters $[\sigma_{ii}, \lambda_{ii},
      \lambda_{ij}]^{\top}$ over training epochs. The bottom-right panel shows the mean reward
      (left axis) and average crystal quality (right axis) per epoch.}
      \label{fig:SI_SL_run5}
  \end{figure}%
  \clearpage

  \begin{figure}[p]
      \centering
      \includegraphics[width=\textwidth, height=0.42\textheight, keepaspectratio]{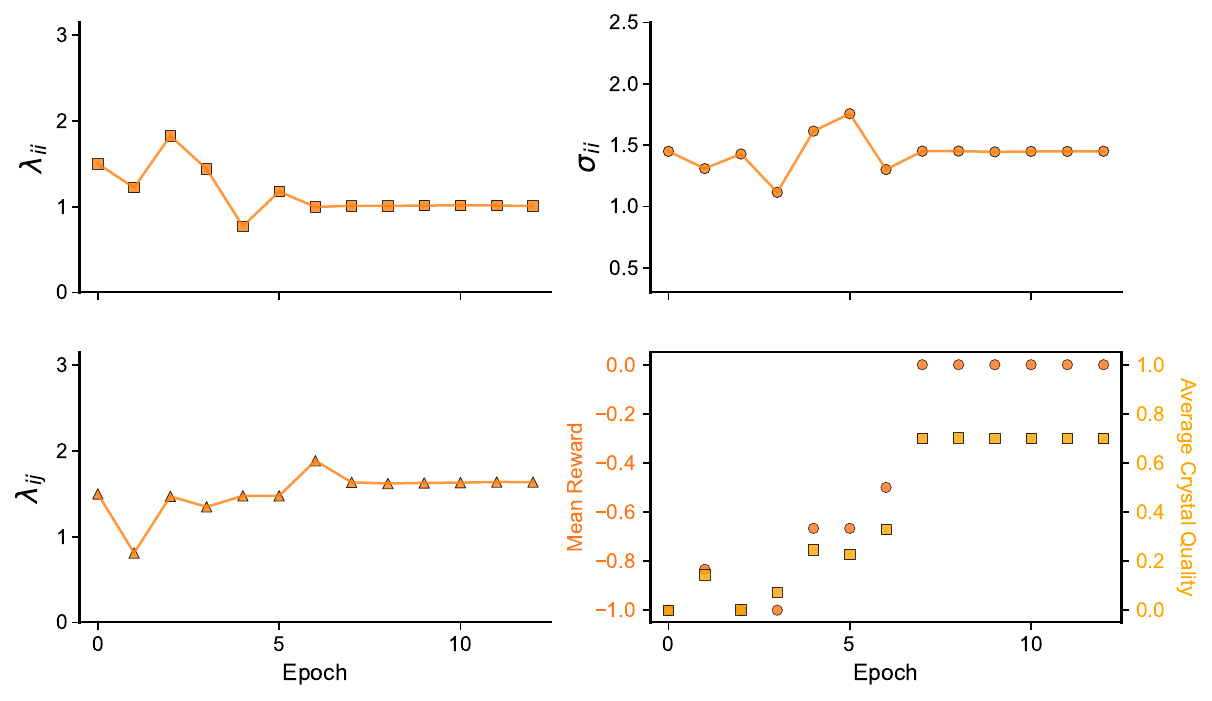}
      \caption{GCRL training dynamics for BTr (run 1 of 5). The first three panels show the evolution
      of mean interaction parameters $[\sigma_{ii}, \lambda_{ii},
      \lambda_{ij}]^{\top}$ over training epochs. The bottom-right panel shows the mean reward
      (left axis) and average crystal quality (right axis) per epoch.}
      \label{fig:SI_BTr_run1}
  \end{figure}%
  \clearpage
  \begin{figure}[p]
      \centering
      \includegraphics[width=\textwidth, height=0.42\textheight, keepaspectratio]{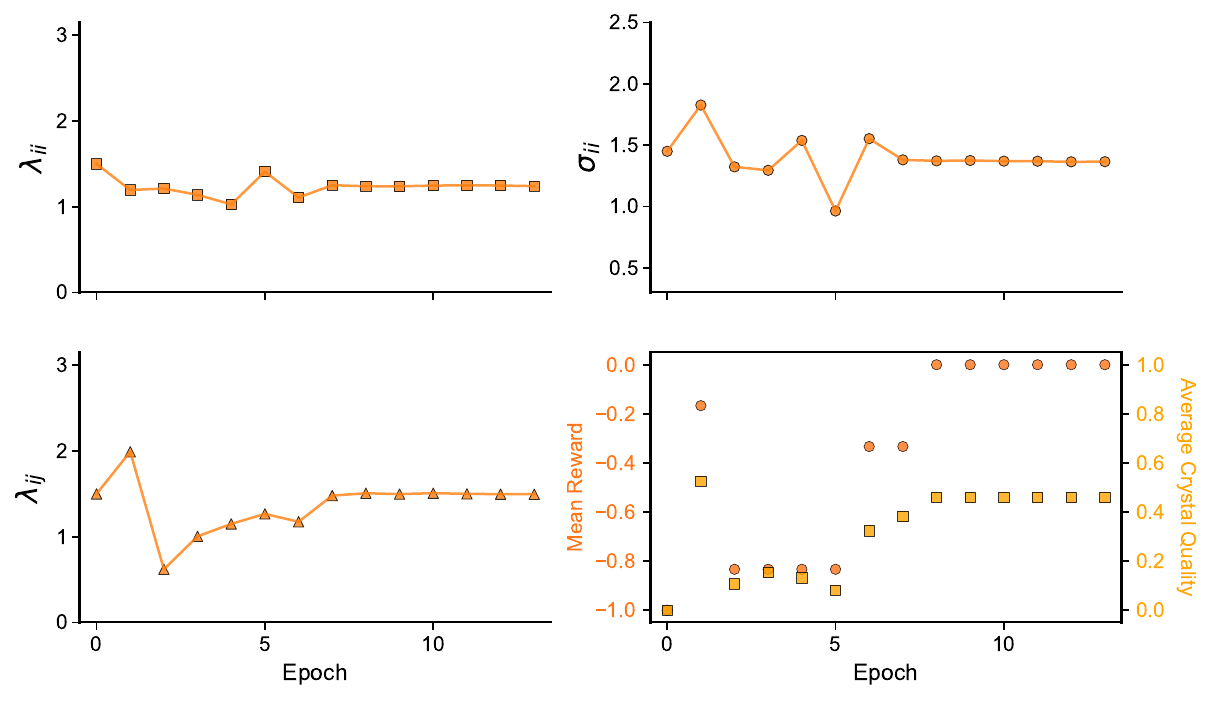}
      \caption{GCRL training dynamics for BTr (run 2 of 5). The first three panels show the evolution
      of mean interaction parameters $[\sigma_{ii}, \lambda_{ii},
      \lambda_{ij}]^{\top}$ over training epochs. The bottom-right panel shows the mean reward
      (left axis) and average crystal quality (right axis) per epoch.}
      \label{fig:SI_BTr_run2}
  \end{figure}%
  \clearpage
  \begin{figure}[p]
      \centering
      \includegraphics[width=\textwidth, height=0.42\textheight, keepaspectratio]{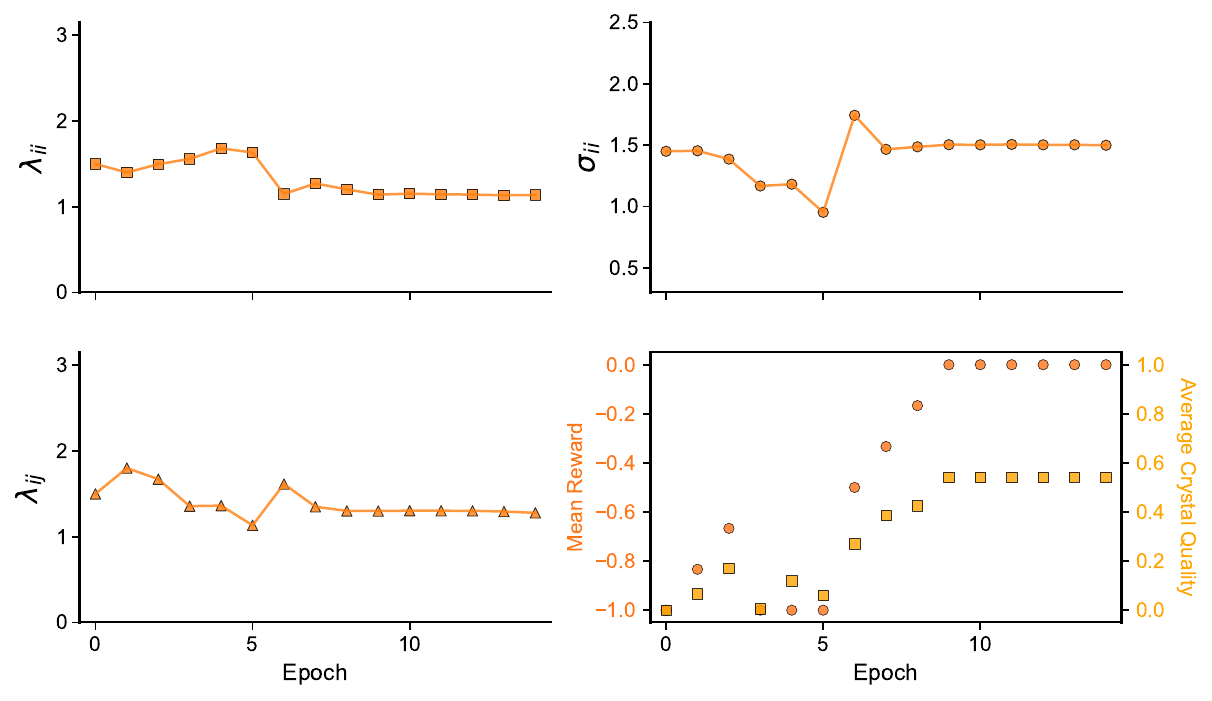}
      \caption{GCRL training dynamics for BTr (run 3 of 5). The first three panels show the evolution
      of mean interaction parameters $[\sigma_{ii}, \lambda_{ii},
      \lambda_{ij}]^{\top}$ over training epochs. The bottom-right panel shows the mean reward
      (left axis) and average crystal quality (right axis) per epoch.}
      \label{fig:SI_BTr_run3}
  \end{figure}%
  \clearpage
  \begin{figure}[p]
      \centering
      \includegraphics[width=\textwidth, height=0.42\textheight, keepaspectratio]{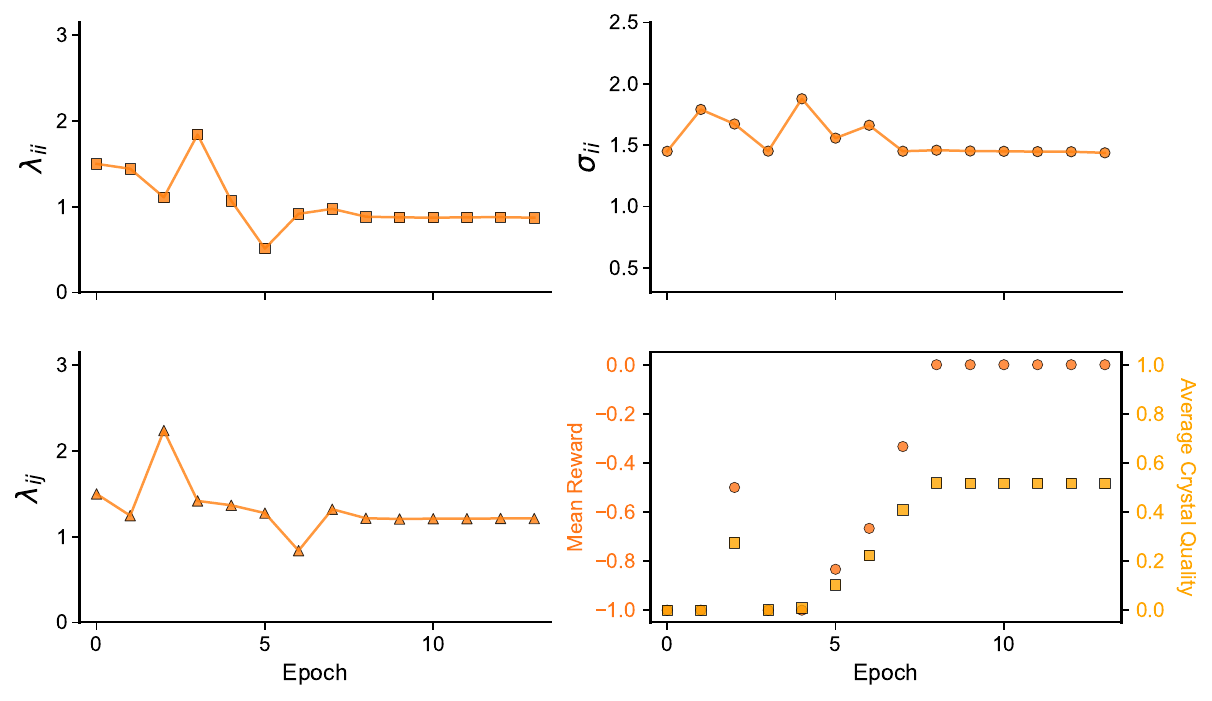}
      \caption{GCRL training dynamics for BTr (run 4 of 5). The first three panels show the evolution
      of mean interaction parameters $[\sigma_{ii}, \lambda_{ii},
      \lambda_{ij}]^{\top}$ over training epochs. The bottom-right panel shows the mean reward
      (left axis) and average crystal quality (right axis) per epoch.}
      \label{fig:SI_BTr_run4}
  \end{figure}%
  \clearpage
  \begin{figure}[p]
      \centering
      \includegraphics[width=\textwidth, height=0.42\textheight, keepaspectratio]{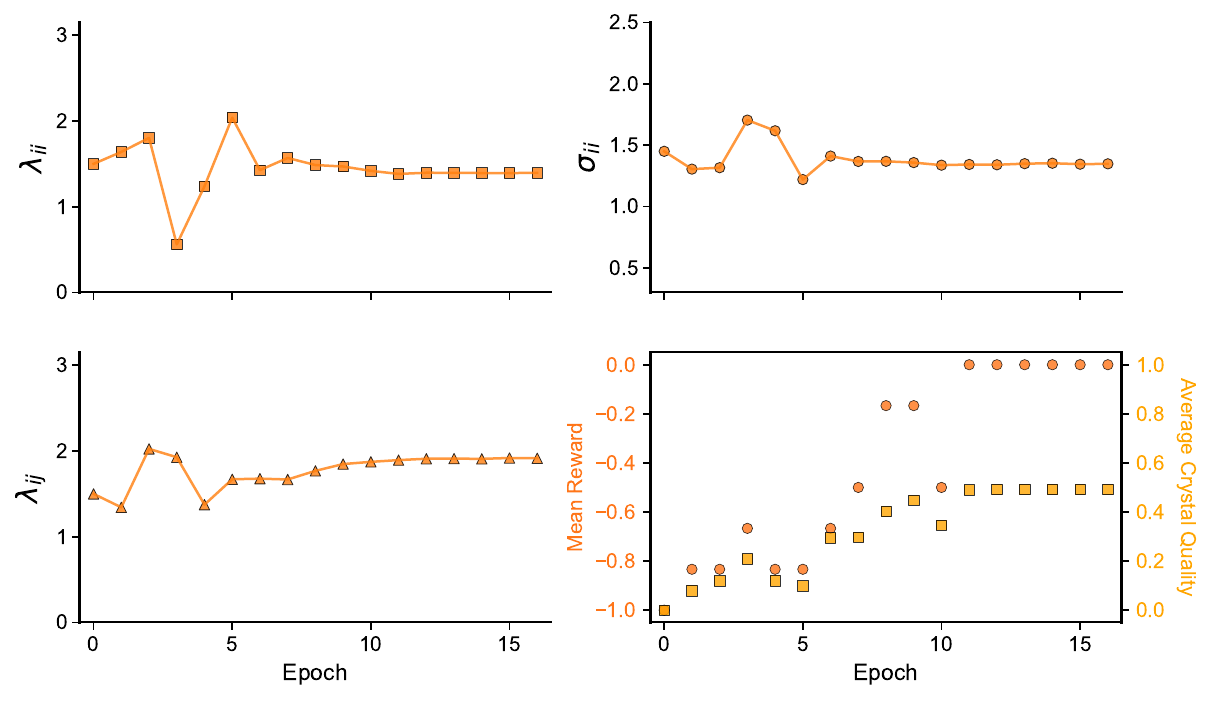}
      \caption{GCRL training dynamics for BTr (run 5 of 5). The first three panels show the evolution
      of mean interaction parameters $[\sigma_{ii}, \lambda_{ii},
      \lambda_{ij}]^{\top}$ over training epochs. The bottom-right panel shows the mean reward
      (left axis) and average crystal quality (right axis) per epoch.}
      \label{fig:SI_BTr_run5}
  \end{figure}%
  \clearpage

  \begin{figure}[p]
      \centering
      \includegraphics[width=\textwidth, height=0.42\textheight, keepaspectratio]{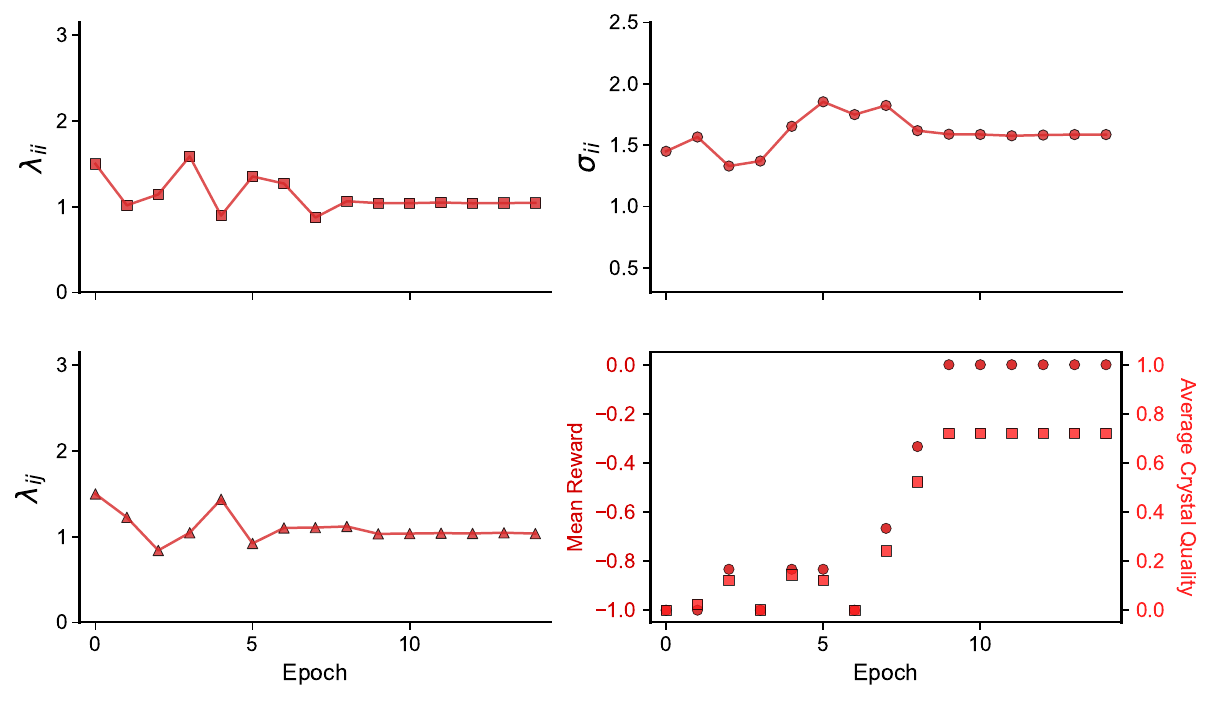}
      \caption{GCRL training dynamics for SC (run 1 of 5). The first three panels show the evolution
      of mean interaction parameters $[\sigma_{ii}, \lambda_{ii},
      \lambda_{ij}]^{\top}$ over training epochs. The bottom-right panel shows the mean reward
      (left axis) and average crystal quality (right axis) per epoch.}
      \label{fig:SI_SC_run1}
  \end{figure}%
  \clearpage
  \begin{figure}[p]
      \centering
      \includegraphics[width=\textwidth, height=0.42\textheight, keepaspectratio]{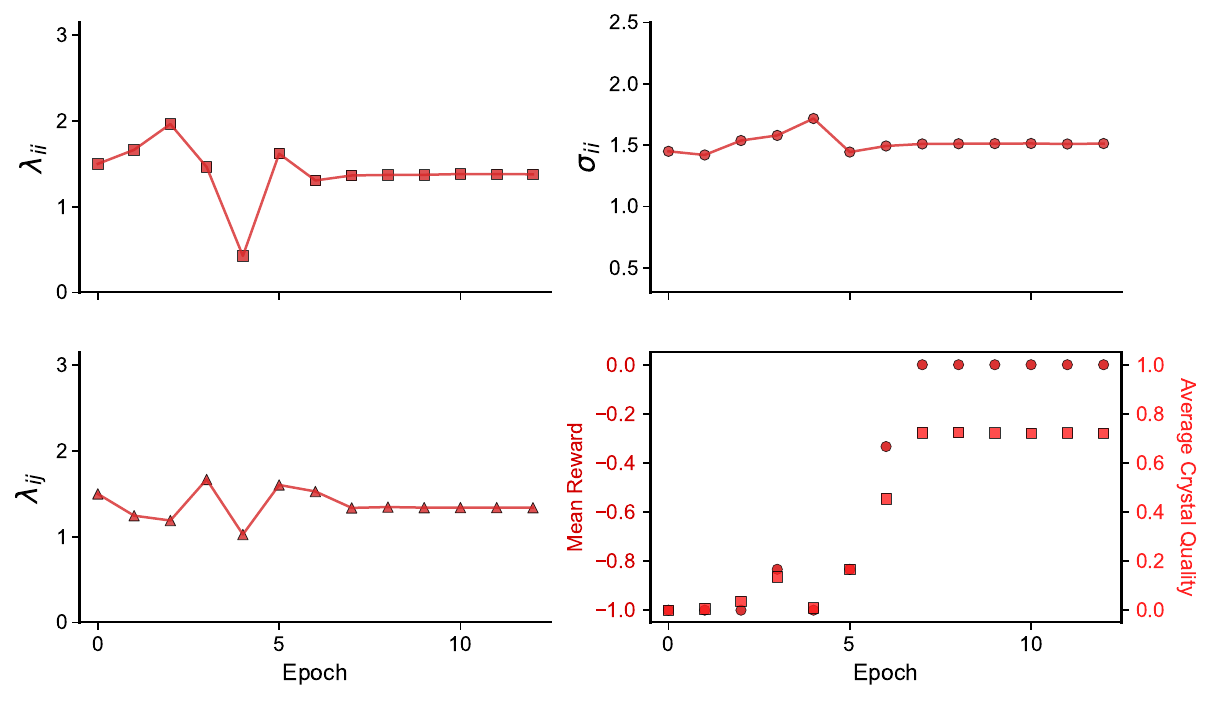}
      \caption{GCRL training dynamics for SC (run 2 of 5). The first three panels show the evolution
      of mean interaction parameters $[\sigma_{ii}, \lambda_{ii},
      \lambda_{ij}]^{\top}$ over training epochs. The bottom-right panel shows the mean reward
      (left axis) and average crystal quality (right axis) per epoch.}
      \label{fig:SI_SC_run2}
  \end{figure}%
  \clearpage
  \begin{figure}[p]
      \centering
      \includegraphics[width=\textwidth, height=0.42\textheight, keepaspectratio]{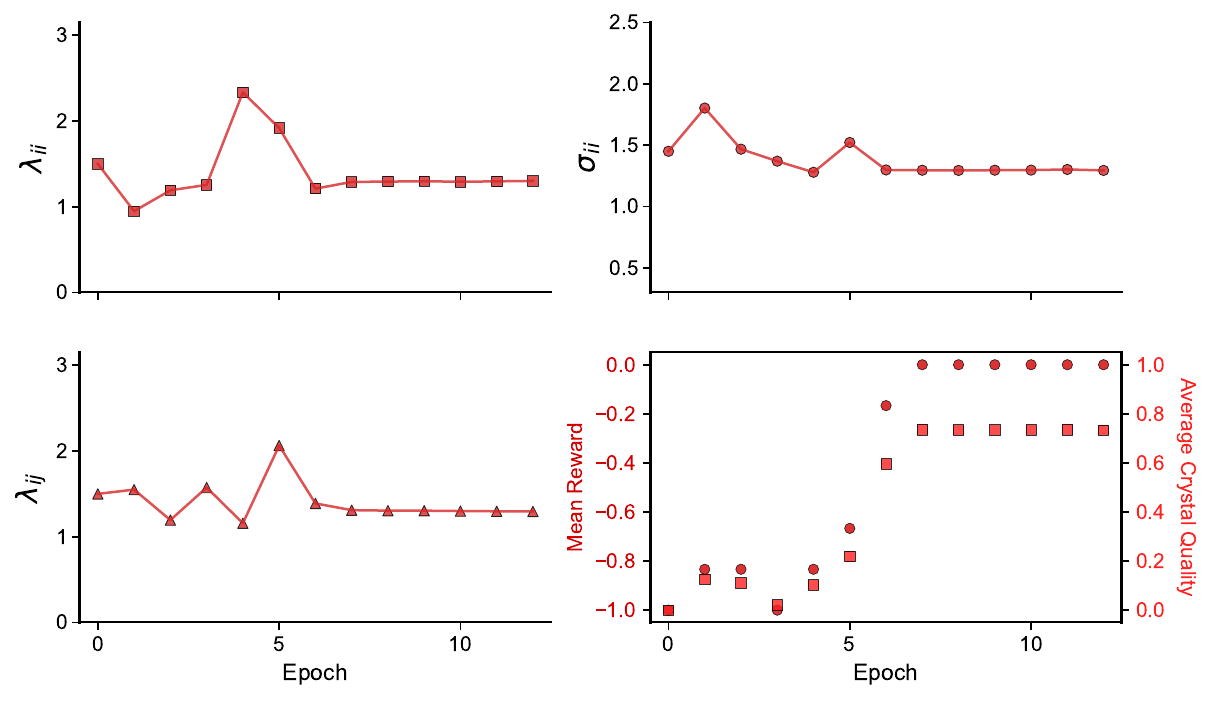}
      \caption{GCRL training dynamics for SC (run 3 of 5). The first three panels show the evolution
      of mean interaction parameters $[\sigma_{ii}, \lambda_{ii},
      \lambda_{ij}]^{\top}$ over training epochs. The bottom-right panel shows the mean reward
      (left axis) and average crystal quality (right axis) per epoch.}
      \label{fig:SI_SC_run3}
  \end{figure}%
  \clearpage
  \begin{figure}[p]
      \centering
      \includegraphics[width=\textwidth, height=0.42\textheight, keepaspectratio]{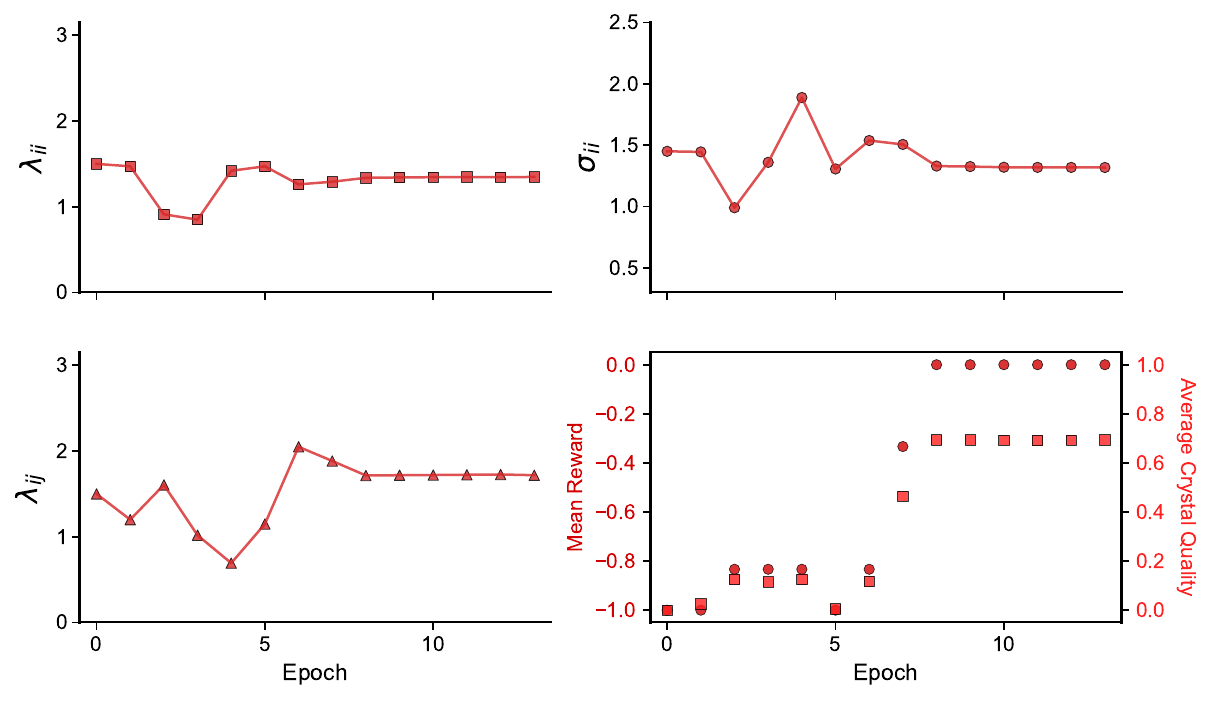}
      \caption{GCRL training dynamics for SC (run 4 of 5). The first three panels show the evolution
      of mean interaction parameters $[\sigma_{ii}, \lambda_{ii},
      \lambda_{ij}]^{\top}$ over training epochs. The bottom-right panel shows the mean reward
      (left axis) and average crystal quality (right axis) per epoch.}
      \label{fig:SI_SC_run4}
  \end{figure}%
  \clearpage
  \begin{figure}[p]
      \centering
      \includegraphics[width=\textwidth, height=0.42\textheight, keepaspectratio]{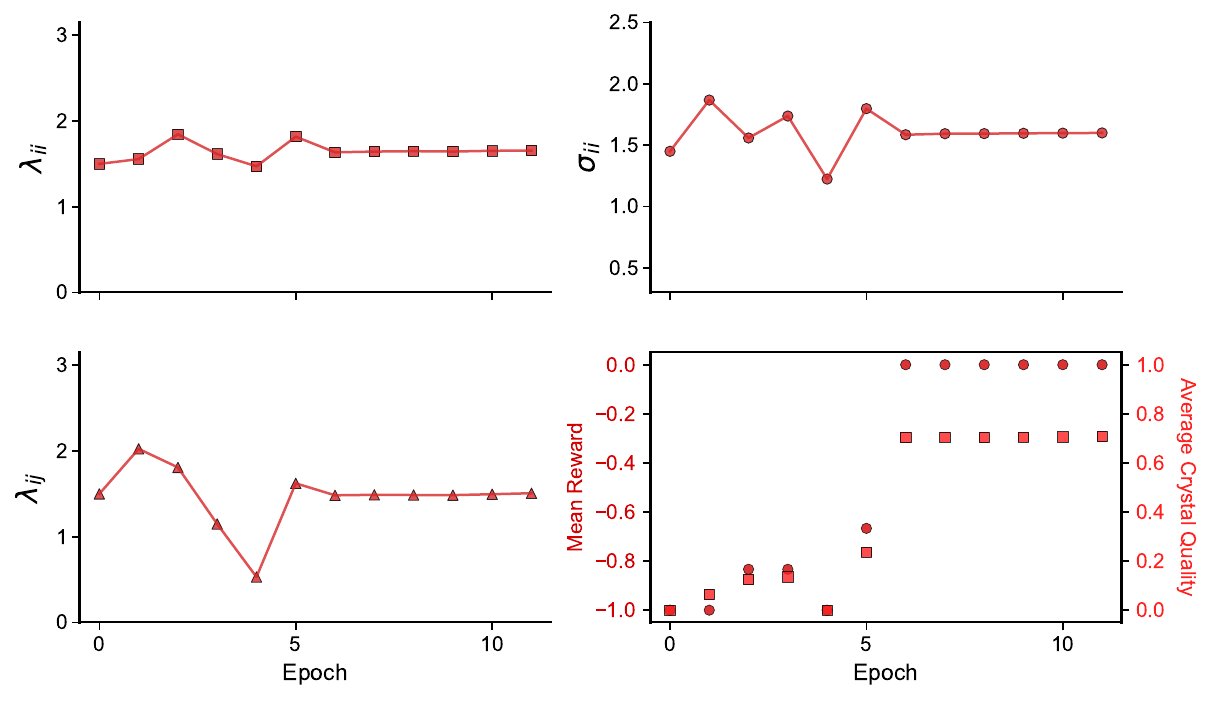}
      \caption{GCRL training dynamics for SC (run 5 of 5). The first three panels show the evolution
      of mean interaction parameters $[\sigma_{ii}, \lambda_{ii},
      \lambda_{ij}]^{\top}$ over training epochs. The bottom-right panel shows the mean reward
      (left axis) and average crystal quality (right axis) per epoch.}
      \label{fig:SI_SC_run5}
  \end{figure}%
  \clearpage

  \begin{figure}[p]
      \centering
      \includegraphics[width=\textwidth, height=0.42\textheight, keepaspectratio]{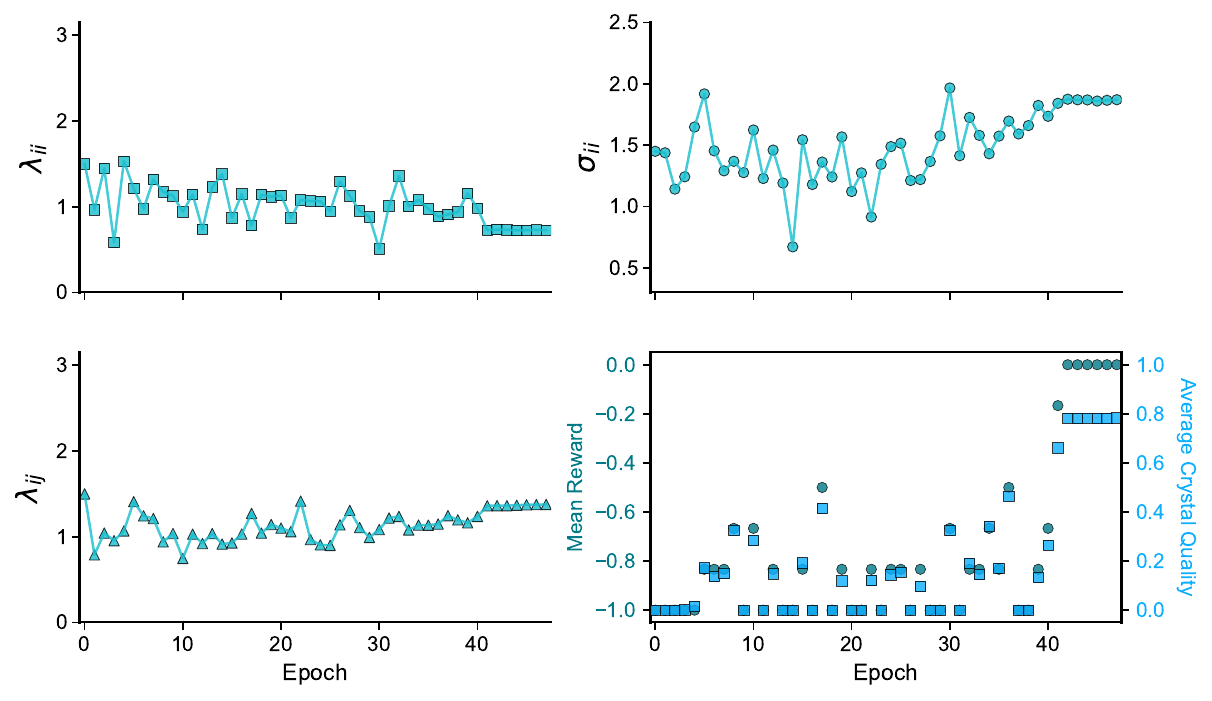}
      \caption{GCRL training dynamics for CD (run 1 of 5). The first three panels show the evolution
      of mean interaction parameters $[\sigma_{ii}, \lambda_{ii},
      \lambda_{ij}]^{\top}$ over training epochs. The bottom-right panel shows the mean reward
      (left axis) and average crystal quality (right axis) per epoch.}
      \label{fig:SI_CD_run1}
  \end{figure}%
  \clearpage
  \begin{figure}[p]
      \centering
      \includegraphics[width=\textwidth, height=0.42\textheight, keepaspectratio]{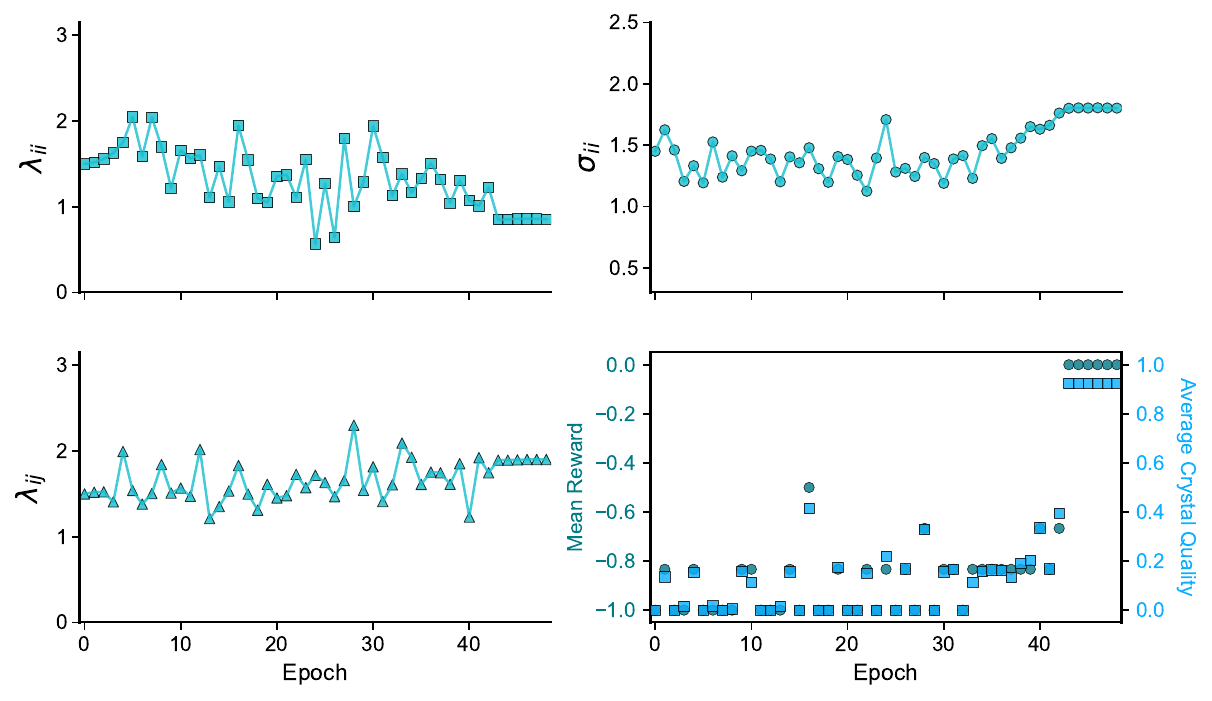}
      \caption{GCRL training dynamics for CD (run 2 of 5). The first three panels show the evolution
      of mean interaction parameters $[\sigma_{ii}, \lambda_{ii},
      \lambda_{ij}]^{\top}$ over training epochs. The bottom-right panel shows the mean reward
      (left axis) and average crystal quality (right axis) per epoch.}
      \label{fig:SI_CD_run2}
  \end{figure}%
  \clearpage
  \begin{figure}[p]
      \centering
      \includegraphics[width=\textwidth, height=0.42\textheight, keepaspectratio]{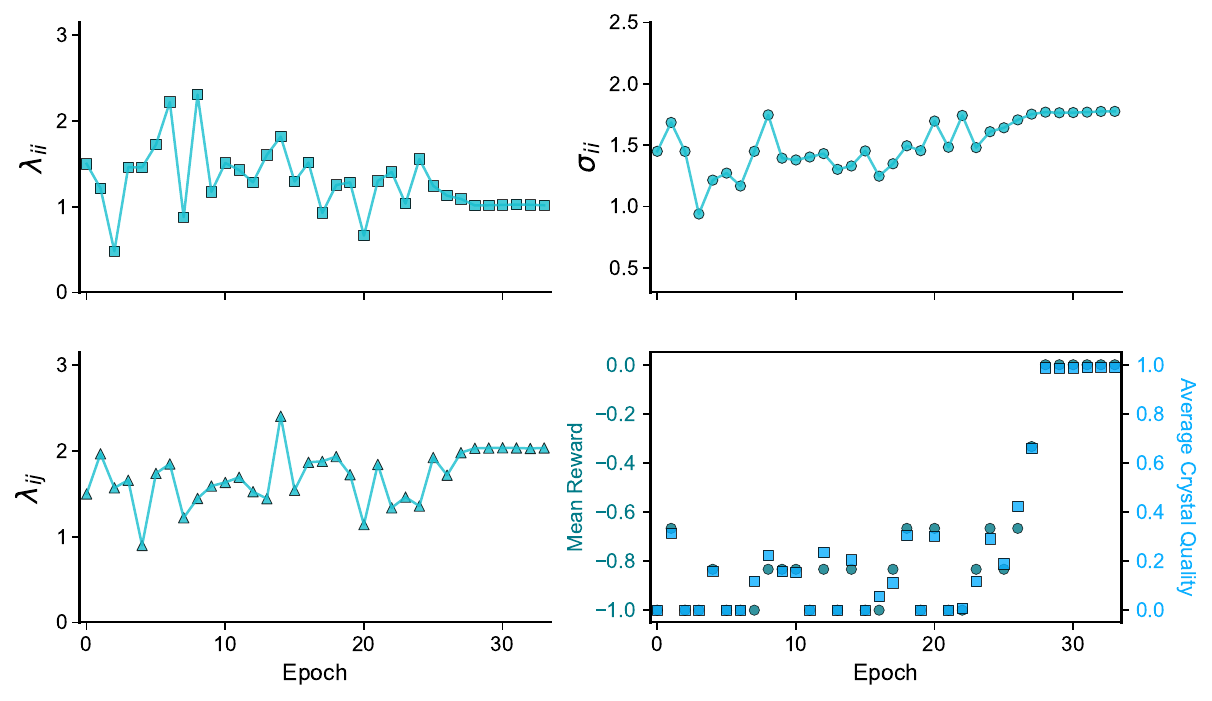}
      \caption{GCRL training dynamics for CD (run 3 of 5). The first three panels show the evolution
      of mean interaction parameters $[\sigma_{ii}, \lambda_{ii},
      \lambda_{ij}]^{\top}$ over training epochs. The bottom-right panel shows the mean reward
      (left axis) and average crystal quality (right axis) per epoch.}
      \label{fig:SI_CD_run3}
  \end{figure}%
  \clearpage
  \begin{figure}[p]
      \centering
      \includegraphics[width=\textwidth, height=0.42\textheight, keepaspectratio]{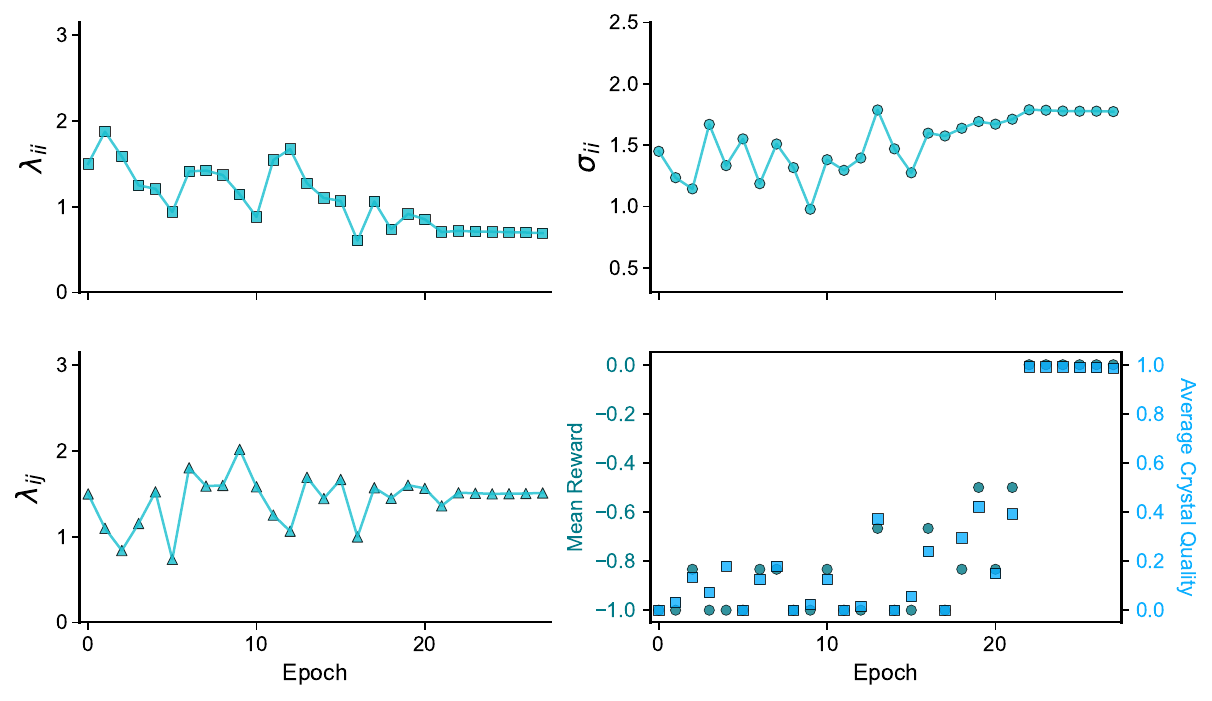}
      \caption{GCRL training dynamics for CD (run 4 of 5). The first three panels show the evolution
      of mean interaction parameters $[\sigma_{ii}, \lambda_{ii},
      \lambda_{ij}]^{\top}$ over training epochs. The bottom-right panel shows the mean reward
      (left axis) and average crystal quality (right axis) per epoch.}
      \label{fig:SI_CD_run4}
  \end{figure}%
  \clearpage
  \begin{figure}[p]
      \centering
      \includegraphics[width=\textwidth, height=0.42\textheight, keepaspectratio]{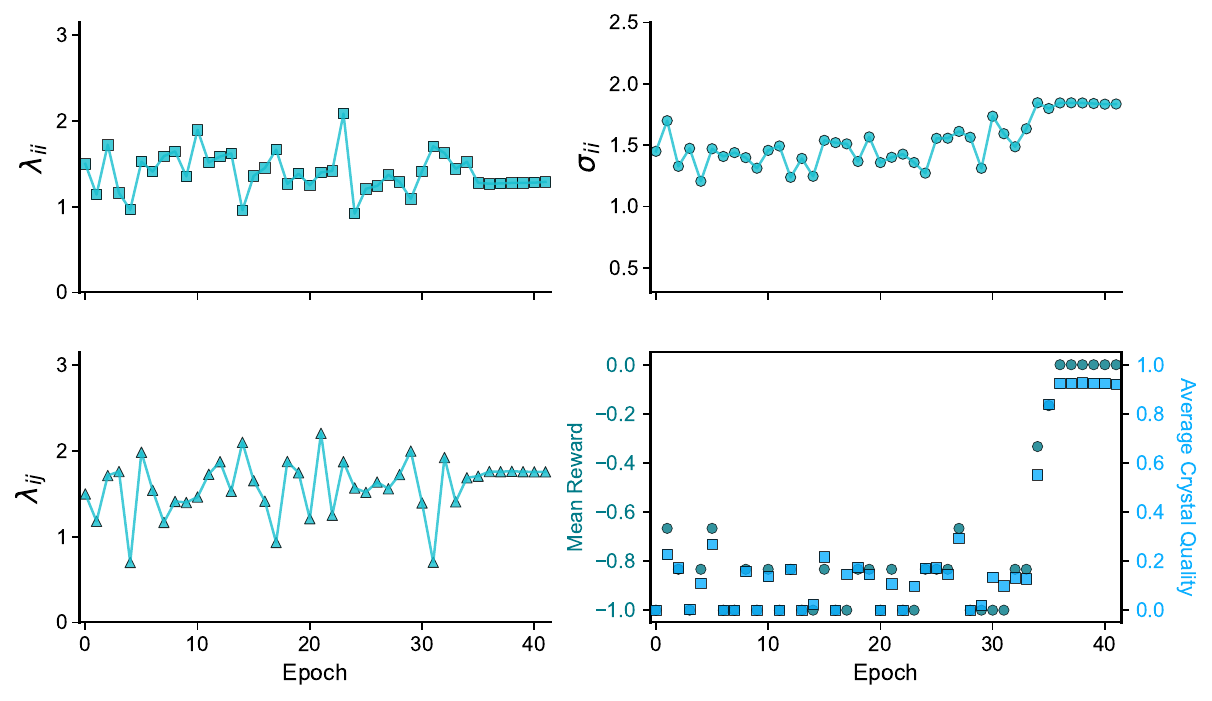}
      \caption{GCRL training dynamics for CD (run 5 of 5). The first three panels show the evolution
      of mean interaction parameters $[\sigma_{ii}, \lambda_{ii},
      \lambda_{ij}]^{\top}$ over training epochs. The bottom-right panel shows the mean reward
      (left axis) and average crystal quality (right axis) per epoch.}
      \label{fig:SI_CD_run5}
  \end{figure}%
  \clearpage

  \begin{figure}[p]
      \centering
      \includegraphics[width=\textwidth, height=0.42\textheight, keepaspectratio]{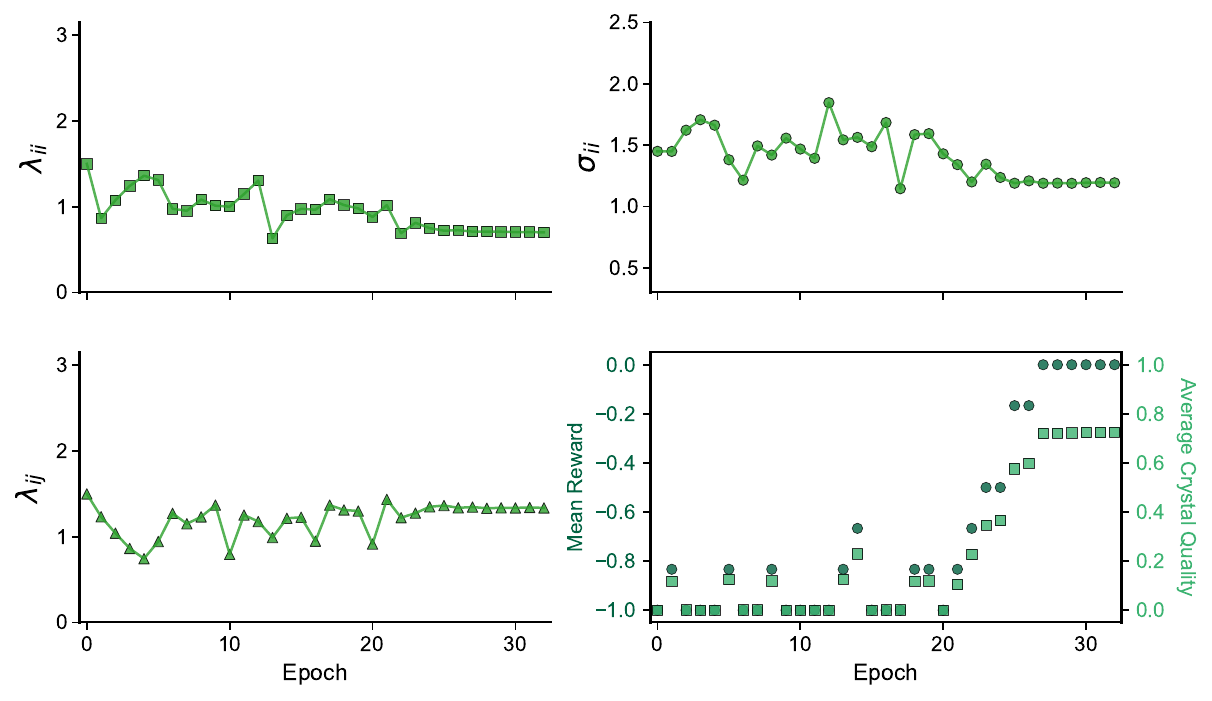}
      \caption{GCRL training dynamics for BCC (run 1 of 5). The first three panels show the evolution
      of mean interaction parameters $[\sigma_{ii}, \lambda_{ii},
      \lambda_{ij}]^{\top}$ over training epochs. The bottom-right panel shows the mean reward
      (left axis) and average crystal quality (right axis) per epoch.}
      \label{fig:SI_BCC_run1}
  \end{figure}%
  \clearpage
  \begin{figure}[p]
      \centering
      \includegraphics[width=\textwidth, height=0.42\textheight, keepaspectratio]{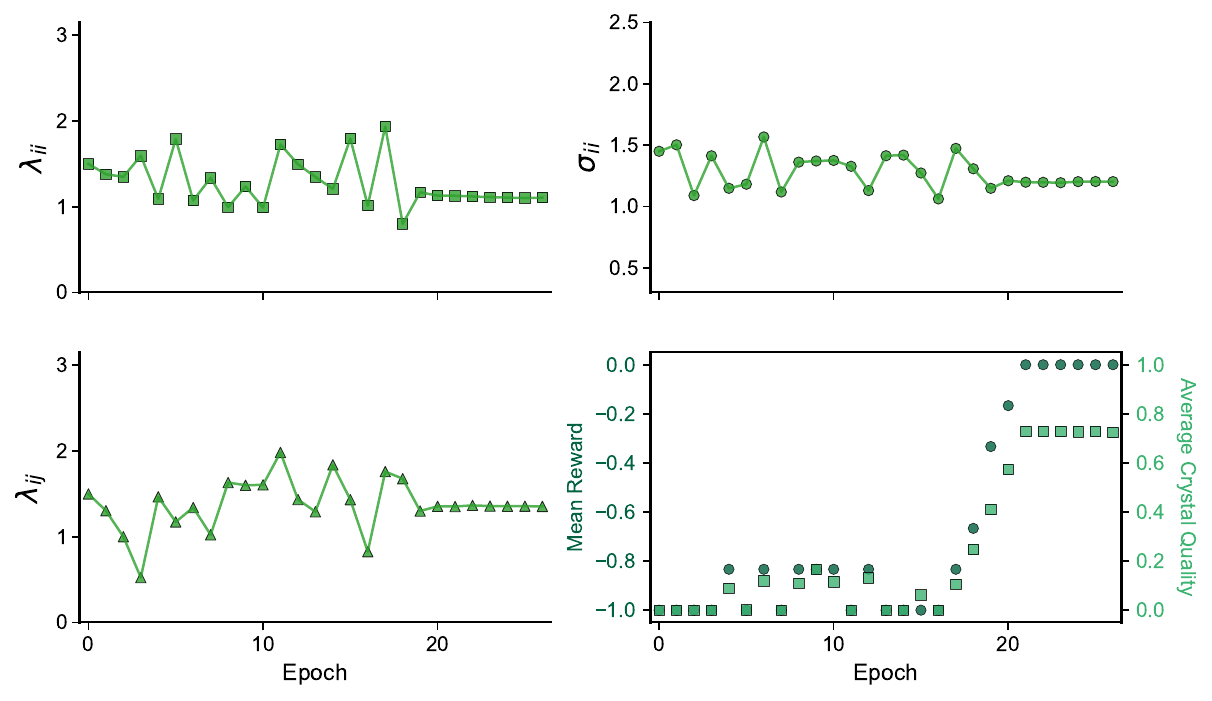}
      \caption{GCRL training dynamics for BCC (run 2 of 5). The first three panels show the evolution
      of mean interaction parameters $[\sigma_{ii}, \lambda_{ii},
      \lambda_{ij}]^{\top}$ over training epochs. The bottom-right panel shows the mean reward
      (left axis) and average crystal quality (right axis) per epoch.}
      \label{fig:SI_BCC_run2}
  \end{figure}%
  \clearpage
  \begin{figure}[p]
      \centering
      \includegraphics[width=\textwidth, height=0.42\textheight, keepaspectratio]{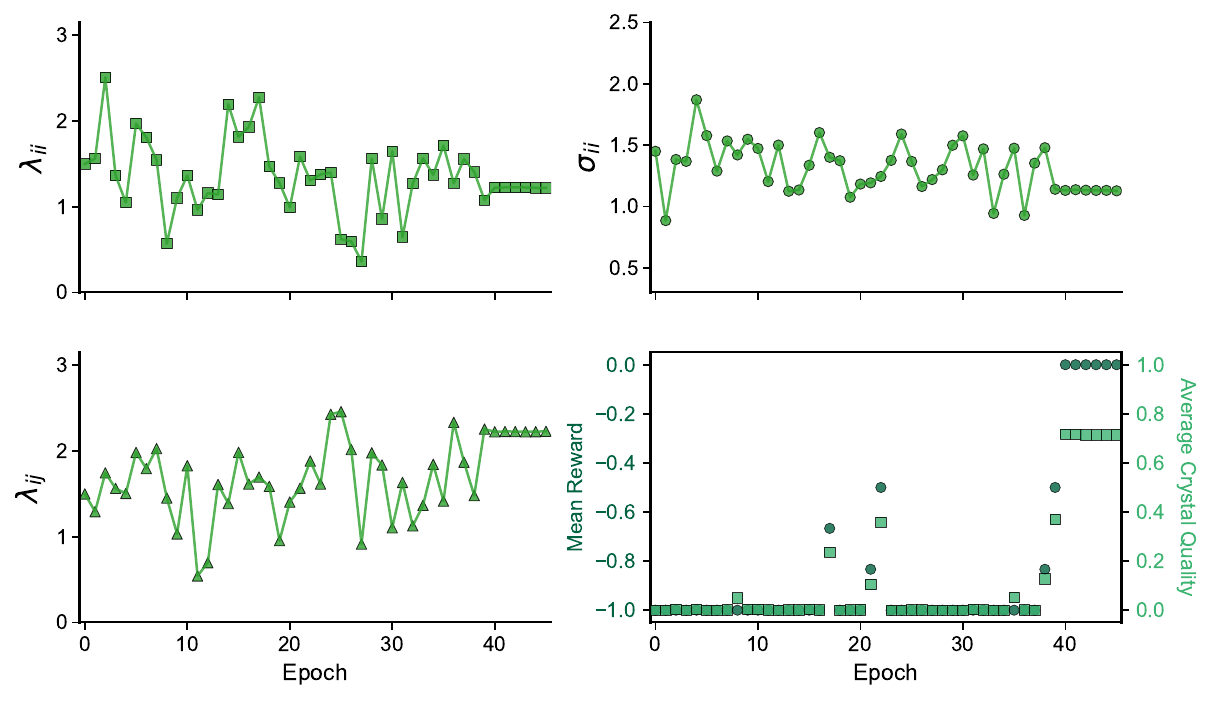}
      \caption{GCRL training dynamics for BCC (run 3 of 5). The first three panels show the evolution
      of mean interaction parameters $[\sigma_{ii}, \lambda_{ii},
      \lambda_{ij}]^{\top}$ over training epochs. The bottom-right panel shows the mean reward
      (left axis) and average crystal quality (right axis) per epoch.}
      \label{fig:SI_BCC_run3}
  \end{figure}%
  \clearpage
  \begin{figure}[p]
      \centering
      \includegraphics[width=\textwidth, height=0.42\textheight, keepaspectratio]{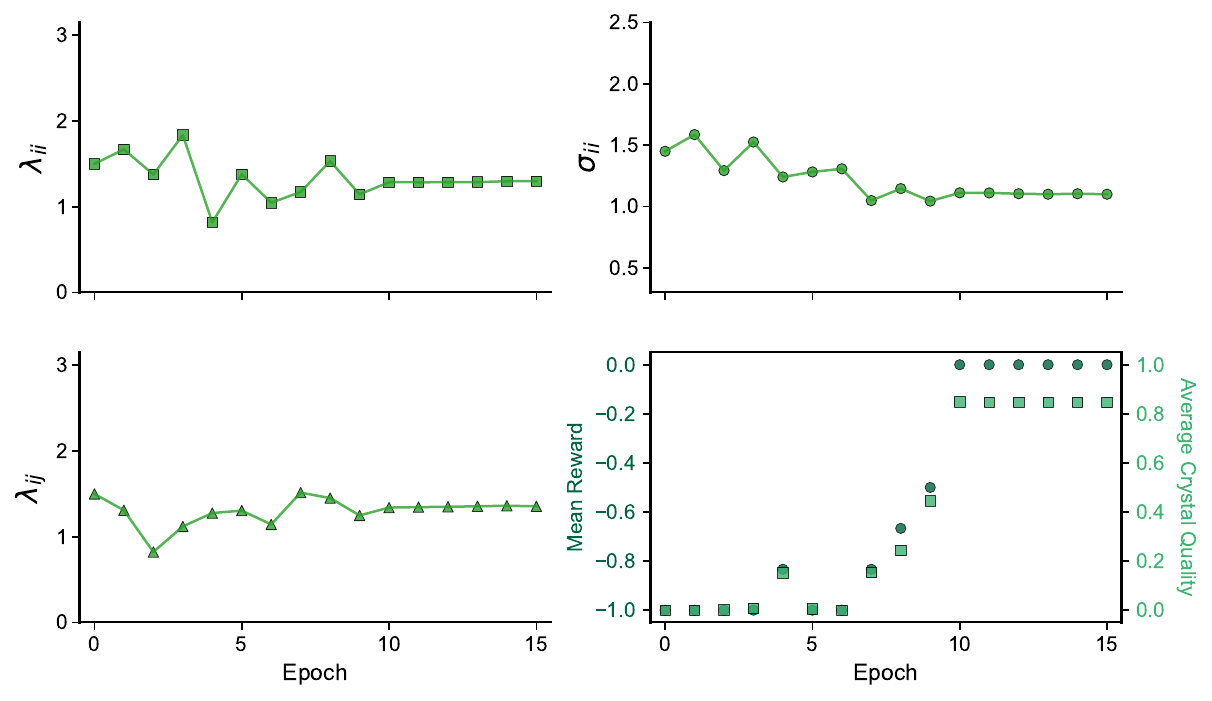}
      \caption{GCRL training dynamics for BCC (run 4 of 5). The first three panels show the evolution
      of mean interaction parameters $[\sigma_{ii}, \lambda_{ii},
      \lambda_{ij}]^{\top}$ over training epochs. The bottom-right panel shows the mean reward
      (left axis) and average crystal quality (right axis) per epoch.}
      \label{fig:SI_BCC_run4}
  \end{figure}%
  \clearpage
  \begin{figure}[p]
      \centering
      \includegraphics[width=\textwidth, height=0.42\textheight, keepaspectratio]{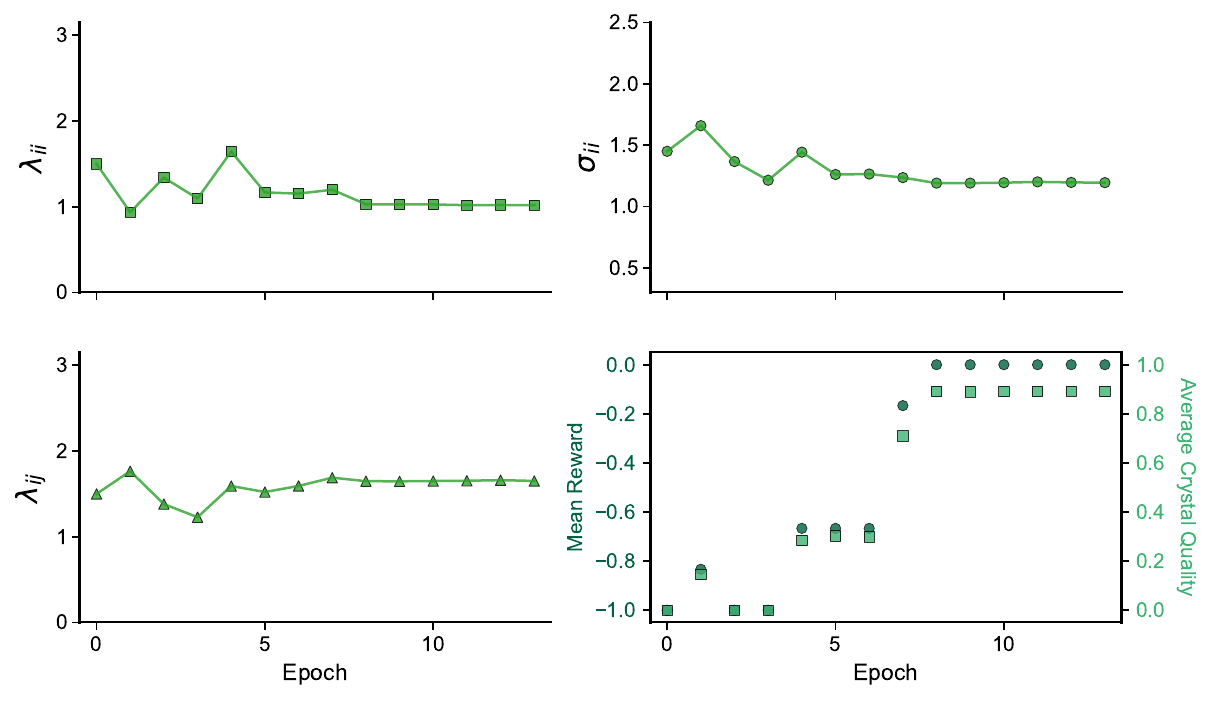}
      \caption{GCRL training dynamics for BCC (run 5 of 5). The first three panels show the evolution
      of mean interaction parameters $[\sigma_{ii}, \lambda_{ii},
      \lambda_{ij}]^{\top}$ over training epochs. The bottom-right panel shows the mean reward
      (left axis) and average crystal quality (right axis) per epoch.}
      \label{fig:SI_BCC_run5}
  \end{figure}%
  \clearpage

  \begin{figure}[p]
      \centering
      \includegraphics[width=\textwidth, height=0.42\textheight, keepaspectratio]{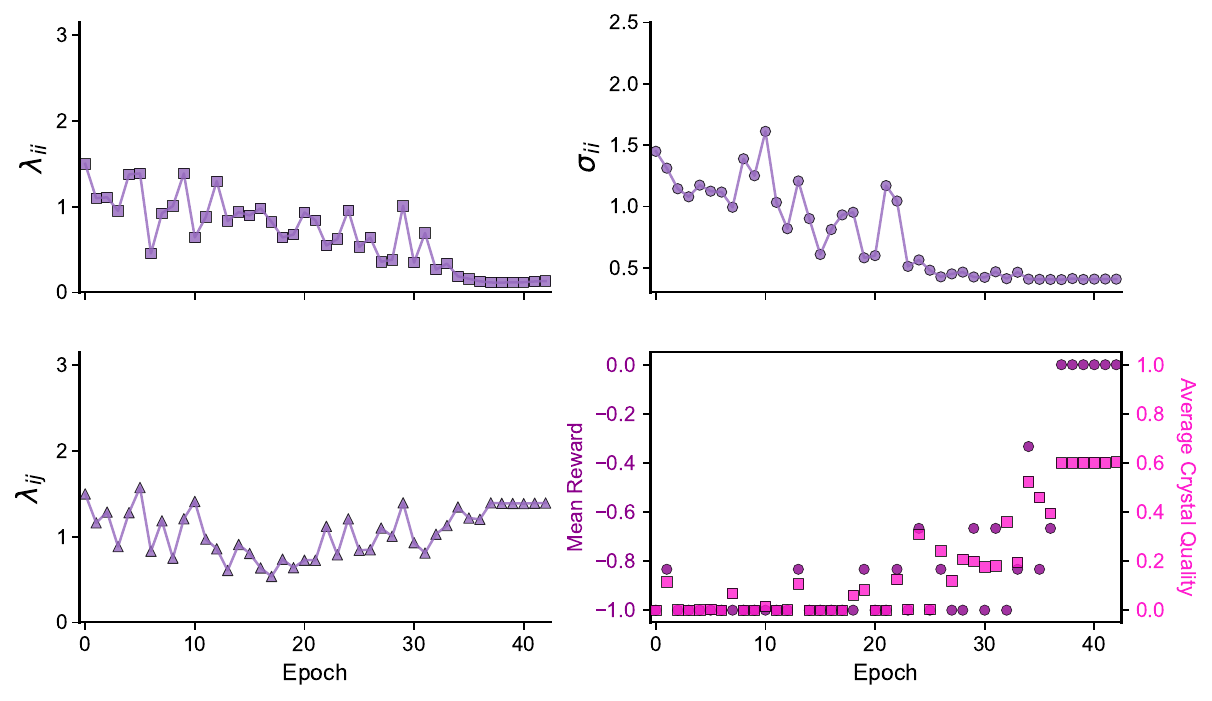}
      \caption{GCRL training dynamics for SSS (run 1 of 5). The first three panels show the evolution
      of mean interaction parameters $[\sigma_{ii}, \lambda_{ii},
      \lambda_{ij}]^{\top}$ over training epochs. The bottom-right panel shows the mean reward
      (left axis) and average crystal quality (right axis) per epoch.}
      \label{fig:SI_SSS_run1}
  \end{figure}%
  \clearpage
  \begin{figure}[p]
      \centering
      \includegraphics[width=\textwidth, height=0.42\textheight, keepaspectratio]{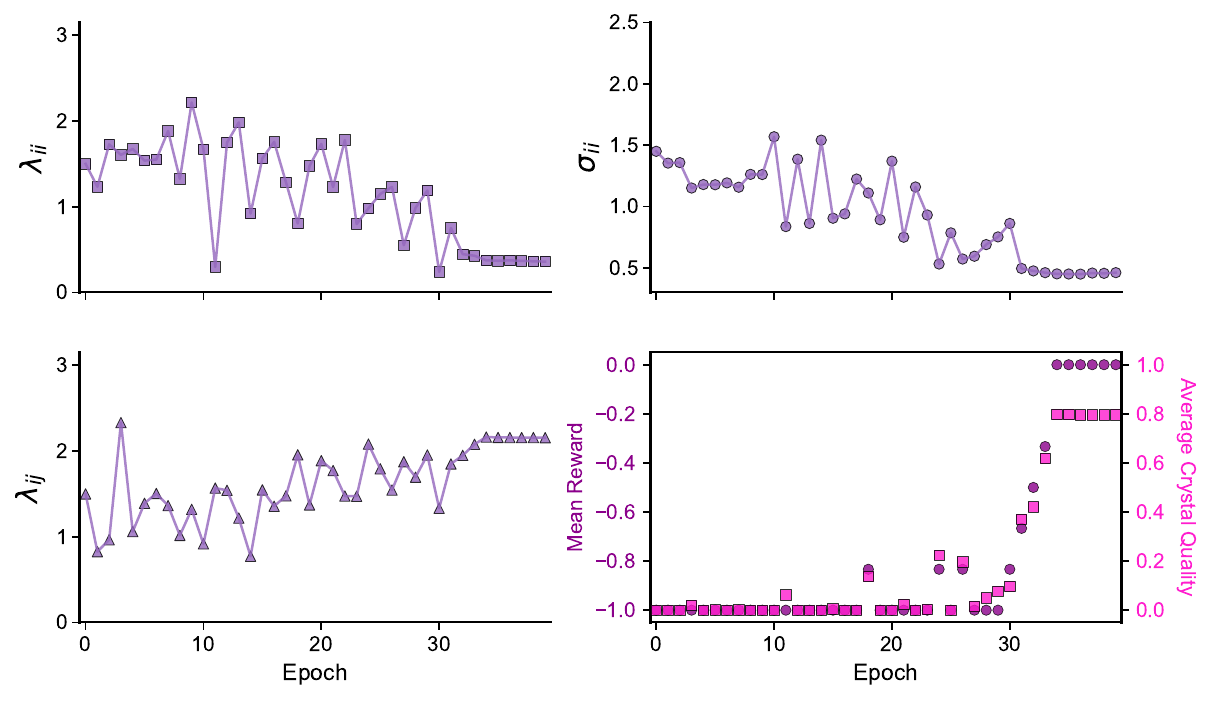}
      \caption{GCRL training dynamics for SSS (run 2 of 5). The first three panels show the evolution
      of mean interaction parameters $[\sigma_{ii}, \lambda_{ii},
      \lambda_{ij}]^{\top}$ over training epochs. The bottom-right panel shows the mean reward
      (left axis) and average crystal quality (right axis) per epoch.}
      \label{fig:SI_SSS_run2}
  \end{figure}%
  \clearpage
  \begin{figure}[p]
      \centering
      \includegraphics[width=\textwidth, height=0.42\textheight, keepaspectratio]{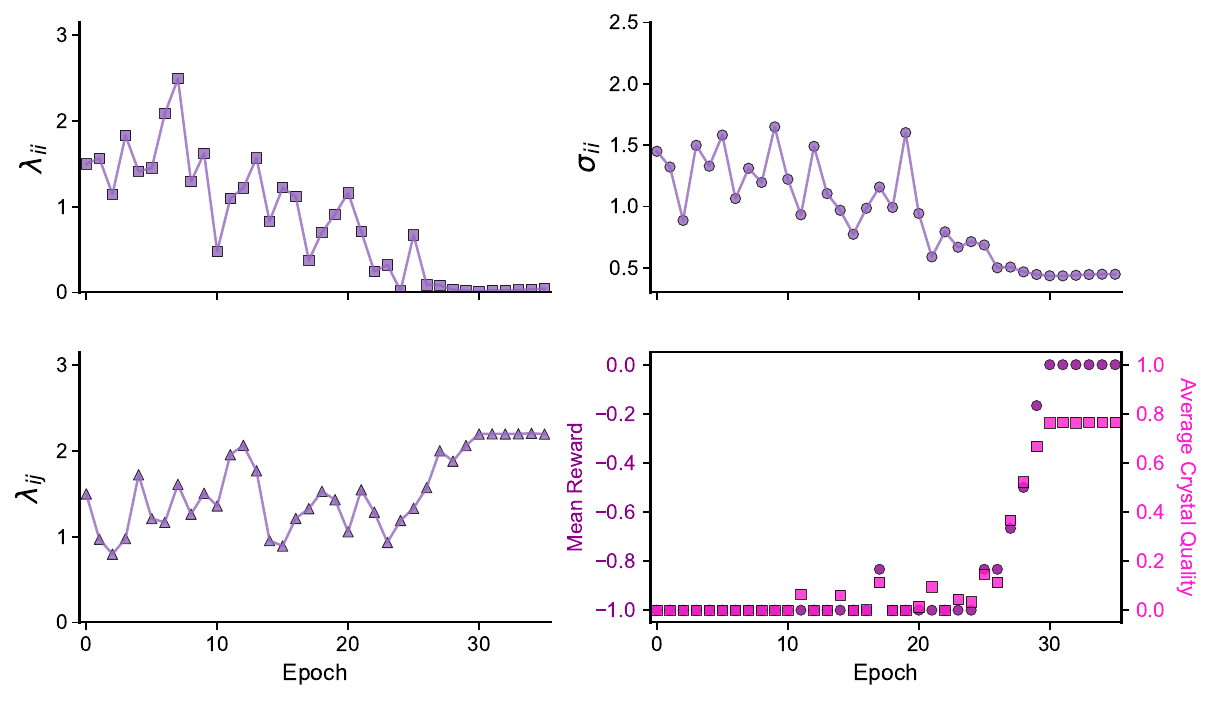}
      \caption{GCRL training dynamics for SSS (run 3 of 5). The first three panels show the evolution
      of mean interaction parameters $[\sigma_{ii}, \lambda_{ii},
      \lambda_{ij}]^{\top}$ over training epochs. The bottom-right panel shows the mean reward
      (left axis) and average crystal quality (right axis) per epoch.}
      \label{fig:SI_SSS_run3}
  \end{figure}%
  \clearpage
  \begin{figure}[p]
      \centering
      \includegraphics[width=\textwidth, height=0.42\textheight, keepaspectratio]{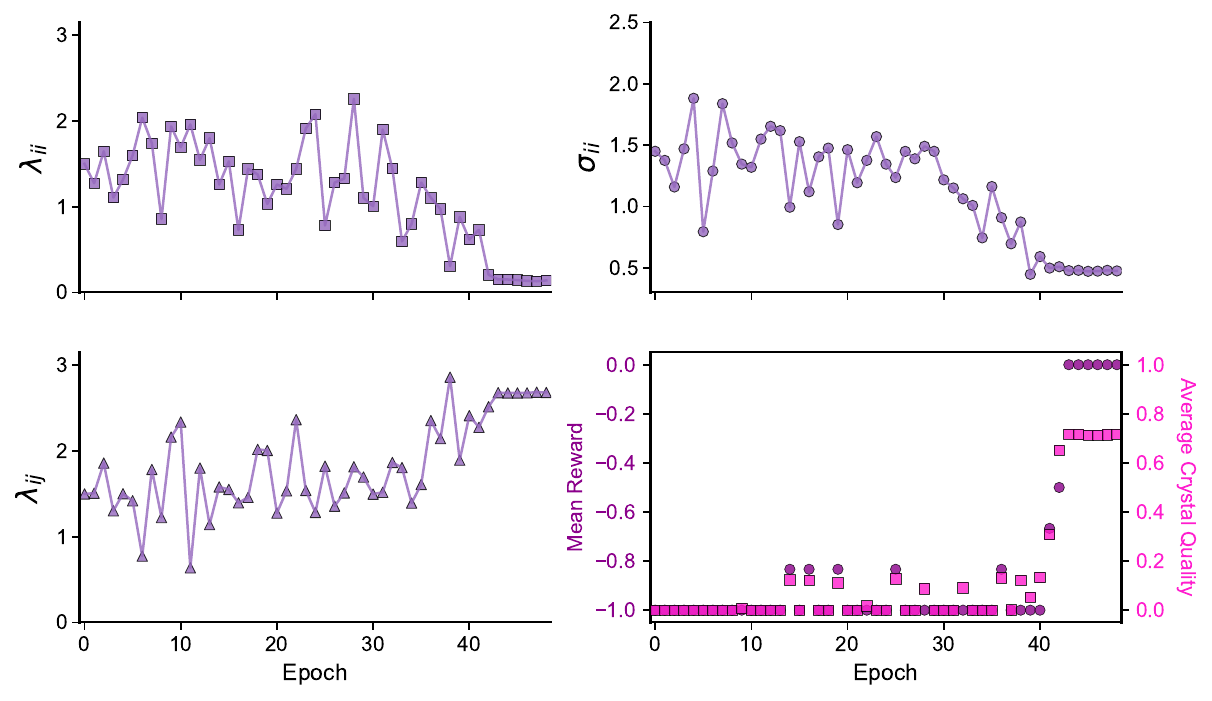}
      \caption{GCRL training dynamics for SSS (run 4 of 5). The first three panels show the evolution
      of mean interaction parameters $[\sigma_{ii}, \lambda_{ii},
      \lambda_{ij}]^{\top}$ over training epochs. The bottom-right panel shows the mean reward
      (left axis) and average crystal quality (right axis) per epoch.}
      \label{fig:SI_SSS_run4}
  \end{figure}%
  \clearpage
  \begin{figure}[p]
      \centering
      \includegraphics[width=\textwidth, height=0.42\textheight, keepaspectratio]{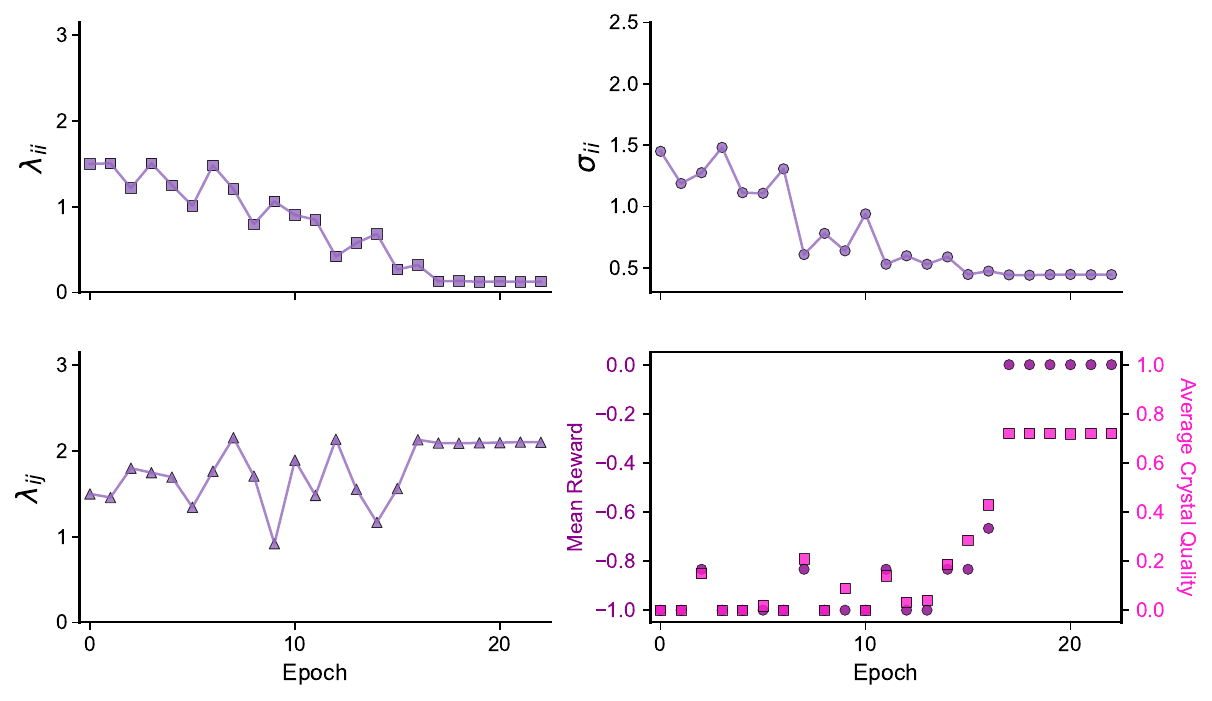}
      \caption{GCRL training dynamics for SSS (run 5 of 5). The first three panels show the evolution
      of mean interaction parameters $[\sigma_{ii}, \lambda_{ii},
      \lambda_{ij}]^{\top}$ over training epochs. The bottom-right panel shows the mean reward
      (left axis) and average crystal quality (right axis) per epoch.}
      \label{fig:SI_SSS_run5}
  \end{figure}%
  \clearpage

  \begin{figure}[p]
      \centering
      \includegraphics[width=\textwidth, height=0.42\textheight, keepaspectratio]{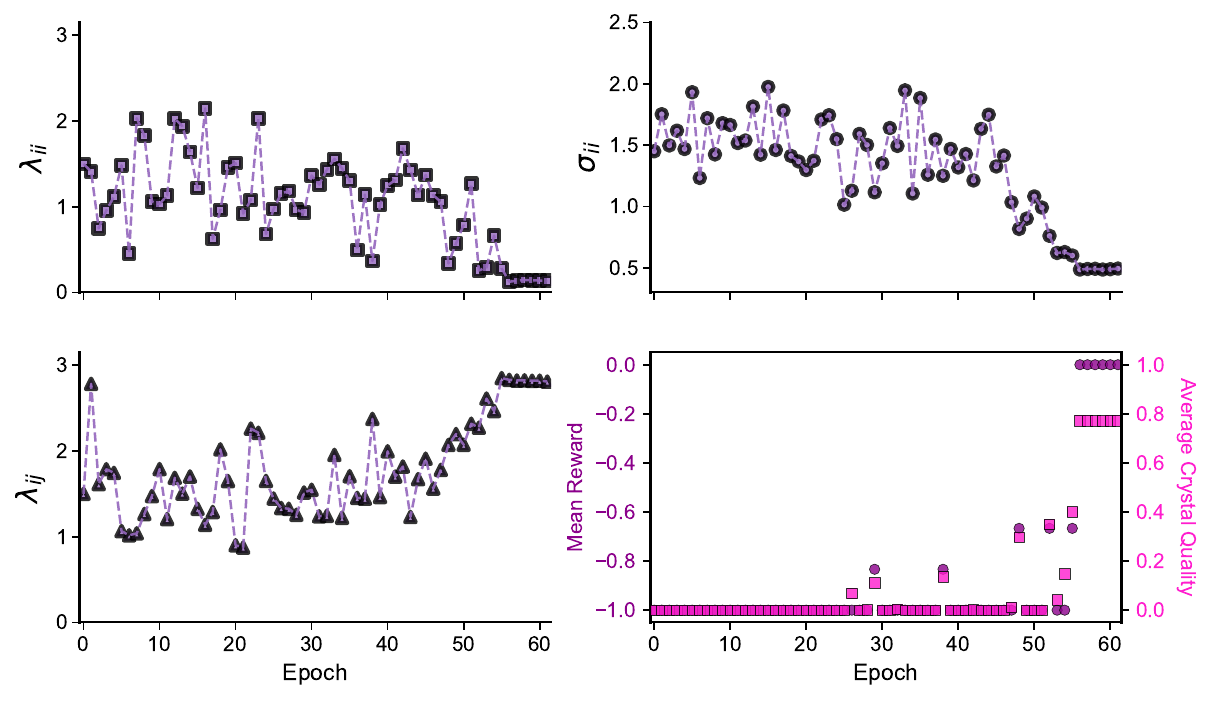}
      \caption{GCRL training dynamics for SSS without the HER strategy (run 1 of 5). The first three panels show the evolution
      of mean interaction parameters $[\sigma_{ii}, \lambda_{ii},
      \lambda_{ij}]^{\top}$ over training epochs. The bottom-right panel shows the mean reward
      (left axis) and average crystal quality (right axis) per epoch.}
      \label{fig:SI_SSS_no_HER_run1}
  \end{figure}%
  \clearpage
  \begin{figure}[p]
      \centering
      \includegraphics[width=\textwidth, height=0.42\textheight, keepaspectratio]{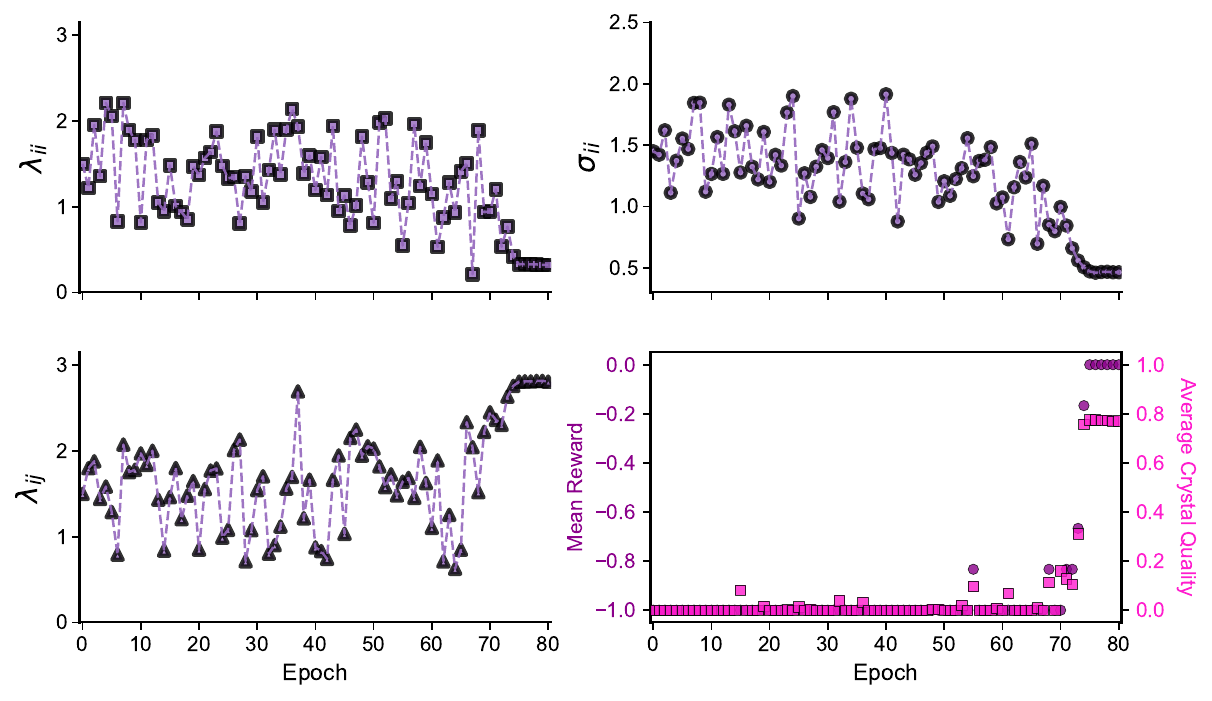}
      \caption{GCRL training dynamics for SSS without the HER strategy (run 2 of 5). The first three panels show the evolution
      of mean interaction parameters $[\sigma_{ii}, \lambda_{ii},
      \lambda_{ij}]^{\top}$ over training epochs. The bottom-right panel shows the mean reward
      (left axis) and average crystal quality (right axis) per epoch.}
      \label{fig:SI_SSS_no_HER_run2}
  \end{figure}%
  \clearpage
  \begin{figure}[p]
      \centering
      \includegraphics[width=\textwidth, height=0.42\textheight, keepaspectratio]{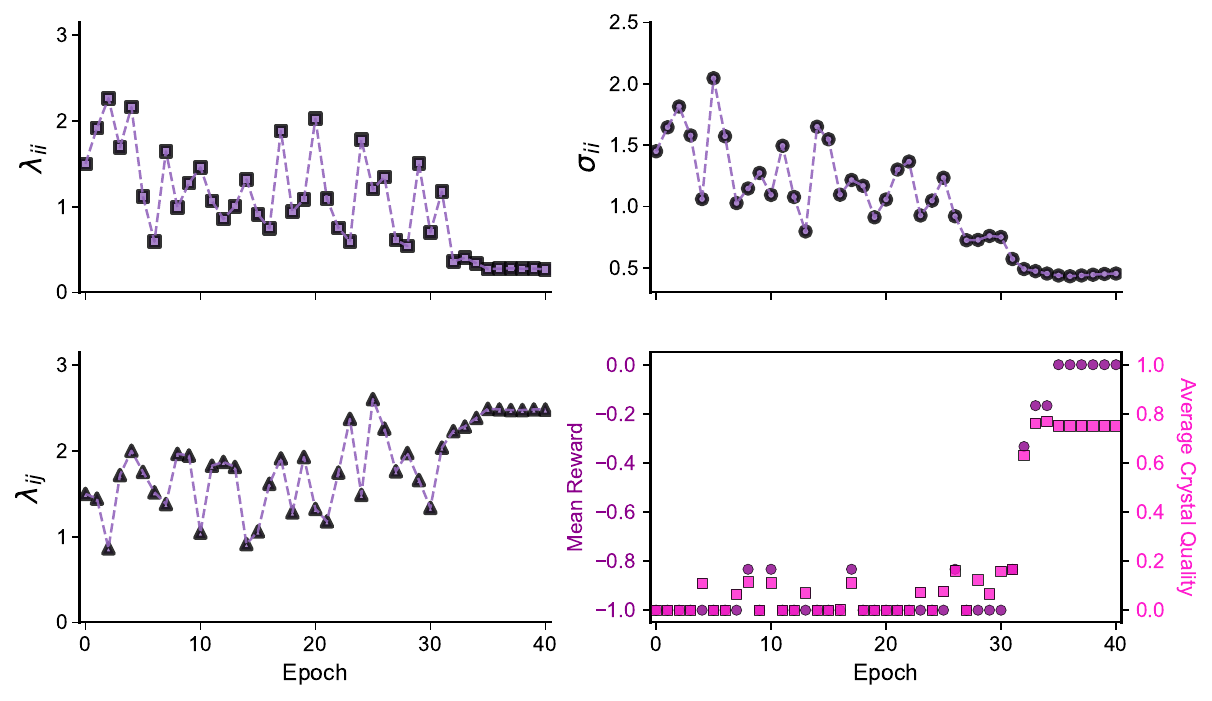}
      \caption{GCRL training dynamics for SSS without the HER strategy (run 3 of 5). The first three panels show the evolution
      of mean interaction parameters $[\sigma_{ii}, \lambda_{ii},
      \lambda_{ij}]^{\top}$ over training epochs. The bottom-right panel shows the mean reward
      (left axis) and average crystal quality (right axis) per epoch.}
      \label{fig:SI_SSS_no_HER_run3}
  \end{figure}%
  \clearpage
  \begin{figure}[p]
      \centering
      \includegraphics[width=\textwidth, height=0.42\textheight, keepaspectratio]{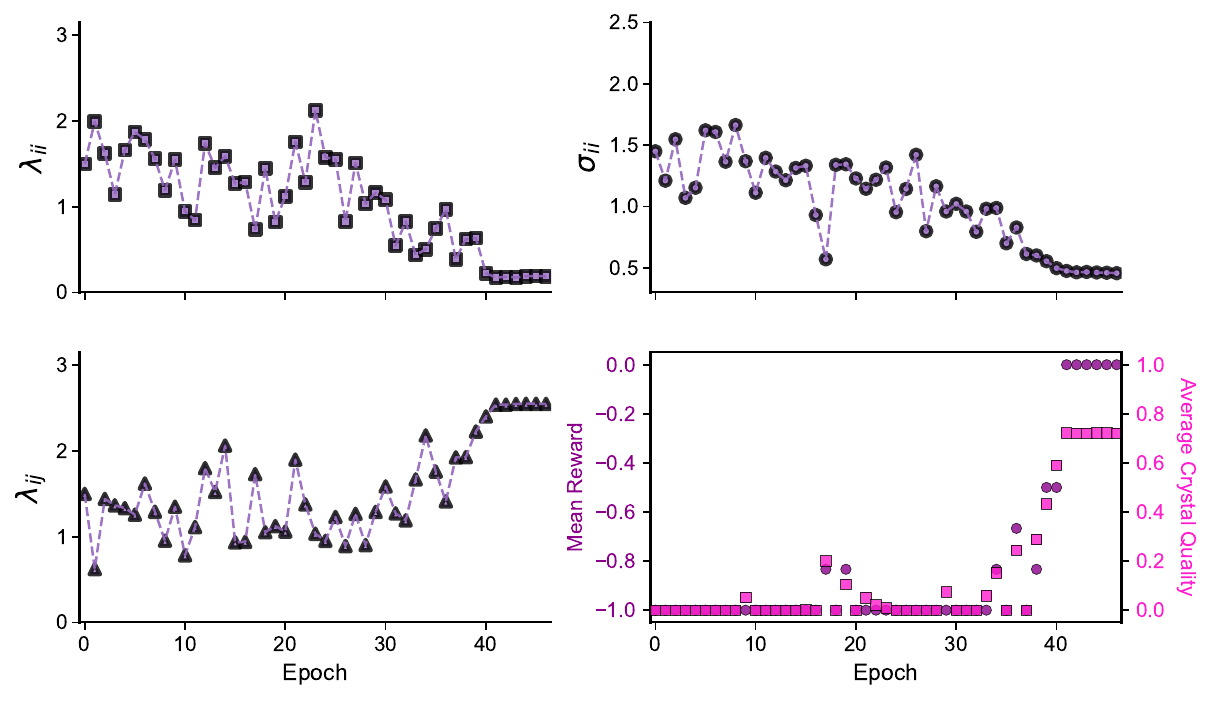}
      \caption{GCRL training dynamics for SSS without the HER strategy (run 4 of 5). The first three panels show the evolution
      of mean interaction parameters $[\sigma_{ii}, \lambda_{ii},
      \lambda_{ij}]^{\top}$ over training epochs. The bottom-right panel shows the mean reward
      (left axis) and average crystal quality (right axis) per epoch.}
      \label{fig:SI_SSS_no_HER_run4}
  \end{figure}%
  \clearpage
  \begin{figure}[p]
      \centering
      \includegraphics[width=\textwidth, height=0.42\textheight, keepaspectratio]{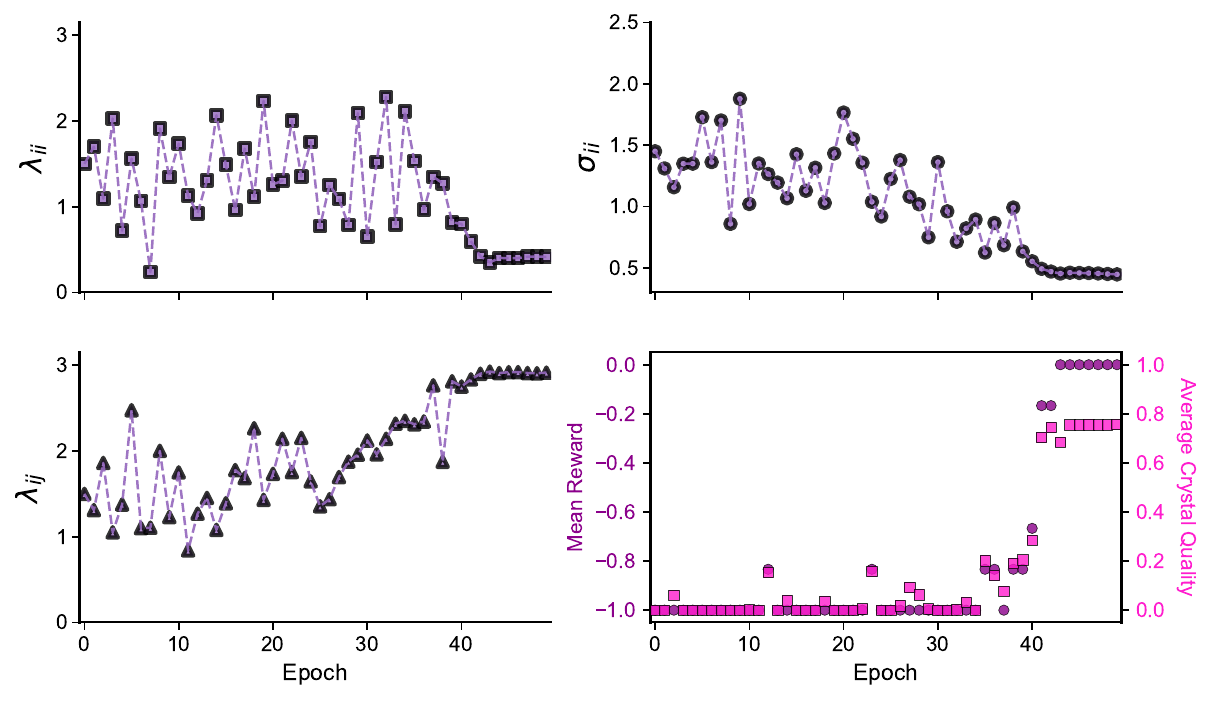}
      \caption{GCRL training dynamics for SSS without the HER strategy (run 5 of 5). The first three panels show the evolution
      of mean interaction parameters $[\sigma_{ii}, \lambda_{ii},
      \lambda_{ij}]^{\top}$ over training epochs. The bottom-right panel shows the mean reward
      (left axis) and average crystal quality (right axis) per epoch.}
      \label{fig:SI_SSS_no_HER_run5}
  \end{figure}%
  \clearpage

  \begin{figure}[p]
      \centering
      \includegraphics[width=\textwidth, height=0.42\textheight, keepaspectratio]{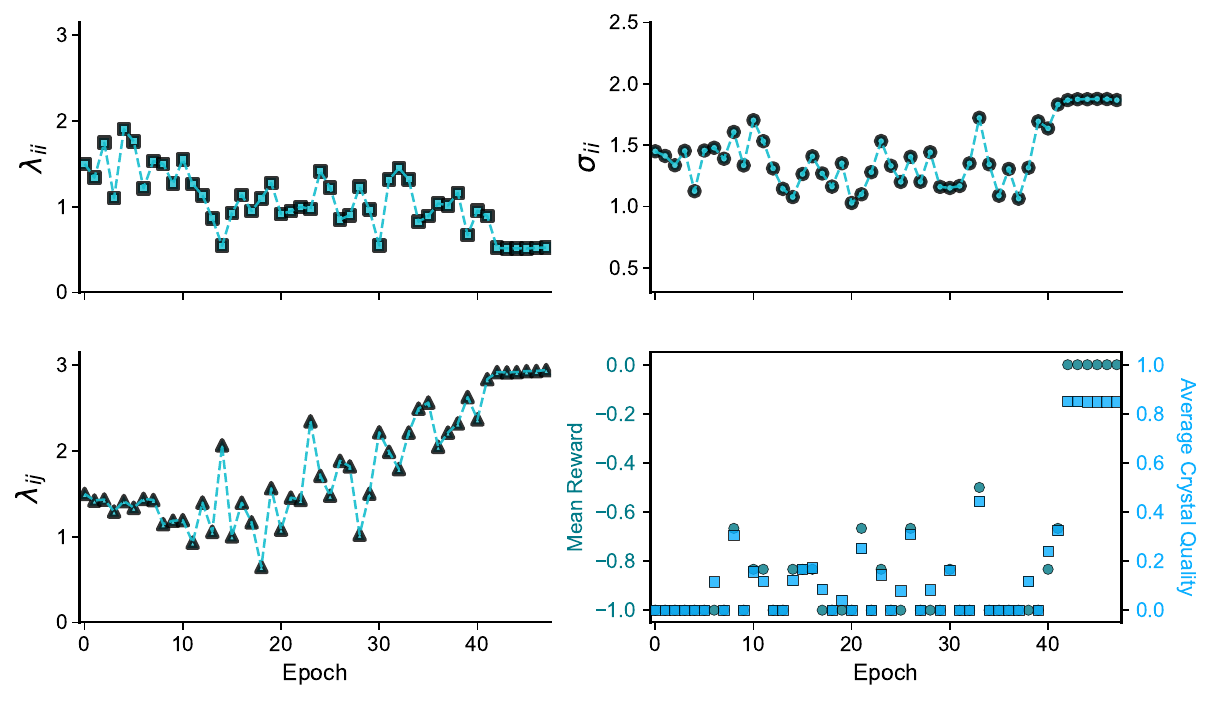}
      \caption{GCRL training dynamics for CD without the HER strategy (run 1 of 5). The first three panels show the evolution
      of mean interaction parameters $[\sigma_{ii}, \lambda_{ii},
      \lambda_{ij}]^{\top}$ over training epochs. The bottom-right panel shows the mean reward
      (left axis) and average crystal quality (right axis) per epoch.}
      \label{fig:SI_CD_no_HER_run1}
  \end{figure}%
  \clearpage
  \begin{figure}[p]
      \centering
      \includegraphics[width=\textwidth, height=0.42\textheight, keepaspectratio]{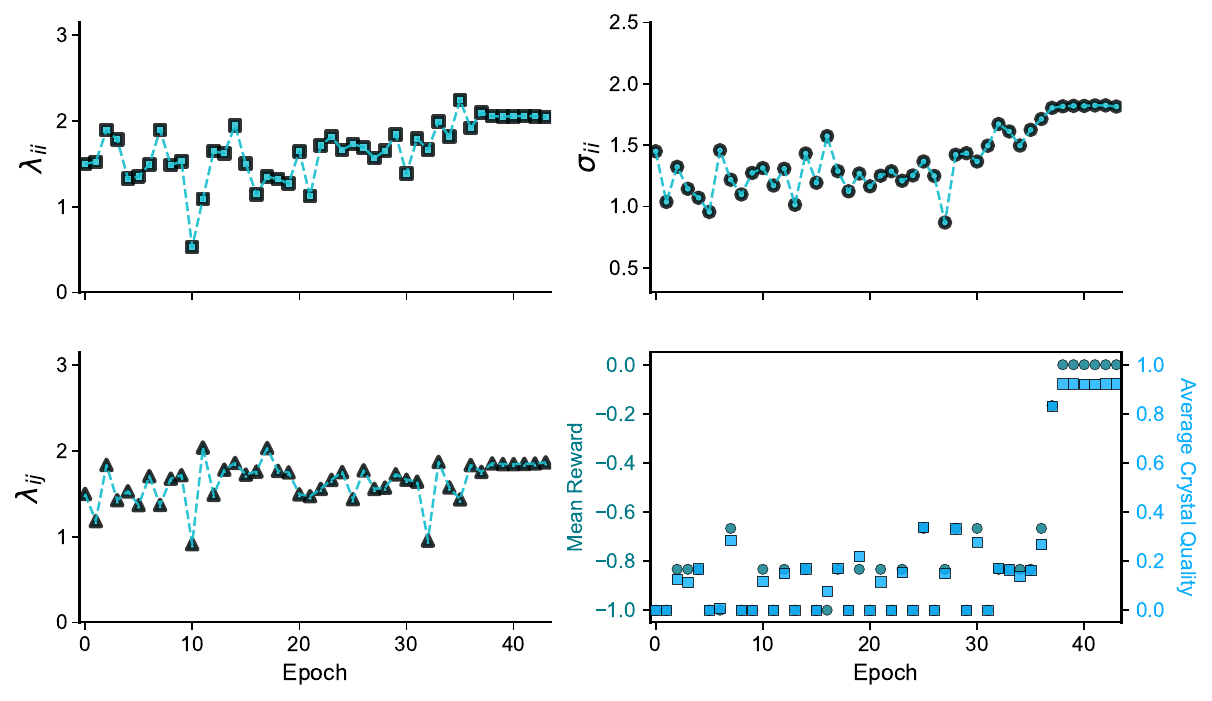}
      \caption{GCRL training dynamics for CD without the HER strategy (run 2 of 5). The first three panels show the evolution
      of mean interaction parameters $[\sigma_{ii}, \lambda_{ii},
      \lambda_{ij}]^{\top}$ over training epochs. The bottom-right panel shows the mean reward
      (left axis) and average crystal quality (right axis) per epoch.}
      \label{fig:SI_CD_no_HER_run2}
  \end{figure}%
  \clearpage
  \begin{figure}[p]
      \centering
      \includegraphics[width=\textwidth, height=0.42\textheight, keepaspectratio]{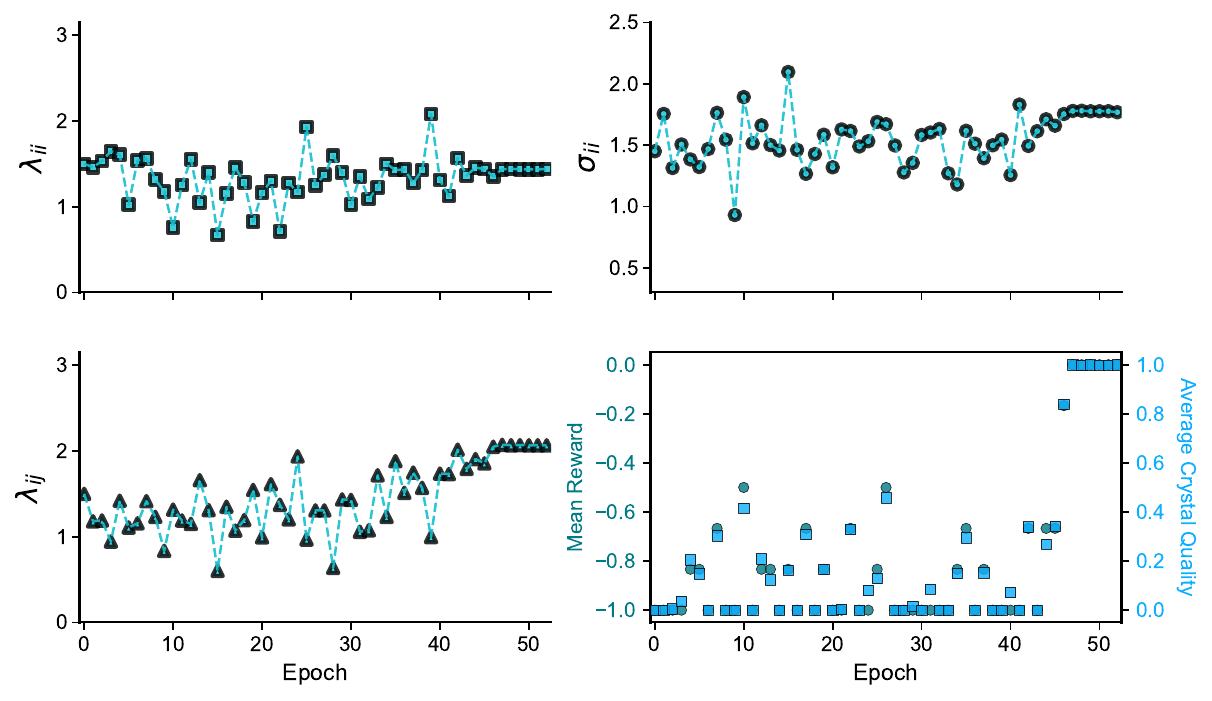}
      \caption{GCRL training dynamics for CD without the HER strategy (run 3 of 5). The first three panels show the evolution
      of mean interaction parameters $[\sigma_{ii}, \lambda_{ii},
      \lambda_{ij}]^{\top}$ over training epochs. The bottom-right panel shows the mean reward
      (left axis) and average crystal quality (right axis) per epoch.}
      \label{fig:SI_CD_no_HER_run3}
  \end{figure}%
  \clearpage
  \begin{figure}[p]
      \centering
      \includegraphics[width=\textwidth, height=0.42\textheight, keepaspectratio]{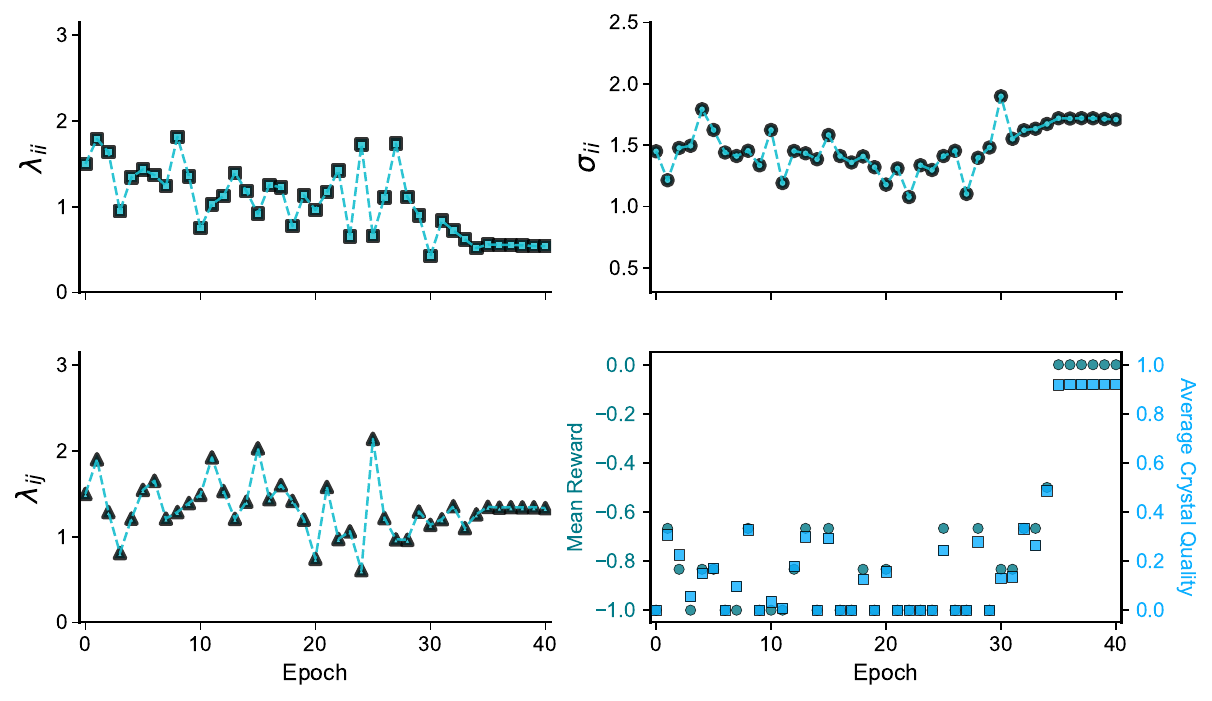}
      \caption{GCRL training dynamics for CD without the HER strategy (run 4 of 5). The first three panels show the evolution
      of mean interaction parameters $[\sigma_{ii}, \lambda_{ii},
      \lambda_{ij}]^{\top}$ over training epochs. The bottom-right panel shows the mean reward
      (left axis) and average crystal quality (right axis) per epoch.}
      \label{fig:SI_CD_no_HER_run4}
  \end{figure}%
  \clearpage
  \begin{figure}[p]
      \centering
      \includegraphics[width=\textwidth, height=0.42\textheight, keepaspectratio]{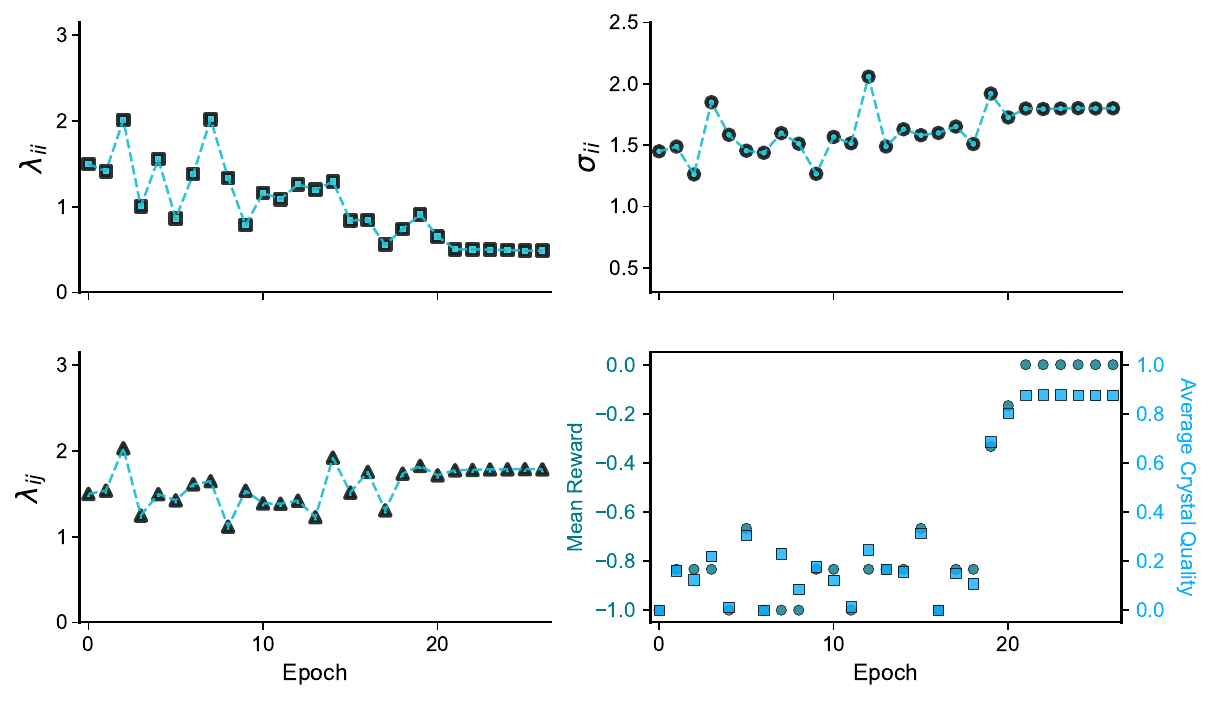}
      \caption{GCRL training dynamics for CD without the HER strategy (run 5 of 5). The first three panels show the evolution
      of mean interaction parameters $[\sigma_{ii}, \lambda_{ii},
      \lambda_{ij}]^{\top}$ over training epochs. The bottom-right panel shows the mean reward
      (left axis) and average crystal quality (right axis) per epoch.}
      \label{fig:SI_CD_no_HER_run5}
  \end{figure}%
  \clearpage

\begin{figure}[p]
  \centering
  \includegraphics[width=\textwidth, height=0.85\textheight, keepaspectratio]{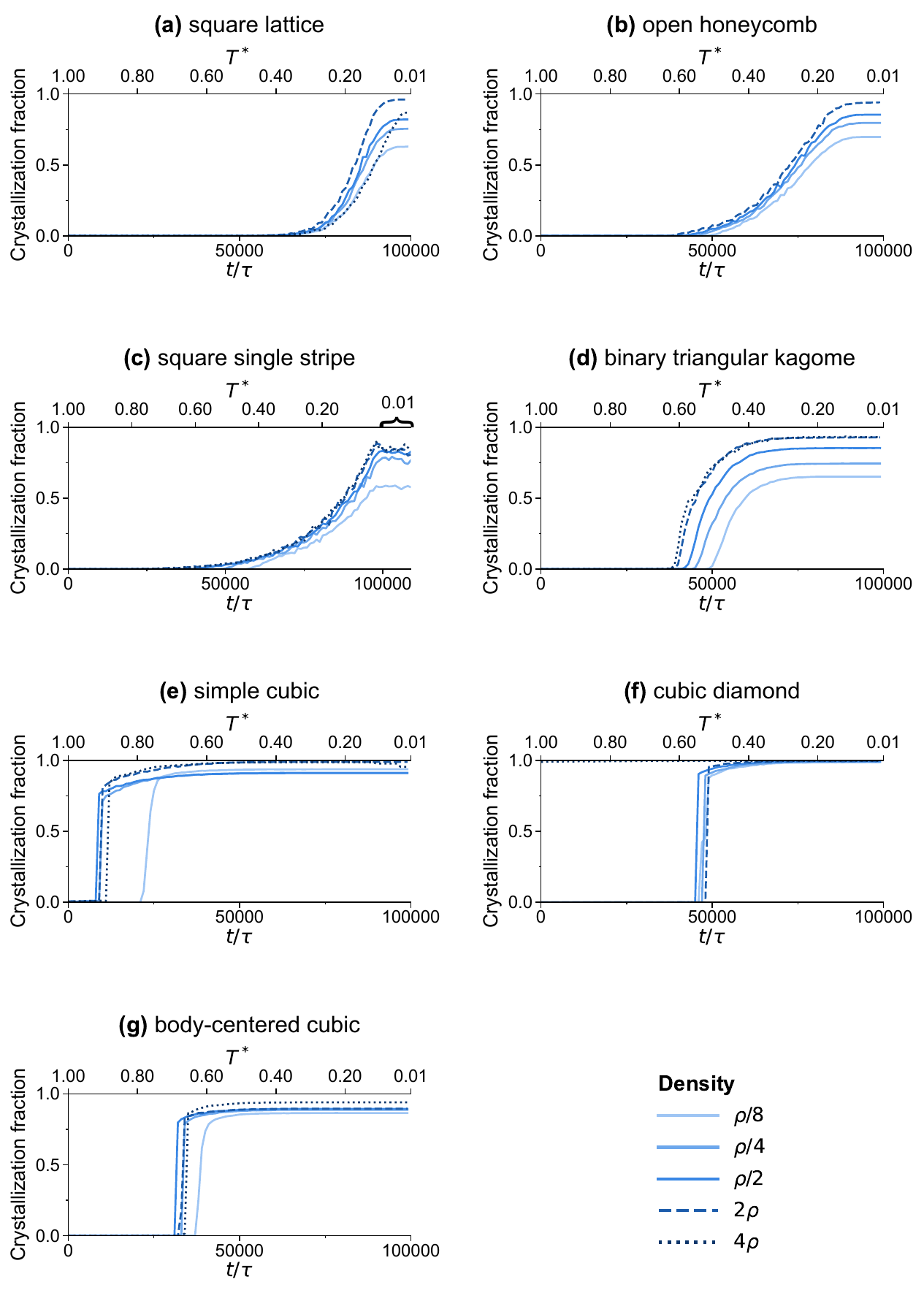}
  \caption{Density sweep for all target structures. MD simulations using the GCRL-designed pair potentials were performed at number densities of $1/8$, $1/4$, $1/2$, $2$ and $4$ times the training density, with the particle number fixed at the validation system size and the same cooling protocol as in the training runs, extended to $10^5\tau$ as in the validation runs. Crystallization fractions were evaluated as in the main text.}
  \label{fig:SI_density_sweep}
\end{figure}
\clearpage

\section*{Relative-entropy minimization}

The relative-entropy framework\cite{shell2008,RELENTLESS} iteratively refines the pair potential parameters $\boldsymbol{\alpha}$ by minimizing the difference between the radial distribution function (RDF) sampled under the current
   potential, $g(r|\boldsymbol{\alpha}^{(i)})$, and the target RDF, $g_{\mathrm{tgt}}(r)$, obtained from a pinned-lattice MD simulation. At each iteration $i$, the parameter update takes the form
  \begin{equation}
  \boldsymbol{\alpha}^{(i+1)} = \boldsymbol{\alpha}^{(i)} + \boldsymbol{\eta} \int_0^{\infty} dr f(r) \left[ g(r|\boldsymbol{\alpha}^{(i)}) - g_{\mathrm{tgt}}(r) \right] \left[ \nabla_{\boldsymbol{\alpha}}
   u(r|\boldsymbol{\alpha}^{(i)}) \right],
  \end{equation}
  where
  \begin{equation}
  f(r) =
  \begin{cases}
  r & \text{(2D)}, \\
  r^2 & \text{(3D)},
  \end{cases}
  \end{equation}
  $\boldsymbol{\eta}$ is a vector of learning rates set empirically, and $\nabla_{\boldsymbol{\alpha}}
   u(r|\boldsymbol{\alpha}^{(i)})$ is the gradient of the pair potential with respect to the design parameters at current training epoch. The update drives the sampled RDF toward the target by adjusting the potential in proportion to the structural mismatch at each separation $r$. Relative-entropy minimization was applied on the Python program RELENTLESS, a Molecular Dynamics software designed to optimize simulations.

\begin{figure}[p]
    \centering
    \includegraphics[width=\textwidth, height=\textheight, keepaspectratio]{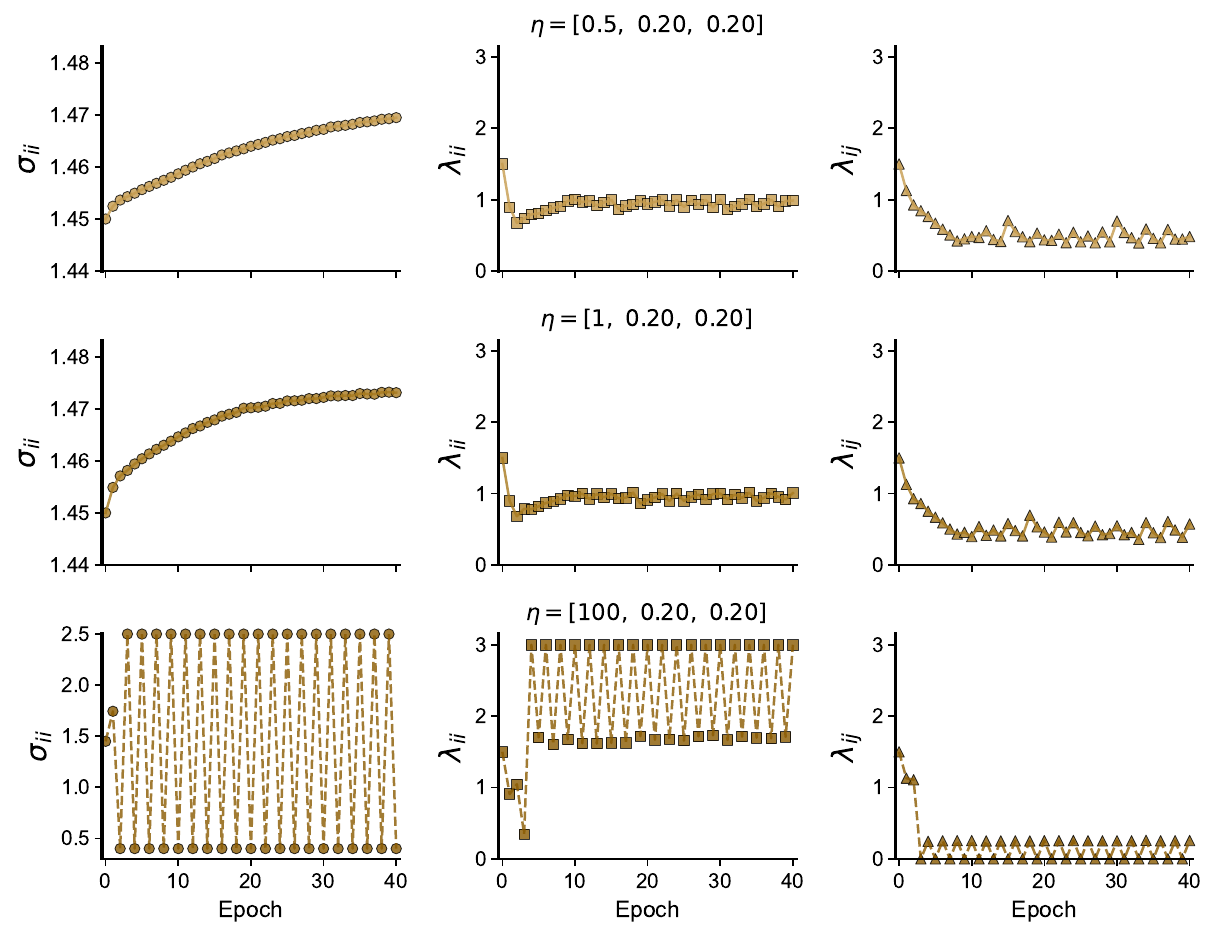}
    \caption{Relative-entropy minimization for CD under different learning rates $\boldsymbol{\eta} = [\eta_{\sigma}, \eta_{\lambda_{ii}}, \eta_{\lambda_{ij}}]^{\top}$. Each row shows the evolution of $\sigma_{ii}$, $\lambda_{ii}$ and $\lambda_{ij}$ over training epochs for one learning rate. The $\sigma_{ii}$ axes of the first two rows are magnified.}
    \label{fig:SI_Srel_CD_sweep}
\end{figure}
\clearpage

\begin{figure}[p]
    \centering
    \includegraphics[width=\textwidth, height=\textheight, keepaspectratio]{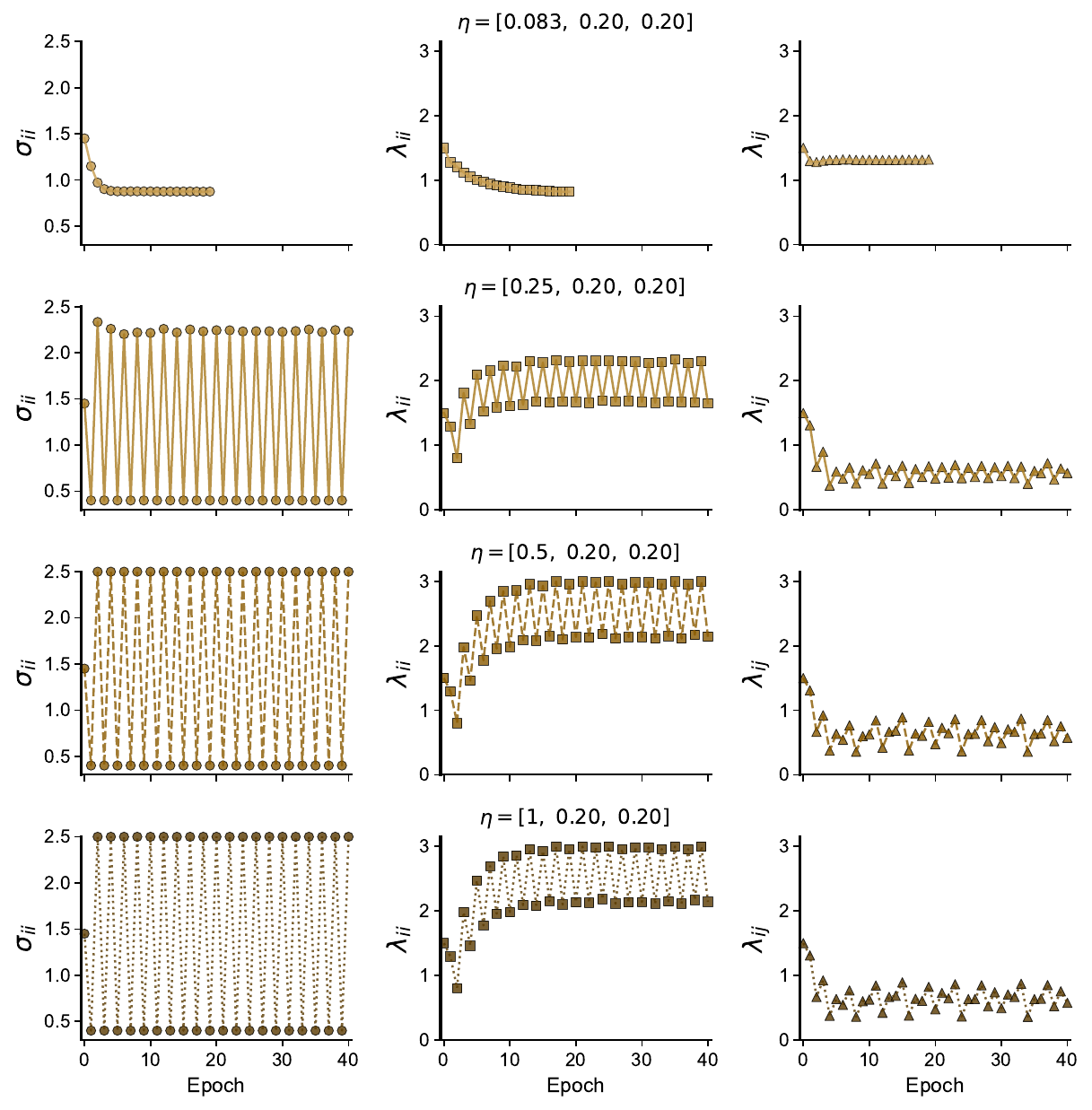}
    \caption{Relative-entropy minimization for SSS under different learning rates $\boldsymbol{\eta} = [\eta_{\sigma}, \eta_{\lambda_{ii}}, \eta_{\lambda_{ij}}]^{\top}$. Each row shows the evolution of $\sigma_{ii}$, $\lambda_{ii}$ and $\lambda_{ij}$ over training epochs for one learning rate.}
    \label{fig:SI_Srel_SSS_sweep}
\end{figure}
\clearpage

  \begin{figure}[p]
      \centering
      \includegraphics[width=\textwidth, height=0.42\textheight, keepaspectratio]{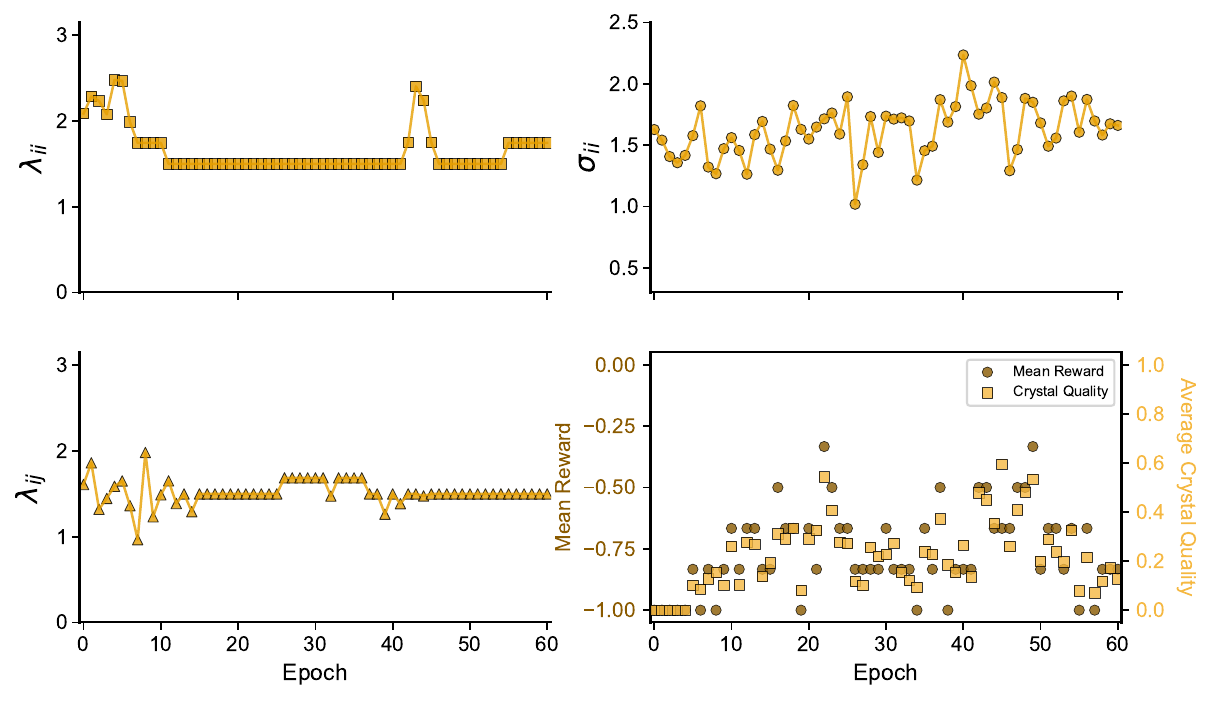}
      \caption{NEAT training dynamics for CD (run 2 of 5). The first three panels show the evolution
      of population-averaged interaction parameters $[\sigma_{ii}, \lambda_{ii},
      \lambda_{ij}]^{\top}$ over training epochs. The bottom-right panel shows the mean reward
      (left axis) and average crystal quality (right axis) per epoch.}
      \label{fig:SI_NEAT_CD_run2}
  \end{figure}%
  \clearpage
  \begin{figure}[p]
      \centering
      \includegraphics[width=\textwidth, height=0.42\textheight, keepaspectratio]{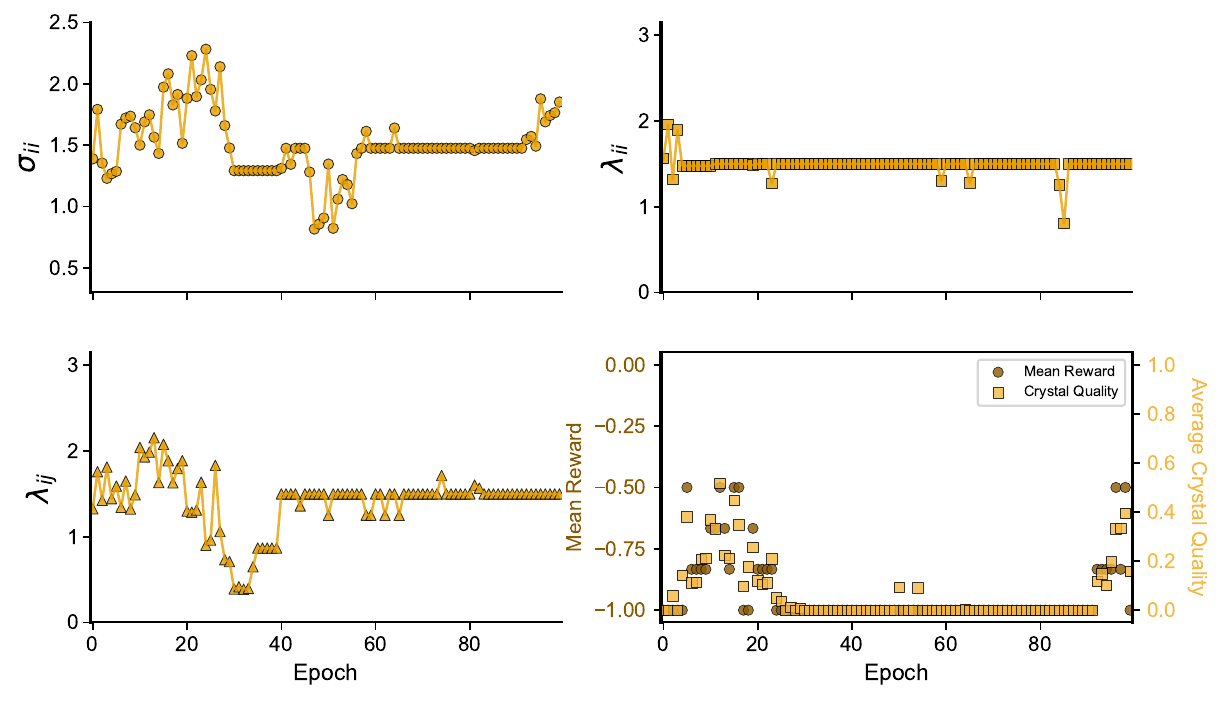}
      \caption{NEAT training dynamics for CD (run 3 of 5). The first three panels show the evolution
      of population-averaged interaction parameters $[\sigma_{ii}, \lambda_{ii},
      \lambda_{ij}]^{\top}$ over training epochs. The bottom-right panel shows the mean reward
      (left axis) and average crystal quality (right axis) per epoch.}
      \label{fig:SI_NEAT_CD_run3}
  \end{figure}%
  \clearpage
  \begin{figure}[p]
      \centering
      \includegraphics[width=\textwidth, height=0.42\textheight, keepaspectratio]{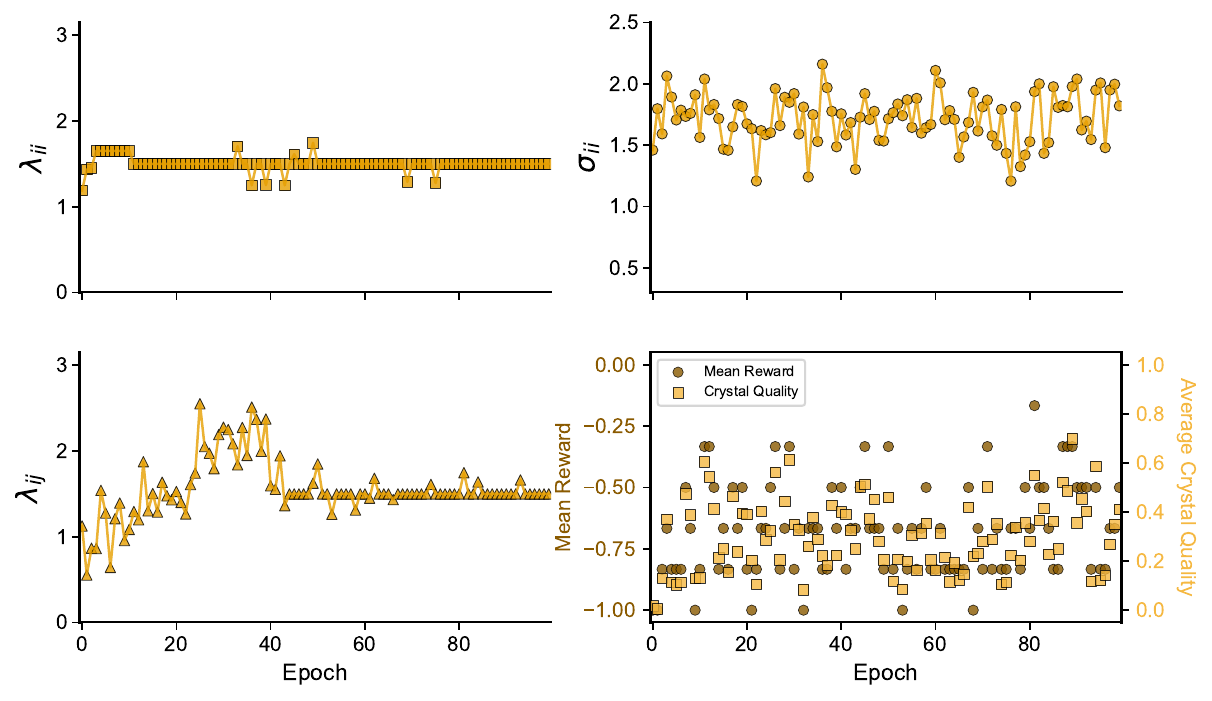}
      \caption{NEAT training dynamics for CD (run 4 of 5). The first three panels show the evolution
      of population-averaged interaction parameters $[\sigma_{ii}, \lambda_{ii},
      \lambda_{ij}]^{\top}$ over training epochs. The bottom-right panel shows the mean reward
      (left axis) and average crystal quality (right axis) per epoch.}
      \label{fig:SI_NEAT_CD_run4}
  \end{figure}%
  \clearpage
  \begin{figure}[p]
      \centering
      \includegraphics[width=\textwidth, height=0.42\textheight, keepaspectratio]{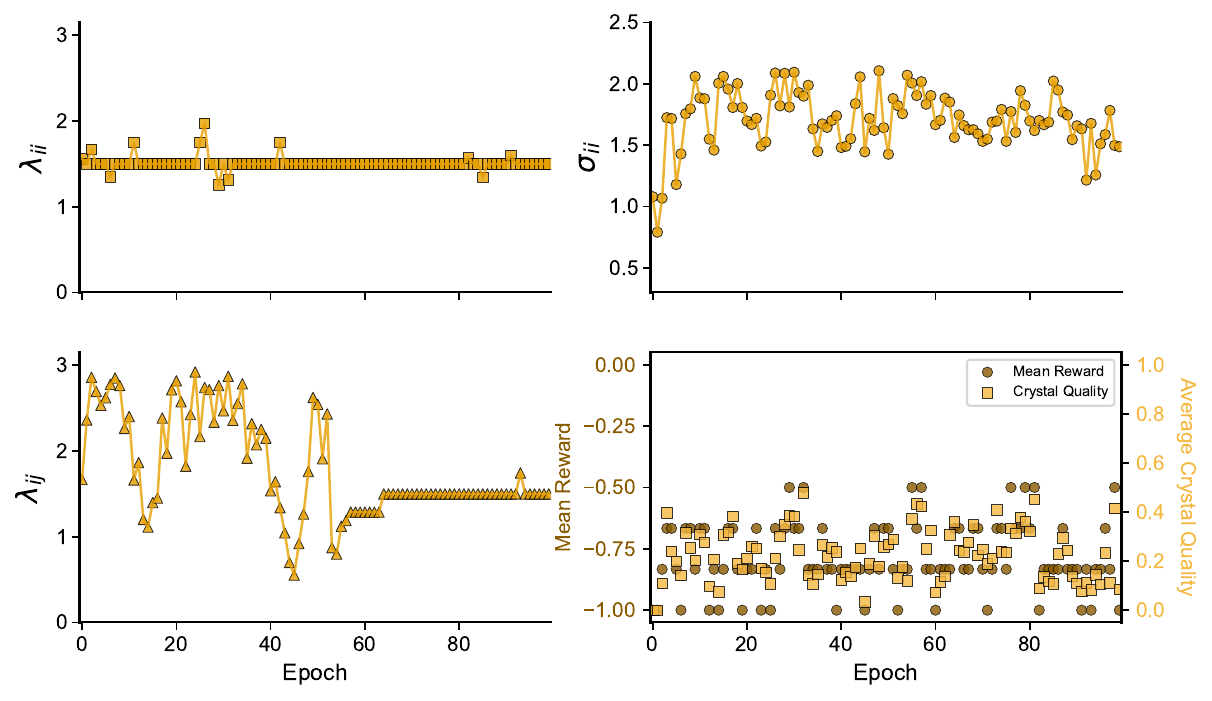}
      \caption{NEAT training dynamics for CD (run 5 of 5). The first three panels show the evolution
      of population-averaged interaction parameters $[\sigma_{ii}, \lambda_{ii},
      \lambda_{ij}]^{\top}$ over training epochs. The bottom-right panel shows the mean reward
      (left axis) and average crystal quality (right axis) per epoch.}
      \label{fig:SI_NEAT_CD_run5}
  \end{figure}%
  \clearpage

  \begin{figure}[p]
      \centering
      \includegraphics[width=\textwidth, height=0.42\textheight, keepaspectratio]{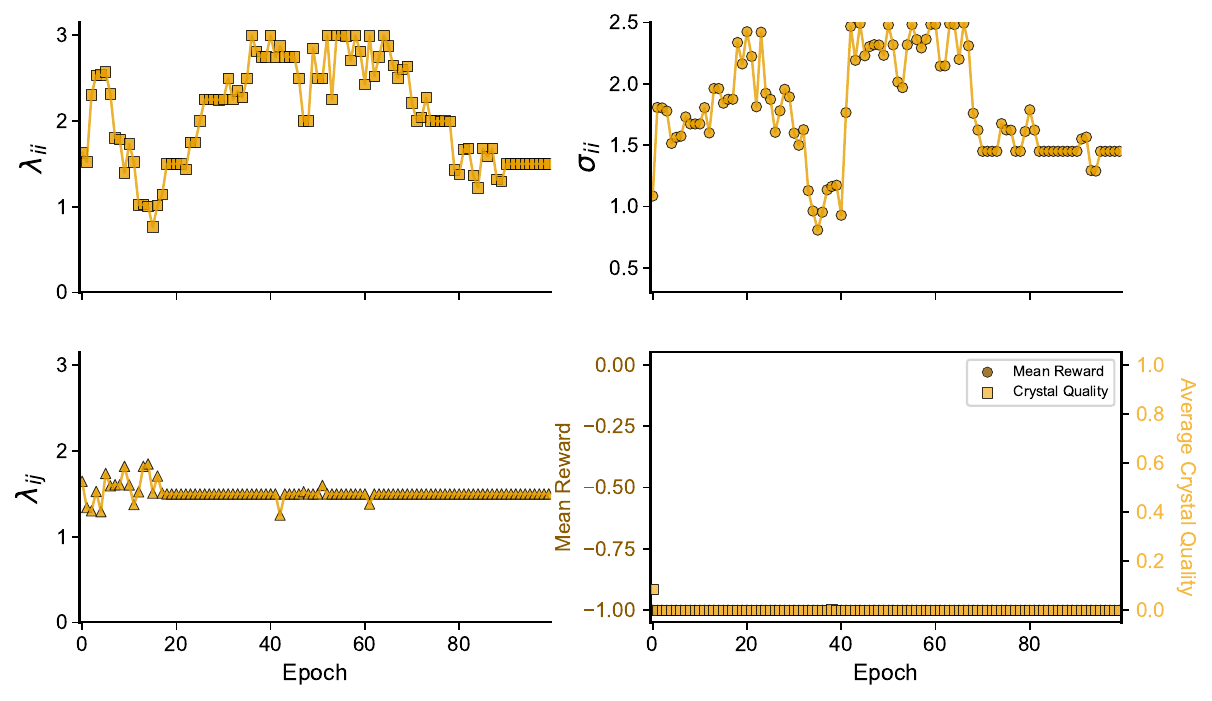}
      \caption{NEAT training dynamics for SSS (run 1 of 5). The first three panels show the evolution
      of population-averaged interaction parameters $[\sigma_{ii}, \lambda_{ii},
      \lambda_{ij}]^{\top}$ over training epochs. The bottom-right panel shows the mean reward
      (left axis) and average crystal quality (right axis) per epoch.}
      \label{fig:SI_NEAT_SSS_run1}
  \end{figure}%
  \clearpage
  \begin{figure}[p]
      \centering
      \includegraphics[width=\textwidth, height=0.42\textheight, keepaspectratio]{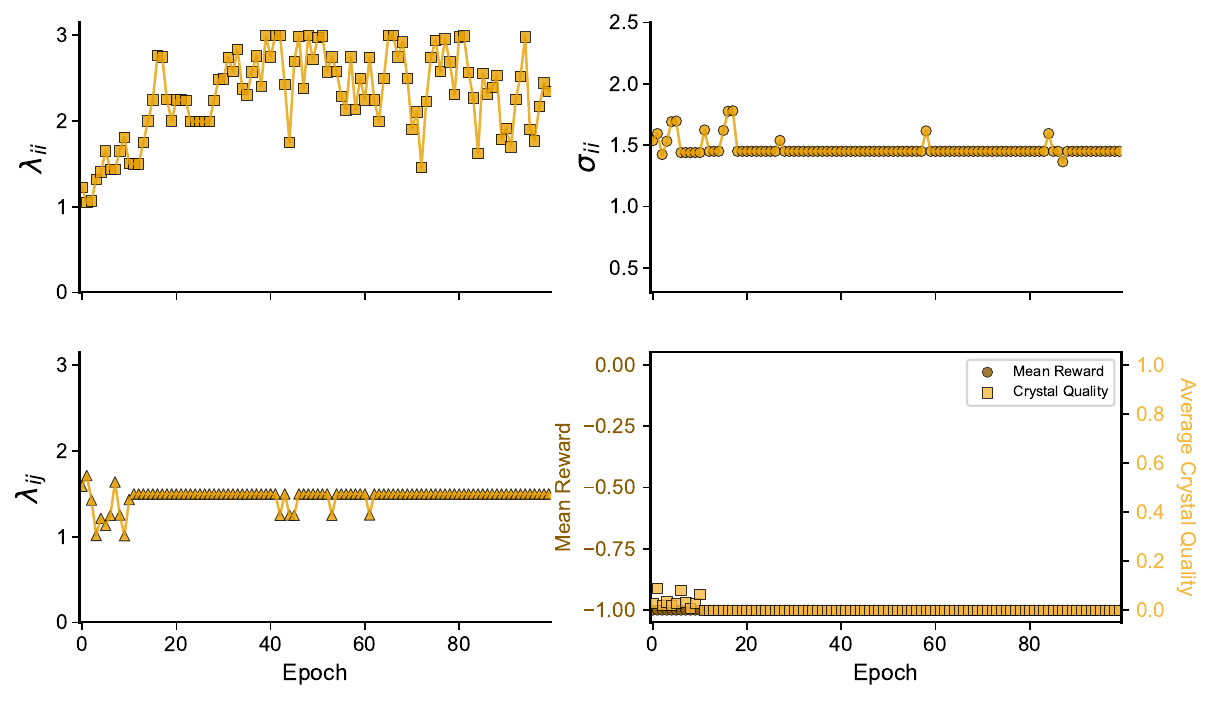}
      \caption{NEAT training dynamics for SSS (run 2 of 5). The first three panels show the evolution
      of population-averaged interaction parameters $[\sigma_{ii}, \lambda_{ii},
      \lambda_{ij}]^{\top}$ over training epochs. The bottom-right panel shows the mean reward
      (left axis) and average crystal quality (right axis) per epoch.}
      \label{fig:SI_NEAT_SSS_run2}
  \end{figure}%
  \clearpage
  \begin{figure}[p]
      \centering
      \includegraphics[width=\textwidth, height=0.42\textheight, keepaspectratio]{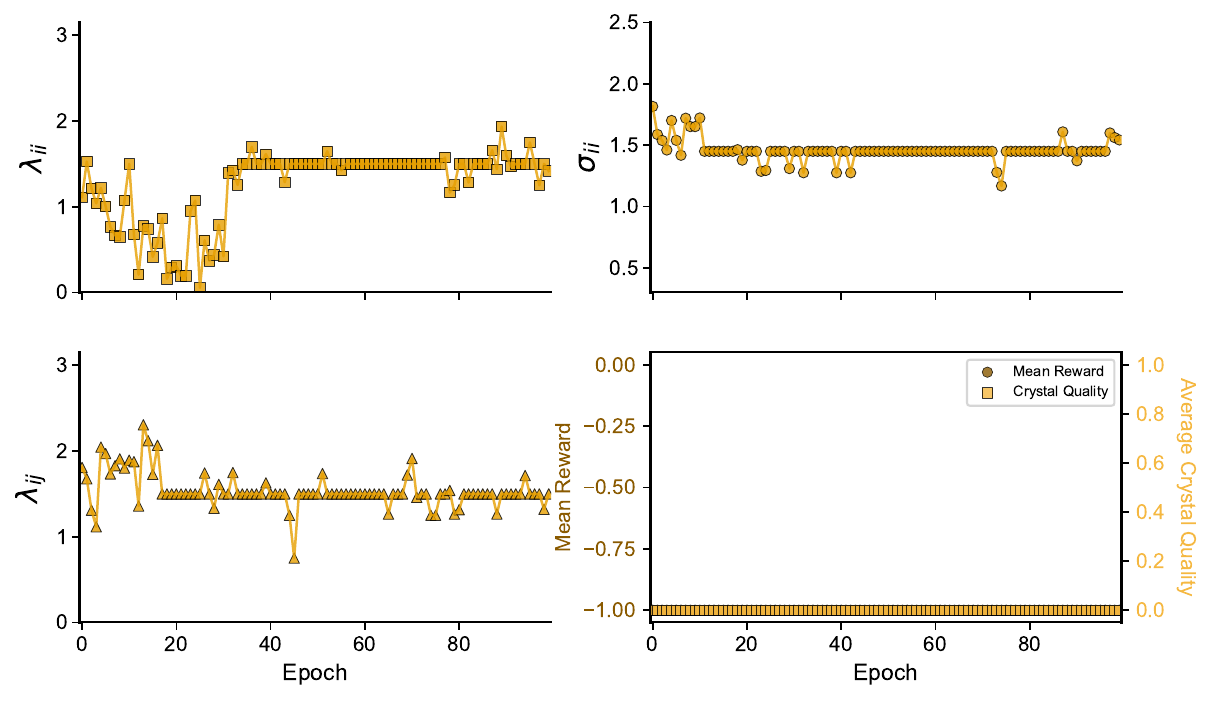}
      \caption{NEAT training dynamics for SSS (run 3 of 5). The first three panels show the evolution
      of population-averaged interaction parameters $[\sigma_{ii}, \lambda_{ii},
      \lambda_{ij}]^{\top}$ over training epochs. The bottom-right panel shows the mean reward
      (left axis) and average crystal quality (right axis) per epoch.}
      \label{fig:SI_NEAT_SSS_run3}
  \end{figure}%
  \clearpage
  \begin{figure}[p]
      \centering
      \includegraphics[width=\textwidth, height=0.42\textheight, keepaspectratio]{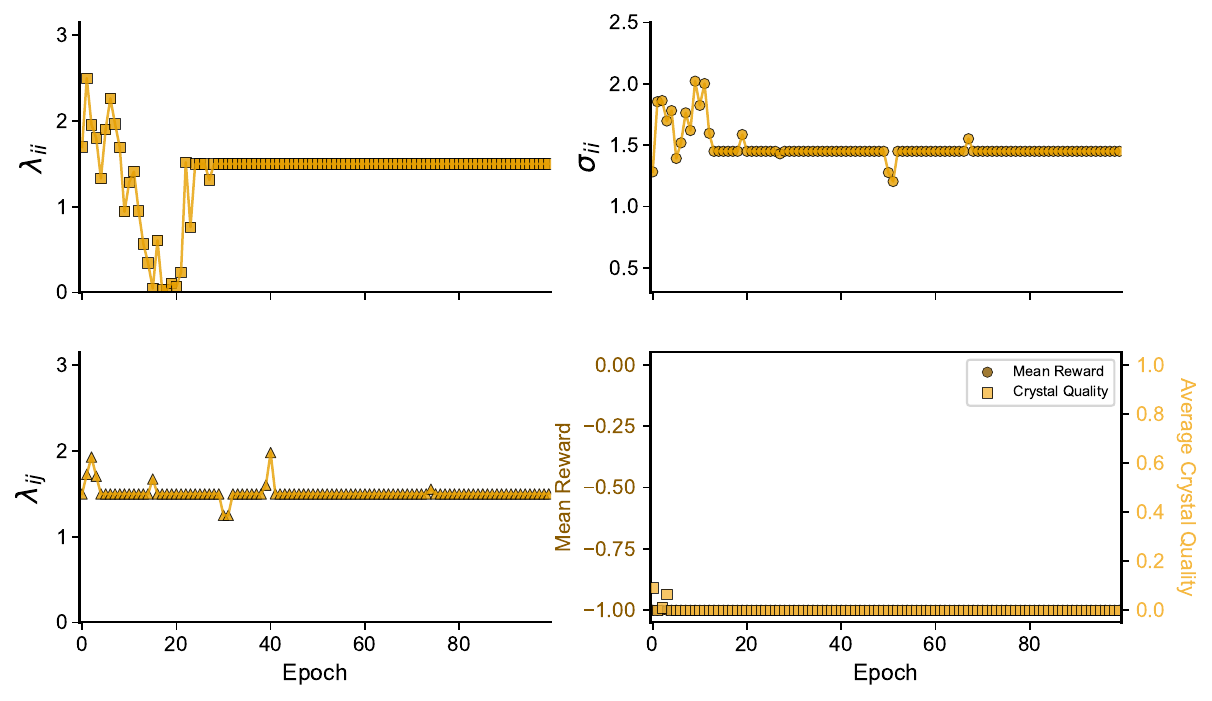}
      \caption{NEAT training dynamics for SSS (run 4 of 5). The first three panels show the evolution
      of population-averaged interaction parameters $[\sigma_{ii}, \lambda_{ii},
      \lambda_{ij}]^{\top}$ over training epochs. The bottom-right panel shows the mean reward
      (left axis) and average crystal quality (right axis) per epoch.}
      \label{fig:SI_NEAT_SSS_run4}
  \end{figure}%
  \clearpage
  \begin{figure}[p]
      \centering
      \includegraphics[width=\textwidth, height=0.42\textheight, keepaspectratio]{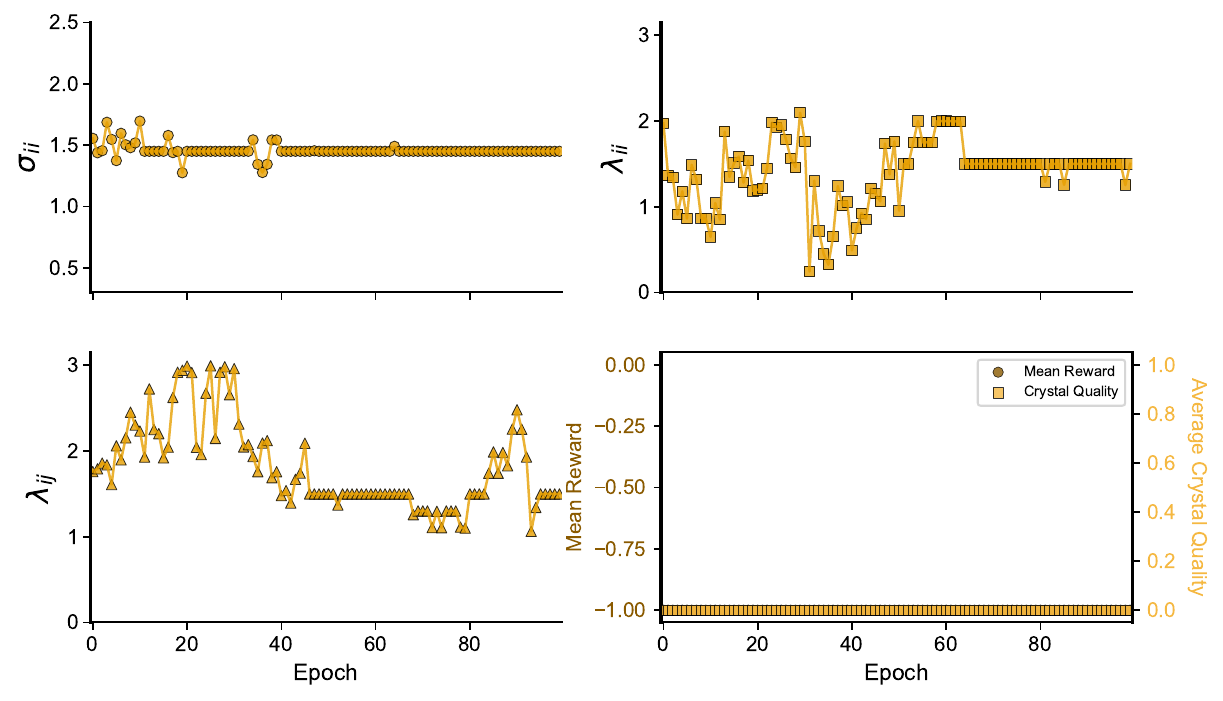}
      \caption{NEAT training dynamics for SSS (run 5 of 5). The first three panels show the evolution
      of population-averaged interaction parameters $[\sigma_{ii}, \lambda_{ii},
      \lambda_{ij}]^{\top}$ over training epochs. The bottom-right panel shows the mean reward
      (left axis) and average crystal quality (right axis) per epoch.}
      \label{fig:SI_NEAT_SSS_run5}
  \end{figure}%
  \clearpage

\end{document}